\documentclass[aps,pra,reprint,twocolumn,superscriptaddress,longbibliography,floatfix,citeautoscript]{revtex4-2}
\setcitestyle{super}  

\usepackage[T1]{fontenc}
\usepackage[utf8]{inputenc}

\usepackage{amsmath,amsfonts,amssymb,bm}
\usepackage{physics}

\usepackage{color,graphicx}
\usepackage{booktabs}
\usepackage{multirow}

\usepackage{comment}
\usepackage[normalem]{ulem}
\usepackage{algpseudocode}
\usepackage[autostyle]{csquotes}
\usepackage{placeins}

\usepackage{amsthm}
\usepackage[
hidelinks,
]{hyperref}
\usepackage[capitalise]{cleveref}
\newcommand{\inlinecite}[1]{{\setcitestyle{numbers,square}\cite{#1}}}

\newtheorem{theorem}{Theorem}[section]
\newtheorem{lemma}[theorem]{Lemma}
\newtheorem{proposition}[theorem]{Proposition}
\newtheorem{corollary}[theorem]{Corollary}
\newtheorem{remark}[theorem]{Remark}
\newtheorem{definition}[theorem]{Definition}
\newtheorem{problem}[theorem]{Problem}
\crefname{problem}{Problem}{Problems}
\Crefname{problem}{Problem}{Problems}

\newcommand{\BPP}{\mathsf{BPP}}
\newcommand{\BQP}{\mathsf{BQP}}
\newcommand{\YES}{\mathrm{YES}}
\newcommand{\NO}{\mathrm{NO}}
\newcommand{\poly}{\operatorname{poly}}
\renewcommand{\ket}[1]{|#1\rangle}
\renewcommand{\bra}[1]{\langle#1|}
\renewcommand{\braket}[1]{\langle #1 \rangle}
\renewcommand{\ketbra}[2]{\ket{#1}\!\bra{#2}}
\newcommand{\bbI}{\mathbb{I}}
\newcommand{\bbR}{\mathbb{R}}
\newcommand{\sfD}{\mathsf{D}}
\newcommand{\calA}{\mathcal{A}}
\newcommand{\calB}{\mathcal{B}}
\newcommand{\calC}{\mathcal{C}}
\newcommand{\calE}{\mathcal{E}}
\newcommand{\calG}{\mathcal{G}}
\newcommand{\calI}{\mathcal{I}}
\newcommand{\calK}{\mathcal{K}}
\newcommand{\calL}{\mathcal{L}}
\newcommand{\calP}{\mathcal{P}}
\newcommand{\calQ}{\mathcal{Q}}
\newcommand{\calS}{\mathcal{S}}
\newcommand{\sfB}{\mathsf{B}}
\newcommand{\sfC}{\mathsf{C}}
\newcommand{\sfF}{\mathsf{F}}
\newcommand{\sfO}{\mathsf{O}}

\newcommand{\sfR}{\mathsf{R}}
\newcommand{\sfS}{\mathsf{S}}
\newcommand{\sfW}{\mathsf{W}}
\newcommand{\rmF}{\mathrm{F}}
\newcommand{\Had}{\mathrm{H}}
\newcommand{\Tgate}{\mathrm{T}}
\newcommand{\Toffoli}{\mathrm{Toffoli}}
\newcommand{\CNOT}{\mathrm{CNOT}}

\newcommand{\clock}{\mathrm{clock}}
\newcommand{\sw}{\mathrm{sw}}
\newcommand{\hc}{\mathrm{h.c.}}
\DeclareMathOperator{\diag}{diag}
\newcommand{\aux}{\mathrm{aux}}

\providecommand{\mkffnorm}[1]{\left\lVert #1\right\rVert}
\providecommand{\mkfffnorm}[1]{\left\lVert #1\right\rVert_{\mathrm F}}
\providecommand{\mkffrnorm}[1]{\left\lVert #1\right\rVert_{0}}
\providecommand{\mkfftr}{\operatorname{tr}}
\providecommand{\mkffvec}{\operatorname{vec}}

\begin{document}

\title{Forecasting Local Quantum Dynamics with Quantum Simulators}

\newcommand{\affHarvard}{\affiliation{Department of Chemistry and Chemical Biology, Harvard University, Cambridge, MA 02138, USA}}
\newcommand{\affSandiaCA}{\affiliation{Quantum Algorithms and Applications Collaboratory, Sandia National Laboratories, Livermore, CA 94550, USA}}
\newcommand{\affNPL}{\affiliation{National Physical Laboratory, Teddington, TW11 0LW, United Kingdom}}
\newcommand{\affUChicago}{\affiliation{Pritzker School of Molecular Engineering, University of Chicago, Chicago, IL 60637, USA}}
\newcommand{\affGoogle}{\affiliation{Google Quantum AI, Santa Barbara, CA 93111, USA}}

\author{Ruojing Peng}
\affHarvard

\author{Andrew Zhao}
\affSandiaCA

\author{Lachlan P. Lindoy}
\affNPL

\author{Michael T. Solomon}
\affUChicago
\affGoogle

\author{Eliott Rosenberg}
\affGoogle

\author{Joonho Lee}
\email{joonholee@g.harvard.edu}
\affHarvard
\affGoogle

\date{\today}

\begin{abstract}
Quantum systems inherently exchange energy and information with their environment. The resulting open quantum dynamics are hard to simulate with classical computers, especially at long times and in complex environments. With advances in quantum technology, quantum simulators can realize such dynamics directly, but noise limits their reliability to short evolution times. 
Here, we propose learning environmental memory from short-time quantum-simulator data, then using it to classically forecast local dynamics to much longer times. We establish rigorous guarantees on the accuracy and efficiency of our method, and we show that regimes in which our algorithm succeeds remain hard for classical computers.
We demonstrate the method using one- and two-site measurements from an 85-qubit quantum simulation of a two-dimensional XY model and numerical simulations of prototypical open quantum systems. 
This hybrid quantum--classical approach extends quantum simulations of open systems beyond readily accessible evolution times, which may remain limited even in the fault-tolerant era.
\end{abstract}

\maketitle

{\it Introduction.} 
Open quantum systems, in which a small system interacts with a much larger environment, appear in many areas of physics and chemistry.\cite{breuer2002theory,RevModPhys.88.021002,10.1021/acs.chemrev.7b00423,doi:10.1126/sciadv.aaz4888}
Classical methods for simulating their dynamics can be grouped into two categories: (1) numerically exact methods, such as hierarchical equations of motion, path integrals, and tensor networks, whose cost grows rapidly with evolution time and with the size of the environment,\cite{10.1063/5.0011599,10.1063/1.5026753,doi:10.1021/acs.jctc.0c00039,PhysRevLett.123.240602,lindoy2025pyttnopensourcetoolbox} and (2) approximate master equations, such as the Redfield and Lindblad equations, which are inexpensive but assume weak coupling and no environmental memory.\cite{breuer2002theory,Redfield1957,Lindblad1976,Gorini1976}
Methods in the first category are limited to short times or small environments, while the accuracy of those in the second category can be poor when their assumptions do not hold.

Quantum simulators provide an alternative way to study open quantum dynamics by letting the qubits outside a chosen subsystem act as the environment.\cite{RevModPhys.86.153,Daley2022,Andersen2025}
Spin--boson models with engineered baths have been realized with trapped ions and in circuit QED,\cite{Sun2025SpinBoson,So2024ElectronTransfer,So2026MultimodeTransfer,Wang2024IonReservoir,Wang2023ConicalIntersection} and dissipative energy transfer has been simulated on a digital quantum processor.\cite{lin2023quantumsimulationdissipativeenergy}
However, errors in current devices accumulate over time, limiting reliable simulations to times shorter than the relaxation time of many open systems of interest.
In this work, we propose using a quantum simulator only on short timescales to learn how the environment acts on the system, then enabling efficient, accurate classical computation of the long-time dynamics.
This is possible because, in many systems, the environmental memory is much shorter than the relaxation time,\cite{10.1063/1.1624830,PhysRevB.84.075150,10.1063/1.5047446} which is the basis of the transfer-tensor method.\cite{PhysRevLett.112.110401}

\begin{figure}[!ht]
    \centering
    \includegraphics[width=0.45\textwidth]{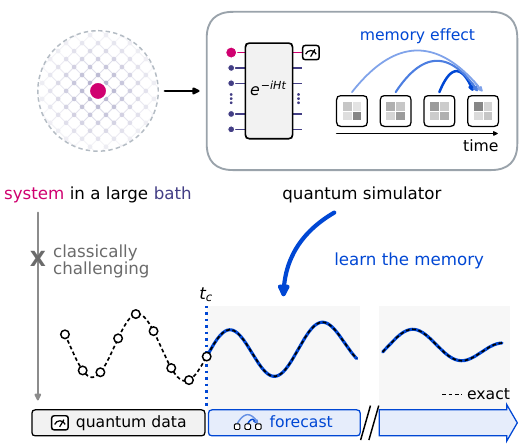}
\caption{\textbf{Learning local quantum memory to forecast long-time dynamics.}
A quantum simulator evolves a small system coupled to a large bath and measures only the system. Later-time dynamics are influenced by memory effects from earlier times, which are learned efficiently from the quantum-simulator data. Assuming that the memory has decayed sufficiently by time $t_c$, the short-time quantum data can be used by a classical computer to accurately forecast long-time behavior via the transfer-tensor method. Without access to a quantum simulator, this task is challenging for the classical computer alone.}
    \label{fig:overview}
\end{figure}

So far, the short-time input to the transfer-tensor method has come mostly from classical simulations, whose cost limits the applicability of the method.
Replacing the classical simulations with experimental data requires knowing how measurement noise propagates into long-time predictions, which we address by deriving end-to-end error and sampling bounds.
Furthermore, we prove that estimating time-evolved local observables remains complete for the complexity class $\BQP$ (bounded-error quantum polynomial time) even when the memory is short-lived.
Under standard complexity-theoretic conjectures, this implies that our use of the quantum simulator cannot, in general, be replaced by a classical computer, even just to obtain the short-time data.
Using data obtained from 85-qubit dynamics on a digital--analog quantum simulator (Google Willow), we show that we can learn the memory from roughly half of the total time window to accurately predict future one- and two-site dynamics.
We also test the approach on numerical simulations of prototypical open quantum systems, adding controlled noise to the input to test our bounds and to identify when the memory can be truncated and when the long tail must be extrapolated.

{\it Theory and algorithms.}
Interactions with an environment make the system dynamics depend on its past states.\cite{RevModPhys.88.021002} 
For a factorized initial state $\rho(0)\otimes\rho_\mathrm{bath}$, this dependence is expressed exactly by the Nakajima--Zwanzig equation,\cite{10.1143/PTP.20.948,10.1063/1.1731409}
\begin{align}\label{eq:cont_NZ}
\dot{\rho}(t)=-i\mathcal{L}_S\rho(t)+\int_0^tds\,\mathcal{K}(t-s)\rho(s),
\end{align}
where $\rho(t)$ is the system density matrix, $\mathcal{L}_S=[H_S,\cdot]$ the system Liouvillian with $H_S$ the system Hamiltonian, and $\mathcal{K}(t)$ the memory kernel.
To connect this memory to quantities measurable on quantum simulators, we sample the dynamics at time steps $t_n=n\Delta t$ and denote by $C_n$ the dynamical channel that maps an initial state to its state at time $t_n$, $\rho(t_n)=C_n[\rho(0)]$, for this fixed bath preparation. These channels obey an exact discrete memory recurrence in terms of transfer tensors $\{T_n\}$,
\begin{align}\label{eq:discr_NZ}
C_n=\sum_{m=1}^{n}T_mC_{n-m},\qquad C_0=I,
\end{align}
where each $T_n$ is determined recursively from the short-time channels~\cite{PhysRevLett.112.110401,Pollock2018tomographically}.
The relationship between the transfer tensors and the memory kernel is given in \cref{app:comp}.

As in the transfer-tensor method,\cite{PhysRevLett.112.110401} this representation converts a long-time simulation into a short-time memory-learning problem. Suppose a quantum simulator provides the channels $C_n$ only up to a cutoff time $t_c=n_c\Delta t$.
If the memory has decayed by $t_c$, transfer tensors beyond the cutoff can be discarded and \cref{eq:discr_NZ} can be iterated classically to arbitrarily late times.~\cite{Pollock2018tomographically,10.1063/1.5009086} 
When the memory decays too slowly to truncate, we instead fit the tail of the learned tensors and extrapolate it before continuing the recurrence, which requires its long-time structure to be visible within the resolved interval.\cite{Ng_2022,cygorek2025timenonlocalversustimelocallongtime} 
In both cases, the required quantum evolution time is set by the memory timescale rather than by the final prediction time. 

In any real experiment, finite sampling and device noise yield only approximate short-time channels\cite{Pollock2018tomographically} (\cref{app:comp}), and the sensitivity of transfer tensors to such errors has been examined numerically.\cite{doi:10.1021/acs.jpclett.6b02389,10.1063/1.5009086}
Here we derive end-to-end error bounds on how measurement uncertainty propagates through memory reconstruction into long-time predictions. A channel error $\varepsilon$ produces transfer-tensor errors of order $\varepsilon$, amplified by the accumulated norm of the learned memory (\cref{sec:proof-transfer-tensor}). These bounds are compared with the observed errors in \cref{fig:memory-regimes}a, \cref{fig:sbm_subohmic_memory} and \cref{fig:siam_2dqd_memory}a.

\begin{figure*}[t] 
    \centering
    \includegraphics[width=\textwidth]{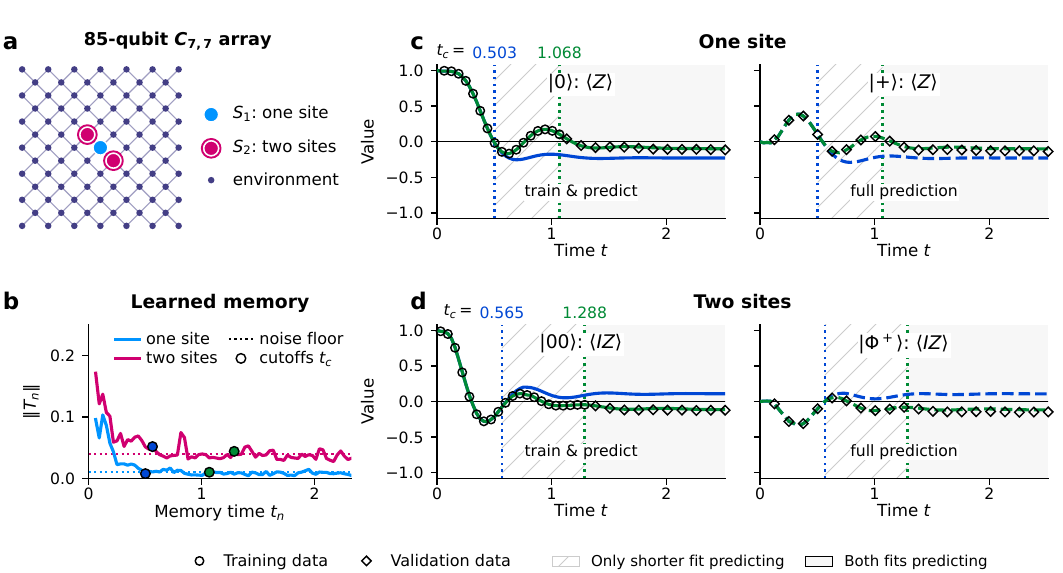}
    \caption{\textbf{Learning and predicting one- and two-site dynamics of the 85-qubit quantum simulation.}
\textbf{a}, The \(C_{7,7}\) centered-square qubit array, drawn rotated by \(45^\circ\) relative to the diamond orientation. The central qubit \(S_1\) is the one-site system and \(S_2\) is the two-site system. All remaining qubits form the environment.
\textbf{b}, Learned memory: spectral norms \(\|T_n\|\) for $n\geq2$ of the one- and two-site transfer tensors learned from data up to \(t=2.32\). Dotted lines indicate approximate noise floors, and circles denote the cutoffs \(t_c\) used in \textbf{c},\textbf{d}, in the same colors.
\textbf{c},\textbf{d}, One-site (\textbf{c}) and two-site (\textbf{d}) dynamics for two training cutoffs \(t_c\) (blue and green). Left subpanels (``train \& predict''): circles denote measurements up to the larger cutoff time, while diamonds denote later-time measurements displayed for validation. Solid lines show the trajectories of the reconstructed channels applied to the given state--observable pair. These are predictions for \(t>t_c\). Right subpanels (``full prediction''): the reconstructed channels applied to an input outside the training set (dashed lines). Here, the diamonds are reference values reconstructed from experimental channel tomography rather than direct measurements of those input pairs. Shading: hatched indicates that only the shorter-cutoff fit is predicting, while solid gray indicates that both fits are predicting. The validation error over all measured pairs is shown in \cref{fig:xy_validation}, and some additional measured pairs are shown in \cref{fig:xy_dynamics_appendix}. Full details are given in \cref{app:xy_calculations}.
    }
    \label{fig:xy_dynamics}
\end{figure*}

Noisy reconstruction and long-time extrapolation also do not automatically preserve the physical structure of a quantum channel. 
Hence, approximate propagation can lose complete positivity and trace preservation (CPTP), and, in unfavorable cases, become unstable at long times. 
We therefore project the approximate channels onto the convex set of CPTP maps, which does not significantly increase the error from the exact dynamics~\cite{PhysRevX.14.031010} (see \cref{app:projection_maps}).
The corresponding error bounds for unprojected and projected predictions are derived in \cref{app:proof-forecast,sec:forecast-main-a,app:proof-forecast-projected}. 
Together, short-time memory learning and physicality-constrained propagation define our prediction protocol (\cref{fig:overview}).

One might worry that a short-lived memory makes the dynamics classically easy, undermining the need for a quantum simulator. Using complexity-theoretic arguments, we show that this is not true in general.
Evolving a large system under a local Hamiltonian and measuring an observable on a constant-size subsystem is $\BQP$-complete~\cite{kitaev2002classical,cubitt2018universal}: efficient for quantum computers but widely believed to be intractable classically. 
We prove that this hardness persists even when the memory kernel is vanishingly small after a cutoff $t_c \ll t_f$, the condition that controls the guarantees of our prediction algorithm. 
Specifically, we construct a family of time-independent local Hamiltonians on $q$ qubits, with interactions of bounded strength acting on at most three qubits at a time~\cite{nagaj2012universal}, whose memory kernel $\mathcal K(t)$ on a one-qubit subsystem obeys $\int_{t_c}^{t_{f}}\|\mathcal K(t)\| \, dt = O(t_f^{-2})$ for a final time $t_{f}=\Theta(q)$ and a cutoff $t_c = \widetilde{O}(t_f^{2/3})$. 
For this family, we prove in \cref{app:hard} that estimating $\langle Z\rangle$ on the one-qubit subsystem at time $t_{f}$ to constant additive error remains $\BQP$-hard.
Our algorithm nevertheless solves these instances efficiently, using only queries to the quantum evolution up to time $t_c$ and classical postprocessing.
The computational hardness therefore lies in acquiring the short-time channels, the task we assign to the quantum simulator.

{\it Experimental results.}
We test our protocol on experimental data from an 85-qubit digital--analog quantum simulation implementing a two-dimensional (2D) XY model with uniform ferromagnetic coupling and a staggered local field on a centered-square $C_{7,7}$ lattice~\cite{Andersen2025} (\cref{fig:xy_dynamics}a; the Hamiltonian and device parameters are given in \cref{app:xy_calculations}). 
While we do not claim classical intractability for this particular experiment, the 2D system is too large for exact state-vector simulation, and its dynamics require a nontrivial memory kernel to replicate. Hence, our experiment tests the protocol on real hardware data, including shot noise and device imperfections.
We treat the full Hamiltonian implemented by the device as the ground truth, rather than approximating the data as being generated by an ideal XY model.

\begin{figure*}[!ht]
    \centering
    \includegraphics[width=\textwidth]{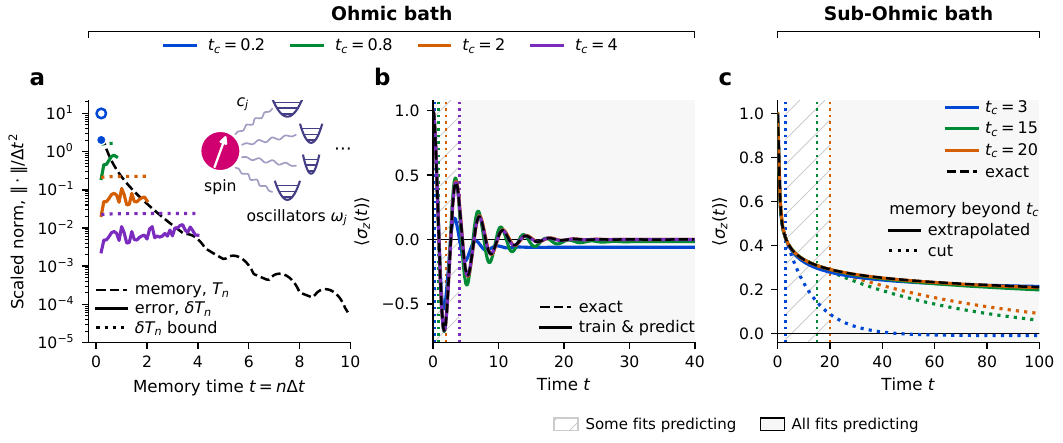}
    \caption{\textbf{Predicting dynamics across memory regimes.}
    \textbf{a},\textbf{b}, Ohmic bath ($s=1$, $\xi=0.1$, $\Delta t=0.1$). Colors denote the trajectory error, $\epsilon=10^{-2},10^{-3},10^{-4},10^{-5}$, with cutoffs $t_c=0.2,0.8,2,4$, respectively.
    \textbf{a}, Scaled spectral norms of the exact transfer tensors $T_n$ (black dashed) and of their reconstruction errors $\delta T_n$ (solid). Dotted curves denote bounds on $\|\delta T_n\|/\Delta t^2$. For $\epsilon=10^{-2}$, whose cutoff leaves only a single step above the noise floor, the error and its bound are shown as a filled and an open circle. Inset: the spin--boson model, a spin coupled to a bath of harmonic oscillators.
    \textbf{b}, Exact polarization (black dashed) and predictions from data up to the cutoffs $t_c$ (vertical dotted lines), with the memory beyond $t_c$ truncated (solid).
    \textbf{c}, Sub-Ohmic bath ($s=0.8$, $\xi=0.5$, $\epsilon=10^{-4}$). Colors denote the time step, $\Delta t=0.1,0.4,1$, with cutoffs $t_c=3,15,20$, respectively. Exact dynamics (black dashed) and predictions with the memory beyond $t_c$ extrapolated (solid) or truncated (dotted). Vertical dotted lines mark the cutoffs $t_c$. The initial state of the spin is $\rho(0)=|{\uparrow}\rangle\langle{\uparrow}|$. The corresponding transfer-tensor norms are shown in \cref{fig:sbm_subohmic_memory}.
    Full details are given in \cref{sec:sbm-setup}.
    }
    \label{fig:memory-regimes}
\end{figure*}

We reconstruct the dynamical channels for two system choices (\cref{fig:xy_dynamics}a). The first is \(S_1\), the central qubit with the remaining 84 qubits as its environment, while the second is \(S_2\), a two-qubit system with an 83-qubit environment. 
In both cases, the environment starts in the ground state of \(-\sum_{i\notin S_k}(-1)^{i_x+i_y}Z_i\) (\(k=1,2\)), uncorrelated with the system, so that the channels describe the system dynamics for arbitrary initial system states under this fixed environment preparation.
For each system, of dimension $d=2$ ($S_1$) or $d=4$ ($S_2$), we prepare $d^2$ linearly independent initial states and measure a tomographically complete set of $d^2-1$ Pauli observables at each time step, giving 12 ($S_1$) or 240 ($S_2$) state--observable pairs per time step (\cref{app:xy_calculations}). 
Because unconstrained postprocessing of noisy data can give unphysical channels, we fit a sequence of CPTP channels to all measured state--observable pairs within the learning interval $t \leq t_c$ and construct transfer tensors from these channels. We use the later-time measurements ($t > t_c$) only for validation.
The learned memory decays rapidly for both systems (\cref{fig:xy_dynamics}b). By $t\approx0.5$, $\|T_n\|$ falls to an approximate noise floor of about $0.01$ for $S_1$ and $0.04$ for $S_2$ (dotted lines). 
Individual tensors below this floor are not resolved, and memory beyond \(t_c\) is set to zero. The nonzero memory before the floor rules out using Markovian approaches such as Lindblad equations.

The choice of $t_c$ is important. Cutting where the memory first meets the noise floor (\(t_c=0.503\) and \(0.565\), blue) discards part of the memory tail and biases the long-time predictions (\cref{fig:xy_dynamics}c,d), with validation errors of about \(0.09\) ($S_1$) and \(0.11\) ($S_2$) (\cref{fig:xy_validation}).
Alternatively, the later cutoffs (\(t_c=1.068\) and \(1.288\), green) span 43\% and 51\% of the interval $0\leq t\leq 2.5$, but end before the dynamics have fully equilibrated. They reduce the error to about \(0.02\). 
The left subpanels (``train \& predict'') of \cref{fig:xy_dynamics}c,d show the forecasts for one measured pair of initial state and observable each, \((|0\rangle,Z)\) for $S_1$ and \((|00\rangle,IZ)\) for $S_2$. With the later cutoffs, the predicted trajectories track the experimental measurements closely, settling at the equilibrated late-time values (\(-0.10\) versus \(-0.11\) for $S_1$, and \(-0.11\) versus \(-0.12\) for $S_2$), whereas the earlier cutoffs settle at clearly wrong values (\(-0.23\) and \(+0.11\)). 

Because the reconstruction yields the complete system channel, we can also predict the dynamics of initial states and observables not explicitly measured in the experiment (``full prediction,'' right subpanels). We compute the one-site channel applied to \(|+\rangle\) for observable \(Z\), and the two-site channel applied to the entangled Bell state \(|\Phi^+\rangle=(|00\rangle+|11\rangle)/\sqrt2\) for observable \(IZ\). 
We compare the predictions with validation data reconstructed from CPTP channels fitted to tomographically complete measurements. 
With the later cutoffs, our predictions agree with validation data to within a root-mean-square error of \(0.03\) after the cutoff, compared with \(0.15\) and \(0.21\) for the earlier cutoffs. Additional trajectories are provided in \cref{fig:xy_dynamics_appendix}.

Since existing quantum simulators are limited in size and evolution time, we supplement these experimental results with numerical studies of a series of widely studied open quantum systems, in order to examine how the temporal structure of the memory and noise level control predictability. 
We add controlled measurement noise to test our error bounds, and to see when the memory can be truncated and when it must be extrapolated.

{\it Predictions across memory regimes.}
We first consider the unbiased spin--boson model, a two-level system coupled to a bath of harmonic oscillators, which serves as a minimal model of charge transfer in molecules and of a qubit in a dissipative environment\cite{RevModPhys.59.1,10.1063/1.449017}. 
The coupling can be represented by the spectral density
$J(\omega)
\propto\xi
(\omega^s/\omega_c^{s-1})
e^{-\omega/\omega_c}$
with qualitatively different dynamical behaviors in the Ohmic ($s=1$) or sub-Ohmic ($s<1$) regimes (Hamiltonian given in \cref{sec:sbm-setup}). We compare an Ohmic bath, whose memory decays rapidly, with a sub-Ohmic bath near the localization crossover, where the dynamics exhibit a long-lived memory tail.\cite{PhysRevLett.91.170601,PhysRevLett.102.030601}
Numerically exact reduced channels serve as our reference. To model measurement uncertainty, we add independent complex Gaussian perturbations of scale $\epsilon$ (the trajectory error) to the simulated trajectories.

\begin{figure*}[!ht]
\centering
\includegraphics[width=\textwidth]{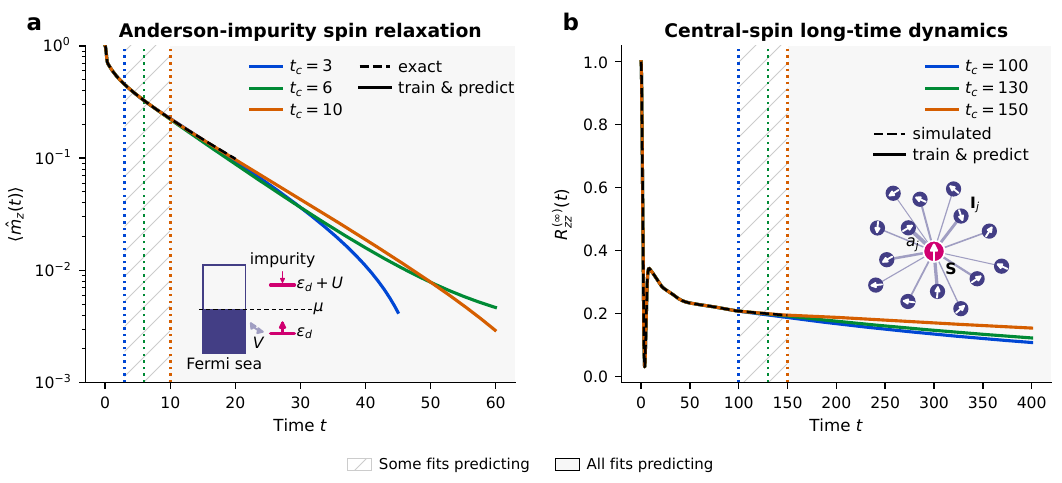}
\caption{\textbf{Predicting correlated impurity and large-spin dynamics.}
\textbf{a}, Anderson impurity model with channel error $\epsilon=10^{-5}$. Colors denote the time step, $\Delta t=0.025,0.05,0.1$, with cutoffs $t_c=3,6,10$, respectively. Impurity--spin polarization $\langle\hat{m}_z(t)\rangle=\langle\hat{n}_\uparrow(t)-\hat{n}_\downarrow(t)\rangle$: numerically exact reference up to $t=20$ (black dashed) and predictions with the memory beyond $t_c$ extrapolated (solid). Vertical dotted lines mark the cutoffs $t_c$. Inset: the Anderson impurity model, an interacting level hybridized with a Fermi sea. Predictions with the memory truncated at $t_c$ are compared in \cref{fig:siam_truncation}.
\textbf{b}, Central-spin model (inset: a central spin coupled to many bath spins). The thermodynamic-limit autocorrelation $R_{zz}^{(\infty)}(t)$ is obtained by extrapolating finite-bath predictions in bath size, for several cutoffs $t_c$ (colors, with vertical dotted lines). Black dashed lines are the same extrapolation applied to the simulated data.
The corresponding transfer tensors are shown in \cref{fig:siam_2dqd_memory}. Full details are given in \cref{aim-setup,sec:2dqd-setup}.}
\label{fig:siam-central-spin}
\end{figure*}

In the Ohmic regime ($s=1$, $\xi=0.1$), the transfer tensors decay by several orders of magnitude well before the spin relaxes (\cref{fig:memory-regimes}a). Measurement noise introduces a reconstruction floor that scales as $\|\delta T_n\|/\Delta t^2\sim\epsilon/\Delta t^2$, and the learned memory below this floor can be truncated. 
The resulting predictions reproduce the damped oscillations and relaxation of $\langle\sigma_z(t)\rangle$ well for $\epsilon\leq10^{-3}$, whereas at noise $\epsilon=10^{-2}$ the memory is truncated too soon such that the prediction acquires a persistent long-time bias (\cref{fig:memory-regimes}b).
The situation changes qualitatively in the sub-Ohmic regime ($s=0.8$, $\xi=0.5$), where the transfer tensors exhibit a slowly decaying tail (\cref{fig:sbm_subohmic_memory}), consistent with the slow relaxation of the spin close to the localization crossover. Direct truncation removes dynamically important long-lived memory and drives the predicted polarization away from the exact long-time behavior (\cref{fig:memory-regimes}c). 
With the memory tail fitted and extrapolated, the predictions reproduce the slow relaxation to $t=100$. The prediction is most accurate at the coarsest step, since the reconstruction floor scales as $\epsilon/\Delta t^2$ and a larger $\Delta t$ resolves the tail over a longer interval
(\cref{fig:sbm_subohmic_memory}).

Together, these two regimes illustrate complementary prediction strategies. Rapidly decaying memory can be truncated directly, whereas long-lived but structured memory must be resolved well enough to infer its tail. Beyond qubit-based simulators, programmable multimode environments in cavity and circuit QED\cite{Vaidya2018MultimodeCavity,Ma2019DissipativeMott,Carusotto2020PhotonicMaterials} could be employed to obtain the short-time channels for such bosonic baths.

{\it Correlated impurities and large spin environments.}
We next test whether short-time local memory remains predictive in two settings beyond Gaussian bosonic baths: an interacting fermionic impurity in a metal, described by the Anderson impurity model, and a central spin coupled to a large, finite, {\it non-Gaussian} spin bath, for which long-time classical simulation is particularly challenging (Hamiltonians given in \cref{aim-setup,sec:2dqd-setup}).

For the Anderson model, we adopt the particle-hole-symmetric benchmark regime of numerically exact real-time studies,\cite{PhysRevLett.115.266802} with $U=8$, $\epsilon_d=-U/2$, a flatband hybridization of strength $\Gamma_\mathrm{hyb}=1$ and temperature $\beta^{-1}=0.02$. In this regime, the impurity carries a local moment whose spin relaxes slowly through virtual exchange with the Fermi sea, and the bath temperature $T=0.02\Gamma_\mathrm{hyb}$ lies above the Kondo temperature\cite{PhysRevB.87.195108,Hewson_1993} ($T_K\sim10^{-3}\,\Gamma_\mathrm{hyb}$).

Figure~\ref{fig:siam-central-spin}a shows the predicted relaxation of the impurity spin from $\rho(0)=|{\uparrow}\rangle\langle{\uparrow}|$ for a channel error $\epsilon=10^{-5}$ and three time steps $\Delta t$. Because the learned memory remains oscillatory over the accessible interval (\cref{fig:siam_2dqd_memory}a), we extrapolate the transfer tensors beyond $t_c$ with a sum of complex exponentials. Within $t\leq20$, where numerically exact reference dynamics are available, the predictions closely reproduce the relaxation for all three $\Delta t$, whereas truncating the memory at $t_c$ gives substantially larger long-time channel errors (\cref{fig:siam_truncation}). Beyond $t=20$, the three predictions continue an approximately exponential relaxation at a similar rate and differ in their stationary polarization by about $10^{-2}$, which we interpret as uncertainty in the predicted asymptote rather than as evidence for different decay laws (\cref{aim-setup}).

The isotropic central-spin model at zero field describes an electron spin in a quantum dot coupled to the surrounding nuclear spins.\cite{PhysRevB.67.195329,PhysRevLett.94.116601}
Rotational symmetry reduces the required dynamical information to the normalized autocorrelation $R_{zz}(t) = \expval{\hat{S}_z(t) \hat{S}_z}/\expval{\hat{S}_z^2}$, allowing the local channel to be reconstructed from a single independent trajectory and represented by a scalar transfer-tensor sequence. A rapid initial decay due to the Overhauser field is followed by a much slower decay.\cite{PhysRevB.74.205313} Finite baths maintain a non-decaying autocorrelation at zero field,\cite{PhysRevB.88.085323,PhysRevLett.120.220604} and rigorous bounds guarantee a nonzero long-time value for broad classes of coupling distributions but permit decay when many couplings are arbitrarily weak.\cite{PhysRevB.94.094308} Whether $R_{zz}(t)$ decays to zero in the thermodynamic limit therefore depends sensitively on the coupling distribution, and hence remains difficult to determine.\cite{PhysRevB.76.045312,PhysRevB.96.054415}

Reaching long times and the infinite-bath limit together requires separating persistent local dynamics from finite-environment effects. The scaled transfer tensors converge with bath size $N$ down to $\|T_n\|/\Delta t^2\approx10^{-4}$, but their tail at $t\approx100$--$150$ still varies with $N$ (\cref{fig:siam_2dqd_memory}b), so neither truncating nor extrapolating the memory of a single finite bath suffices. We instead combine two extrapolations: the memory of each finite bath, cut at $t_c$, propagates $R_{zz}^{(N)}(t)$ beyond the resolved interval, and the resulting trajectories are extrapolated in bath size independently at each time (\cref{sec:2dqd-setup}). For $t_c=100$--$150$ this gives a family of thermodynamic-limit autocorrelations $R_{zz}^{(\infty)}(t)$ (\cref{fig:siam-central-spin}b). For $t\le150$, the $t_c=150$ curve coincides by construction with the same extrapolation applied to the simulated data (black dashed), and the spread among cutoffs reflects the unresolved memory tail.

Even for $N\le199$ bath spins, the transfer tensors at $t\approx100$--$150$ have already reached the numerical floor of the simulated data, while their tail still changes with $N$. We therefore cannot determine precisely whether the autocorrelation decays to zero in the thermodynamic limit.
Our results nevertheless suggest that it does decay. For every cutoff, $R_{zz}^{(\infty)}(t)$ keeps decreasing up to $t=400$, from about $0.21$ at $t=100$ to $0.11$--$0.15$, without approaching a plateau, consistent with semiclassical analyses.\cite{PhysRevB.76.045312,PhysRevB.96.054415} 
This example is also a natural target for future quantum simulators, but only at much lower noise. Resolving transfer tensors of norm $\sim10^{-6}$ ($\|T_n\|/\Delta t^2\sim10^{-4}$ at $\Delta t=0.1$) requires trajectory errors $\epsilon\lesssim10^{-6}$, at least three orders of magnitude below the $\approx10^{-3}$ statistical uncertainty of the
present measurements (\cref{app:xy_calculations}).

{\it Conclusions and outlook.}
We have established a hybrid quantum--classical framework that uses noisy, short-time data from a quantum simulator to predict long-time open quantum dynamics with rigorous error bounds. Furthermore, we demonstrated the utility of this approach using 85 qubits on a Google Willow quantum processor. 
The quantum simulator only runs dynamics up to $t_c$, and once the local channels are measured, classical propagation to $t_f$ costs $O(t_f^2d^6/\Delta t^2)$ operations for a subsystem of dimension $d$, independent of the bath size. 
For $d=O(1)$, as is common for open quantum systems, both the quantum and classical components of the algorithm are efficient. 
We also show that this prediction task is $\BQP$-complete even when the local memory is short-lived, the condition that guarantees the accuracy of our method.

This approach opens new opportunities for using quantum simulators to study long-time relaxation, transport, and impurity dynamics of open quantum systems in regimes that may be classically intractable.
Current digital and analog quantum simulators are limited mainly by decoherence. 
Resolving long-lived memory, such as that of the central-spin model, would require trajectory errors several orders of magnitude below current hardware and shot noise, making open questions such as whether the central-spin autocorrelation decays in the thermodynamic limit concrete targets for future devices.
While we have yet to demonstrate a quantum advantage in practice, our results offer a new path for simulating open quantum system dynamics at lower cost than conventional approaches.

{\it AI statement.} Gemini 4, Claude (Fable 5.1 and Opus 5.5) and Codex (Astra 6 and Sol 6.1) assisted the authors with algorithmic implementations, programming, proof ideas, critical review, and manuscript preparation. The authors supervised all use and validated the outputs.

{\it Code and data availability.} The data supporting this study are provided in the main text and Appendices. The code and raw measurement records are available from the corresponding author upon request and will be made publicly available in the future.

{\it Acknowledgments.}
This work was supported by the U.S.\ Department of Energy, Office of Science, Accelerated Research in Quantum Computing Centers, Quantum Utility through Advanced Computational Quantum Algorithms, under Grant No. DE-SC0025572.
A.Z.\ was supported by the U.S.\ Department of Energy, Office of Fusion Energy Sciences, ``Foundations for quantum simulation of warm dense matter'' project, and the National Nuclear Security Administration’s Advanced Simulation and Computing Program.
L.P.L.\ acknowledges support from the UK Department for Business, Innovation, Science and Trade through the UK National Quantum Technologies Programme.
We thank Pedram Roushan for valuable feedback on the presentation of this work, Tong Jiang for help with Figure 1 and presentation, and Dima Abanin, Trond Andersen, Jordan Cotler, Jon Simon, Bill Huggins, Adam Kaufman, Tom O'Brien, Norm Yao, Zhelun Zhang, and Sajant Anand for helpful discussions.

The hardware data presented in this work were taken remotely on a 105-qubit Willow processor, with access provided via Google's Quantum Engine through the Willow Early Access Program. Calibration and support were provided by the Quantum Hardware Residency Program. We thank the Google Quantum AI team for providing the quantum systems and support that enabled these results. The views expressed in this work are solely those of the authors and do not reflect the policy of Google or the Google Quantum AI team.

This article has been authored by an employee of National Technology \& Engineering Solutions of Sandia, LLC under Contract No.\ DE-NA0003525 with the U.S.\ Department of Energy (DOE). The employee owns all right, title, and interest in and to the article and is solely responsible for its contents. The United States Government retains, and the publisher, by accepting the article for publication, acknowledges that the United States Government retains a non-exclusive, paid-up, irrevocable, worldwide license to publish or reproduce the published form of this article or allow others to do so, for United States Government purposes. The DOE will provide public access to these results of federally sponsored research in accordance with the DOE Public Access Plan \url{https://www.energy.gov/downloads/doe-public-access-plan}.

{\it Author contributions.}
R. Peng and J. Lee conceived the project and designed the study. R. Peng performed all necessary classical post-processing and numerical simulations with contributions from A. Zhao and L. P. Lindoy. A. Zhao performed the quantum experiments, with contributions from M. T. Solomon and E. Rosenberg, and the complexity-theoretic analysis.
J. Lee supervised the project. All authors contributed to the analysis and interpretation of the results and to the writing of the manuscript.

{\it Competing interests.} Authors declare no competing interests.

\bibliography{export}

\clearpage
\onecolumngrid

\appendix
\setcounter{figure}{0}
\renewcommand{\thefigure}{A\arabic{figure}}
\renewcommand{\theHfigure}{A\arabic{figure}}

\tableofcontents

\section{Reconstruction and prediction error bounds}\label{app:coarse}

\subsection{Setting and notation}\label{a-setting}

The subsystem Hilbert space $\mathbb C^d$ has dimension $d$. In the matrix
representation, an operator $\rho$ on $\mathbb C^d$ is represented by its row
vectorization, $\mkffvec(\rho)_{(i,j)}=\rho_{ij}$ where $(i,j)$ is a compound index, and a superoperator by a
$d^2\times d^2$ matrix. Let $\mathcal{T}_d$ be the set of $d^2\times d^2$ matrix
representations of superoperators. For $A\in\mathcal{T}_d$ we use the norms
\begin{equation}
  \mkffnorm{A}=\sigma_{\max}(A),\qquad \mkfffnorm{A}=\sqrt{\mkfftr(A^\dagger A)},\qquad
  \mkffnorm{A}\le\mkfffnorm{A}\le d\,\mkffnorm{A}.
  \label{a-norms}
\end{equation}
The spectral norm coincides with the induced Schatten $2\to2$ norm used in
Ref.\inlinecite{PerezGarcia2006}: with $\Phi_A$ the superoperator represented by $A$ and
$\mkfffnorm{\rho}=\sqrt{\mkfftr(\rho^\dagger\rho)}$,
\begin{equation}
  \|\Phi_A\|_{2\to2}=\sup_{\rho\ne0}\frac{\mkfffnorm{\Phi_A(\rho)}}{\mkfffnorm{\rho}}=\sigma_{\max}(A).
\end{equation}
These norms are related to the diamond norm by
\begin{equation}
  \tfrac1d\mkfffnorm{A}\le\|\Phi_A\|_\diamond\le d\mkffnorm{A}\le d\mkfffnorm{A}.
  \label{a-diamond}
\end{equation}
Define the traceless subspace and the restricted norm
\begin{equation}
  V_0=\{\rho\in\mathbb C^{d\times d}:\mkfftr\rho=0\},\qquad
  \mkffrnorm{A}=\sup_{\rho\in V_0,\,\rho\ne0}\frac{\mkfffnorm{A(\rho)}}{\mkfffnorm{\rho}}\le\mkffnorm{A} .
  \label{a-traceless}
\end{equation}
For positive trace-preserving $A$ one additionally has $\mkffrnorm{A}\le\sqrt{d/2}$, in
particular $\mkffrnorm{A}\le1$ for $d=2$ [see Ref.\inlinecite{PerezGarcia2006}, Theorem~III.1. Note that a general
$\rho\in V_0$ can be written as $\rho=H+iK$ with $H,K$ traceless Hermitian, and
$\mkfffnorm{A(\rho)}^2=\mkfffnorm{A(H)}^2+\mkfffnorm{A(K)}^2$, $\mkfffnorm{\rho}^2=\mkfffnorm{H}^2+\mkfffnorm{K}^2$,
so the supremum in \cref{a-traceless} equals its restriction to Hermitian $\rho$].
If $B\in\mathcal{T}_d$ is trace annihilating, $\mkfftr[B(\rho)]=0$ for all $\rho$, its range lies in
$V_0$, and
\begin{equation}
  \mkffnorm{AB}\le\mkffrnorm{A}\mkffnorm{B},\qquad\mkfffnorm{AB}\le\mkffrnorm{A}\mkfffnorm{B} .
  \label{a-restricted-product}
\end{equation}

For matrix sequences $A=\{A_n\}_{n\ge1}$ and $B=\{B_n\}_{n\ge1}$ define the causal
convolution
\begin{equation}
  [A*B]_n=\sum_{m=1}^{n-1}A_mB_{n-m}.
\end{equation}
It is associative but need not be commutative. The exact dynamical channels are
CPTP, $C_0=I$, and their transfer tensors satisfy [\cref{a-resolvent}]
\begin{equation}
  C=T+T*C=T+C*T,\qquad C_n=T_n+\sum_{m=1}^{n-1}T_mC_{n-m}=T_n+\sum_{m=1}^{n-1}C_{n-m}T_m .
  \label{a-exact-recursion}
\end{equation}
Let
\begin{equation}
  c=\sup_{n\ge0}\mkffnorm{C_n},\qquad\gamma=\sup_{n\ge0}\mkffrnorm{C_n},\qquad
  \Gamma_n=\sum_{m=0}^n\mkffrnorm{C_m},\qquad\Sigma_n=\sum_{m=1}^n\mkffnorm{T_m} .
  \label{a-exact-sums}
\end{equation}
By Theorems~II.1 and~II.4 of Ref.\inlinecite{PerezGarcia2006}, $1\le c\le\sqrt d$, and $c=1$ for unital
dynamics; $\gamma=1$ for $d=2$.

Approximate channels $\widetilde C_n$ are available on the data window $1\le n\le n_c$. Their
errors and learned transfer tensors are
\begin{gather}
  \varepsilon_n=\widetilde C_n-C_n,\qquad\varepsilon_{\le n}=\max_{1\le m\le n}\mkffnorm{\varepsilon_m},\qquad
  \varepsilon^{\mathrm F}_{\le n}=\max_{1\le m\le n}\mkfffnorm{\varepsilon_m},
  \label{a-data-error}\\
  \widetilde T_n=\widetilde C_n-\sum_{m=1}^{n-1}\widetilde T_m\widetilde C_{n-m}=\widetilde C_n-\sum_{m=1}^{n-1}\widetilde C_{n-m}\widetilde T_m,
  \qquad1\le n\le n_c,
  \label{a-learned-recursion}
\end{gather}
with $\widetilde C_0=I$ and $\varepsilon_0=0$. For $n>n_c$, $\widetilde T_n$ is a prescribed extension,
such as truncation or a fitted tail. Define
\begin{equation}
  \delta T_n=\widetilde T_n-T_n,\qquad\widetilde\Sigma_n=\sum_{m=1}^n\mkffnorm{\widetilde T_m},\qquad
  \delta\Sigma_{n_1,n_2}=\sum_{m=n_1}^{n_2}\mkffnorm{\delta T_m},\qquad
  \delta\Sigma^{\mathrm F}_{n_1,n_2}=\sum_{m=n_1}^{n_2}\mkfffnorm{\delta T_m} .
  \label{a-learned-sums}
\end{equation}
The unprojected forecast is the unique causal solution [\cref{a-resolvent}] of
\begin{equation}
  C^u=\widetilde T+\widetilde T*C^u=\widetilde T+C^u*\widetilde T,\qquad C^u_0=I,
  \label{a-unprojected}
\end{equation}
with error $E^u=C^u-C$. On the window, $1\le n\le n_c$, $C^u_n=\widetilde C_n$ and $E^u_n=\varepsilon_n$. 

\emph{Choi matrix and trace annihilation.} For $A\in\mathcal{T}_d$ define the
unnormalized Choi matrix, the partial trace over the output, and the Kronecker product as 
\begin{equation}
  [J(A)]_{(i,j),(k,l)}=A_{(i,k),(j,l)},\qquad[\mkfftr_{\mathrm{out}} J]_{jl}=\sum_kJ_{(k,j),(k,l)},\qquad [a\otimes b]_{(i,j),(k,l)}=a_{ik}b_{jl}.
  \label{eq:C_choi_convention}
\end{equation}
Since $J$ only permutes entries,
$\mkfffnorm{J(A)}=\mkfffnorm{A}$. The map $A$ is Hermitian preserving if and only if $J(A)=J(A)^\dagger$, completely positive if
and only if $J(A)\succeq0$, trace preserving if and only if $\mkfftr_{\mathrm{out}} J(A)=I_d$, and
trace annihilating if and only if $\mkfftr_{\mathrm{out}} J(A)=0$. Let $u=\mkffvec(I_d)/\sqrt d$. The vector $\mkffvec(I_d)^\dagger A$ has entries
$[\mkfftr_{\mathrm{out}} J(A)]_{jl}$, so $A$ is trace preserving if $u^\dagger A=u^\dagger$ and trace
annihilating if $u^\dagger A=0$. With $Q=I_{d^2}-uu^\dagger$,
\begin{equation}
  J(QA)=J(A)-\frac{I_d}{d}\otimes\mkfftr_{\mathrm{out}} J(A).
  \label{a-Q}
\end{equation}
Note that $Q^2=Q$, $Q^\dagger=Q$, and $\mkffnorm{Q}=1$. Hence for all $A\in\mathcal{T}_d$, $\mkffnorm{QA}\le\mkffnorm{A}$ and $\mkfffnorm{QA}\le\mkfffnorm{A}$. Furthermore, $\mkffnorm{AQ}=\mkffrnorm{A}$, hence  $\mkffrnorm{QA}=\mkffnorm{QAQ}\le\mkffnorm{AQ}=\mkffrnorm{A}$. 

Also note that, since every $C_n$ is CPTP, induction on \cref{a-exact-recursion} gives $T_n$ Hermitian preserving for all $n\geq 1$, $T_1$ trace preserving, and $T_n$ trace annihilating for $n\ge2$.

\emph{Standing assumptions.}
For $1\le n\le n_c$, $\widetilde C_n$ is CPTP. This can be enforced from raw estimates by one of the projections
of \cref{app:projection_maps}. Therefore, $\widetilde T_n$ is Hermitian preserving for $1\leq n\leq n_c$, $\widetilde T_1$ is trace preserving and $\widetilde T_n$ trace annihilating for $2\leq n\leq n_c$. For $n>n_c$ the extension $\widetilde T_n$ is Hermitian preserving, i.e. $J(\widetilde T_n)=J(\widetilde T_n)^\dagger$. Furthermore, $\widetilde T_n$ is made trace annihilating by $\widetilde T_n\mapsto Q\widetilde T_n$ [where $Q\widetilde T_n$ remains Hermitian preserving by \cref{a-Q}], hence $\delta T_n$ is trace annihilating for all $n\geq 1$. Note that projection by $Q$ never increases norms $\mkffnorm{\cdot}$, $\mkfffnorm{\cdot}$, and $\mkffrnorm{\cdot}$ for $\widetilde T$ and $\delta T$ [since $QT_n=T_n$ for $n\geq 2$, so that $Q\widetilde T_n-T_n=Q\delta T_n$]. Then by induction on \cref{a-unprojected}, for all $n\ge0$, $C^u_n$ is trace preserving and Hermitian preserving, and $E^u_n$ is trace annihilating. 

\subsection{Transfer-tensor reconstruction error}\label{sec:proof-transfer-tensor}

\begin{lemma}[Causal convolution resolvent]\label{a-resolvent}
If $A=B+B*A$, then
\begin{equation}
  A=B+B*B+B*B*B+\cdots=B+A*B .
  \label{a-neumann}
\end{equation}
For every matrix sequence $M$,
\begin{align}
  (I+A*)(I-B*)M&=(I-B*)(I+A*)M=M, \label{a-left-resolvent}\\
  M(I+*A)(I-*B)&=M(I-*B)(I+*A)=M . \label{a-right-resolvent}
\end{align}
These are causal identities: only finitely many terms contribute at a fixed index, so
no convergence assumption is needed.
\end{lemma}

\begin{proof}
Iterative substitution gives the series. At index $n$, a convolution with more than
$n$ positive-index factors vanishes, so the series is finite at every index. Expanding
the four products and using $A-B=B*A=A*B$ proves the identities.
\end{proof}

For any sequence $A=\{A_n\}_{n\ge0}$ of $d^2\times d^2$ matrices with $A_0=I$, define the
memory error convolved with the history $A$ on the left and on the right,
\begin{equation}
  z[A]=\delta T+A*\delta T,\qquad\bar z[A]=\delta T+\delta T*A .
  \label{a-z-definition}
\end{equation}
Under the standing assumptions $\delta T$ is trace annihilating, so $\bar z[A]$ is trace
annihilating for every $A$, and $z[A]$ is trace annihilating whenever every $A_n$ is trace
preserving. Let
\begin{equation}
  X=z[C^u],\qquad\bar X=\bar z[C^u],
  \label{a-X-definition}
\end{equation}
and let $Y$ and $\bar Y$ be the causal sequences defined by
\begin{equation}
  X=Y+Y*X,\qquad\bar X=\bar Y+\bar Y*\bar X.
  \label{a-Y-definition}
\end{equation}
Since $C^u$ is trace preserving,
$X$ and $\bar X$ are trace annihilating, and by induction on \cref{a-Y-definition} so are
$Y$ and $\bar Y$. On the window $1\leq n\leq n_c$, $X_n=z[\widetilde C]_n$ and
$\bar X_n=\bar z[\widetilde C]_n$, since $C^u=\widetilde C$.

\begin{theorem}[Transfer-tensor reconstruction error]\label{a-reconstruction}
For every $n\ge1$, componentwise,
\begin{gather}
  X=E^u-E^u*T,\qquad\bar X=E^u-T*E^u,
  \label{eq:X-definition}\\
  \delta T=X-\widetilde T*X=\bar X-\bar X*\widetilde T,
  \label{a-tensor-X}\\
  \delta T=Y-T*Y=\bar Y-\bar Y*T .
  \label{a-tensor-Y}
\end{gather}
On the data window $1\le n\le n_c$, where $E^u=\varepsilon$, \cref{eq:X-definition} reads
$X=\varepsilon-\varepsilon*T$ and $\bar X=\varepsilon-T*\varepsilon$, so with
$x_n=\varepsilon_{\le n}(1+\Sigma_{n-1})$,
\begin{equation}
  \mkffnorm{X_n}\le x_n,\qquad\mkffnorm{\bar X_n}\le x_n,\qquad1\le n\le n_c .
  \label{a-X-window}
\end{equation}
The same holds in the Frobenius norm with $\varepsilon_{\le n}$ replaced by
$\varepsilon^{\mathrm F}_{\le n}$. Consequently, for $1\le n\le n_c$,
\begin{equation}
  \mkffnorm{\delta T_n}\le\varepsilon_{\le n}(1+\Sigma_{n-1})(1+\widetilde\Sigma_{n-1}),
  \label{a-tensor-posterior}
\end{equation}
and the a priori bound
\begin{equation}
  \mkffnorm{\delta T_n}\le(1+\Sigma_{n-1})\,x_n(1+x_n)^{n-1}.
  \label{a-tensor-prior}
\end{equation}
\end{theorem}

\begin{proof}
Subtracting $C=T+C*T$ [\cref{a-exact-recursion}] from $C^u=\widetilde T+C^u*\widetilde T$
[\cref{a-unprojected}], and writing $C^u*\widetilde T-C*T=C^u*\delta T+E^u*T$, gives
$E^u=\delta T+C^u*\delta T+E^u*T=X+E^u*T$. Likewise, subtracting $C=T+T*C$ from
$C^u=\widetilde T+\widetilde T*C^u$ gives $E^u=\delta T+\delta T*C^u+T*E^u=\bar X+T*E^u$.
This proves \cref{eq:X-definition}.

Since $X=(I+C^u*)\,\delta T$ and $C^u=\widetilde T+\widetilde T*C^u$, applying
$I-\widetilde T*$ on the left [\cref{a-left-resolvent}] gives $\delta T=X-\widetilde T*X$.
Similarly, $\bar X=\delta T\,(I+*C^u)$, and applying $I-*\widetilde T$ on the right
[\cref{a-right-resolvent}] gives $\delta T=\bar X-\bar X*\widetilde T$. This proves
\cref{a-tensor-X}. Inserting $\widetilde T=T+\delta T$ into \cref{a-tensor-X} gives
\begin{equation}
  \delta T\,(I+*X)=X-T*X,\qquad(I+\bar X*)\,\delta T=\bar X-\bar X*T .
  \label{a-tensor-XY}
\end{equation}
By \cref{a-Y-definition} and \cref{a-resolvent}, $I-*Y$ inverts $I+*X$ on the right and
$X-X*Y=Y$; likewise, $I-\bar Y*$ inverts $I+\bar X*$ on the left and
$\bar X-\bar Y*\bar X=\bar Y$. Applying these inverses to \cref{a-tensor-XY} gives
$\delta T=(X-T*X)-(X-T*X)*Y=Y-T*Y$ and
$\delta T=(\bar X-\bar X*T)-\bar Y*(\bar X-\bar X*T)=\bar Y-\bar Y*T$, which is
\cref{a-tensor-Y}.

On the window, triangle inequality gives
$\mkffnorm{X_n}\le\mkffnorm{\varepsilon_n}+\sum_{m=1}^{n-1}\mkffnorm{\varepsilon_m}\mkffnorm{T_{n-m}}\le x_n$,
and likewise for $\bar X_n$ and in the Frobenius norm, which is \cref{a-X-window}. Since
$x_m\le x_n$ for $m\le n$, \cref{a-tensor-X} gives
\begin{equation}
  \mkffnorm{\delta T_n}\le\mkffnorm{X_n}+\sum_{m=1}^{n-1}\mkffnorm{\widetilde T_m}\mkffnorm{X_{n-m}}
  \le(1+\widetilde\Sigma_{n-1})\,x_n ,
\end{equation}
which is \cref{a-tensor-posterior}. For the a priori bound, iterating $Y=X-Y*X$ gives
$Y=X-X*X+X*X*X-\cdots$, which is finite at every index. There are $\binom{n-1}{k-1}$
ordered compositions of $n$ into $k$ positive parts, so for $1\le n\le n_c$
\begin{equation}
  \mkffnorm{Y_n}\le\sum_{k=1}^n\sum_{\substack{m_1+\cdots+m_k=n\\m_i\ge1}}
  \mkffnorm{X_{m_1}}\cdots\mkffnorm{X_{m_k}}
  \le\sum_{k=1}^n\binom{n-1}{k-1}x_n^k=x_n(1+x_n)^{n-1}.
\end{equation}
The right-hand side is nondecreasing in $n$, so \cref{a-tensor-Y} gives
\begin{equation}
  \mkffnorm{\delta T_n}\le\mkffnorm{Y_n}+\sum_{m=1}^{n-1}\mkffnorm{T_m}\mkffnorm{Y_{n-m}}
  \le(1+\Sigma_{n-1})\,x_n(1+x_n)^{n-1},
\end{equation}
which is \cref{a-tensor-prior}.
\end{proof}
\begin{remark}[Size of the amplification]\label{a-memory-kernel}
The factors $1+\Sigma_{n-1}$ in \cref{a-tensor-posterior}
stay of order one as $\Delta t\to0$, although each sums $t_{n-1}/\Delta t$ terms. For
$n\ge1$, $T_{n+1}=\Delta t^2K_n$, where $K_n=\mathcal K(n\Delta t)+O(\Delta t)$ is the
discrete memory kernel~\cite{10.1063/5.0293127} [cf.\ \cref{eq:C_Kpositive}], and
$T_1=C_1$ is trace preserving with
$1\le\mkffnorm{T_1}\le1+\Delta t\mkffnorm{\mathcal L_S}+O(\Delta t^2)$. Hence, at fixed $t_n$,
\begin{equation}
  2\le1+\Sigma_n\le2+\Delta t\mkffnorm{\mathcal L_S}+\Delta t\int_0^{t_{n-1}}\mkffnorm{\mathcal K(s)}\,ds+O(\Delta t^2),
\end{equation}
and $\widetilde\Sigma_n\le\Sigma_n+\delta\Sigma_{1,n}$ also stays order one if $\delta\Sigma_{1,n}$ is small. The amplification factor in
\cref{a-tensor-posterior} is therefore close to $4$ when $\Delta t\mkffnorm{\mathcal L_S}$,
$\Delta t\int_0^{t_n}\mkffnorm{\mathcal K(s)}\,ds$ and $\delta\Sigma_{1,n-1}$ are small, so
that $\mkffnorm{\delta T_n}/\Delta t^2$ scales as $\varepsilon_{\le n}/\Delta t^2$, as used
in the main text and in \cref{sec:sbm-setup,aim-setup}.

Since $(1+x_n)^{n-1}\le e^{(n-1)x_n}$, \cref{a-tensor-prior} also gives
\begin{equation}
  \mkffnorm{\delta T_n}\le e\,(1+\Sigma_{n-1})^2\,\varepsilon_{\le n}
  \qquad\text{whenever}\qquad (n-1)\,x_n\le1 .
  \label{a-tensor-ceiling}
\end{equation}
If the memory is summable, $\Sigma_\infty=\sum_{m\ge1}\mkffnorm{T_m}<\infty$, the constant
is at most $e(1+\Sigma_\infty)^2$ uniformly in $n$. Memory decay does not remove the
condition on $n$, however: the data errors do not decay, and their accumulation over
$n$ steps produces the factor $(1+x_n)^{n-1}$.
\end{remark}

\subsection{Unprojected prediction error}\label{app:proof-forecast}

We now bound the error of the unprojected forecast $C^u$ of \cref{a-unprojected}. Under the
standing assumptions $C^u_n$ is trace preserving for every $n$, but
not necessarily completely positive. \cref{b-margin-size} shows that the CP defect is controlled by
the error itself, and \cref{app:proof-forecast-projected} discusses when a correction is needed.

For $\ell\ge1$ and $x\ge0$ write
\begin{equation}
  G_\ell(x)=\sum_{r=0}^{\ell-1}x^r=
  \begin{cases}(x^\ell-1)/(x-1),&x\ne1,\\ \ell,&x=1.\end{cases}
  \label{a-geometric}
\end{equation}

\begin{proposition}[Discrete Gronwall-type inequality]\label{lem:gronwall}
Let $W_{n_0},W_{n_0+1},\dots\ge0$ satisfy $W_n\le\max\{W_{n-1},\,a+bW_{n-1}\}$ for
$n>n_0$, with $a,b\ge0$. Then, for $m\ge1$,
\begin{equation}
  W_{n_0+m}\le\max\bigl\{W_{n_0},\;b^mW_{n_0}+a\,G_m(b)\bigr\}.
\end{equation}
If $b<1$, then $W_{n_0+m}\le\max\{W_{n_0},\,a/(1-b)\}$.
\end{proposition}

\begin{proof}
Let $f(x)=a+bx$ and $g(x)=\max\{x,f(x)\}$, both nondecreasing. By induction
$W_{n_0+m}\le g^{\circ m}(W_{n_0})$ and $f^{\circ m}(x)=b^mx+aG_m(b)$. If $f(x)\le x$,
then $f^{\circ m}(x)\le x$ for all $m$ and $g^{\circ m}(x)=x$. If $f(x)>x$, then
$f^{\circ m}(x)$ is nondecreasing in $m$, so $g(f^{\circ(m-1)}(x))=f^{\circ m}(x)$ and
$g^{\circ m}(x)=f^{\circ m}(x)$. In both cases
$g^{\circ m}(x)=\max\{x,f^{\circ m}(x)\}$. If $b<1$,
$aG_m(b)=(1-b^m)a/(1-b)$, so $b^mW_{n_0}+aG_m(b)$ is a convex combination of
$W_{n_0}$ and $a/(1-b)$.
\end{proof}

For any sequence $A=\{A_n\}_{n\ge0}$ of $d^2\times d^2$ matrices with $A_0=I$, define
\begin{equation}\label{eqn:a-defn-DA}
  D[A]=\widetilde T+\widetilde T*A-A .
\end{equation}
Under the standing assumptions, $D[A]$ is trace annihilating whenever every $A_n$, $n\ge0$,
is trace preserving.

\begin{lemma}[Error representations]\label{a-error-representations}
The sequences $X$, $\bar X$, $Y$, $\bar Y$ of \cref{a-X-definition,a-Y-definition} satisfy
\begin{gather}
  Y=z[C],\qquad\bar Y=\bar z[C]=D[C],
  \label{a-Y-z}\\
  E^u=X+X*C=\bar X+C*\bar X,
  \label{a-Z-representation}\\
  E^u=Y+Y*C^u=\bar Y+C^u*\bar Y,
  \label{eq:a-y-master}\\
  Y=E^u-E^u*\widetilde T,\qquad\bar Y=E^u-\widetilde T*E^u .
  \label{a-Y-data}
\end{gather}
In particular, on the data window $1\le n\le n_c$, where $E^u=\varepsilon$,
$\bar Y=\varepsilon-\widetilde T*\varepsilon$.
\end{lemma}

\begin{proof}
By \cref{a-tensor-Y}, $\delta T=(I-T*)\,Y=\bar Y\,(I-*T)$. Since $C=T+T*C$, applying
$I+C*$ on the left [\cref{a-left-resolvent}] and $I+*C$ on the right
[\cref{a-right-resolvent}] gives $Y=\delta T+C*\delta T=z[C]$ and
$\bar Y=\delta T+\delta T*C=\bar z[C]$. Moreover,
$D[C]=\widetilde T+\widetilde T*C-C=\delta T+\delta T*C+(T+T*C-C)=\bar z[C]$. This proves
\cref{a-Y-z}.

By \cref{eq:X-definition}, $X=E^u(I-*T)$ and $\bar X=(I-T*)\,E^u$. Applying $I+*C$ on the
right and $I+C*$ on the left [\cref{a-resolvent}] gives \cref{a-Z-representation}.

By \cref{a-Y-definition}, $X=Y\,(I+*X)$, and by \cref{a-resolvent},
$\bar X=\bar Y+\bar X*\bar Y=(I+\bar X*)\,\bar Y$. Since $X+X*C=\bar X+C*\bar X=E^u$ and
$C+E^u=C^u$,
\begin{align}
  E^u&=X(I+*C)=Y(I+*X)(I+*C)=Y+Y*(X+C+X*C)=Y+Y*C^u,\notag\\
  E^u&=(I+C*)\,\bar X=(I+C*)(I+\bar X*)\,\bar Y=\bar Y+(\bar X+C+C*\bar X)*\bar Y=\bar Y+C^u*\bar Y,\notag
\end{align}
which is \cref{eq:a-y-master}. Finally, since $C^u=\widetilde T+\widetilde T*C^u$, applying
$I-*\widetilde T$ on the right and $I-\widetilde T*$ on the left of \cref{eq:a-y-master}
[\cref{a-resolvent}] gives \cref{a-Y-data}.
\end{proof}

Recall from \cref{a-reconstruction} that for $1\leq n\leq n_c$,  $\mkffnorm{\bar X_n}\le x_n=\varepsilon_{\le n}(1+\Sigma_{n-1})$. Let
\begin{align}
&\bar X^<_{\max}=\max_{1\le m\le n_c}\mkffnorm{\bar X_m},\qquad
  M^{(1)}_n=\sum_{m=2}^n\min\{m-1,n_c-1\}\mkffnorm{\widetilde T_m}\leq (n_c-1)\widetilde\Sigma_n\\
  &\chi_n=\mkffnorm{\bar X_{n_c}}+\bar X^<_{\max}M^{(1)}_n\leq x_{n_c}\left(1+M_n^{(1)}\right).
  \label{eq:chi}
\end{align}

\begin{lemma}[Memory error on an arbitrary history]\label{lem:ZA}
Let $A=\{A_n\}_{n\ge0}$ be a sequence of $d^2\times d^2$ matrices with $A_0=I$, and $\bar z[A]$ defined in \cref{a-z-definition}.
For $n>n_c$
\begin{equation}
  \bar z[A]_n=\bar X_{n_c}A_{n-n_c}+\sum_{m=1}^{n_c-1}\bar X_m\Bigl[\sum_{l=n_c-m+1}^{n-m}\widetilde T_lA_{n-m-l}-D[A]_{n-m}\Bigr]
  +\delta T_n+\sum_{m=n_c+1}^{n-1}\delta T_mA_{n-m},
  \label{eqn:ZA_ge}
\end{equation}
in which $A_k$ enters explicitly only with $k\le n-n_c$. Consequently, with $a_n=\max_{0\le k\le n}\mkffnorm{A_k}$, for $n>n_c$
\begin{equation}
  \mkffnorm{\bar z[A]_n-\delta T_n}\le a_{n-n_c}\bigl(\chi_n+\delta\Sigma_{n_c+1,n-1}\bigr)+\sum_{m=1}^{n_c-1}\mkffnorm{\bar X_m}\,\mkffnorm{D[A]_{n-m}} .
  \label{eqn:ZA_bound}
\end{equation}
If every $A_n$ is trace preserving, $D[A]$ is trace annihilating, and $\mkffnorm{\bar X_m}$ in the last sum may be replaced by
$\mkffrnorm{\bar X_m}$.
\end{lemma}

\begin{proof}
For $n>n_c$, split
$\bar z[A]_n=\delta T_n+\sum_{m=n_c+1}^{n-1}\delta T_mA_{n-m}+\sum_{m=1}^{n_c}\delta T_mA_{n-m}$.
By \cref{a-tensor-X}, the last sum is
\begin{align}
  \sum_{m=1}^{n_c}\delta T_mA_{n-m}
  &=\sum_{m=1}^{n_c}\bar X_mA_{n-m}-\sum_{m=1}^{n_c}\sum_{l=1}^{m-1}\bar X_l\widetilde T_{m-l}A_{n-m}\notag\\
  &=\bar X_{n_c}A_{n-n_c}+\sum_{m=1}^{n_c-1}\bar X_m\Bigl[A_{n-m}-\sum_{l=1}^{n_c-m}\widetilde T_lA_{n-m-l}\Bigr]\notag\\
  &=\bar X_{n_c}A_{n-n_c}+\sum_{m=1}^{n_c-1}\bar X_m\Bigl[\sum_{l=n_c-m+1}^{n-m}\widetilde T_lA_{n-m-l}-D[A]_{n-m}\Bigr],
\end{align}
since $D[A]=\widetilde T+\widetilde T*A-A$ reads $A_k=\sum_{l=1}^k\widetilde T_lA_{k-l}-D[A]_k$. This gives
\cref{eqn:ZA_ge}. In its first term the index of $A$ is $n-n_c$; in the double sum $l\ge n_c-m+1$, so
$n-m-l\le n-n_c-1$; and in the last sum $m\ge n_c+1$, so $n-m\le n-n_c-1$. For the norm bound,
\begin{equation}
  \mkffnorm{\sum_{m=1}^{n_c-1}\bar X_m\sum_{l=n_c-m+1}^{n-m}\widetilde T_lA_{n-m-l}}
  \le\bar X^<_{\max}a_{n-n_c}\sum_{m=1}^{n_c-1}\sum_{l=n_c-m+1}^{n-m}\mkffnorm{\widetilde T_l},
\end{equation}
and for fixed $l$ the number of $m\in\{1,\dots,n_c-1\}$ with
$n_c-m+1\le l\le n-m$ is at most $\min\{l-1,n_c-1\}$, so the double sum is at most
$M^{(1)}_n$. The remaining terms are bounded by $a_{n-n_c}\mkffnorm{\bar X_{n_c}}$ and
$a_{n-n_c}\delta\Sigma_{n_c+1,n-1}$.
\end{proof}

\begin{remark}[Frobenius norm]\label{rem:frobenius-residual}
Every term in \cref{eqn:ZA_ge} is a product containing at least one error factor ($\bar X_m$,
$\delta T_m$ or $D[A]_{n-m}$). Since
$\|M_1\cdots M_k\|_{\rm F}\le\|M_i\|_{\rm F}\prod_{j\ne i}\|M_j\|$ for any $i$,
the proof goes through with the Frobenius norm on one error factor of each product
and the spectral norm on the remaining factors. For the product of two errors,
$\bar X_m D[A]_{n-m}$, we place it on $D[A]_{n-m}$ and bound $\bar X_m$ by
$\|\bar X_m\|_0$ using the second inequality in \cref{a-restricted-product}:
\begin{equation}
  \mkfffnorm{\bar z[A]_n-\delta T_n}\le a_{n-n_c}\bigl(\chi^{\mathrm F}_n+\delta\Sigma^{\mathrm F}_{n_c+1,n-1}\bigr)+\sum_{m=1}^{n_c-1}\mkffrnorm{\bar X_m}\,\mkfffnorm{D[A]_{n-m}}
  \label{a-ZA-bound-F}
\end{equation}
for trace-preserving $A$, with
$\chi^{\mathrm F}_n=\mkfffnorm{\bar X_{n_c}}+\bar X^{<}_{\max,\mathrm F}M^{(1)}_n$ and
$\bar X^{<}_{\max,\mathrm F}=\max_{m\le n_c}\mkfffnorm{\bar X_m}\le x^{\mathrm F}_{n_c}:=\varepsilon^{\mathrm F}_{\le n_c}(1+\Sigma_{n_c-1})$;
$a_{n-n_c}$ and $M^{(1)}_n$ keep the spectral norm.
\end{remark}

Define scalars
\begin{equation}
  y_n=\max_{1\le m\le n}\mkffnorm{Y_m},\qquad c^u_n=\max_{0\le k\le n}\mkffnorm{C^u_k}.
  \label{a-scalars}
\end{equation}
By \cref{a-Y-z} and \cref{a-restricted-product}, $y_n\le\min\{c\,\delta\Sigma_{1,n},\,\Gamma_{n-1}\max_{1\le m\le n}\mkffnorm{\delta T_m}\}$. 

\begin{theorem}[Prediction error]\label{a-unprojected-coarse} One has the following bounds for $\mkffnorm{E^u}$:
\begin{enumerate}
\item[(a)] For every $n\ge1$,
\begin{equation}
  \mkffnorm{E^u_n}\le e^{u,(1)}_n:=y_n(1+y_n)^{n-1}+c\bigl[(1+y_n)^{n-1}-1\bigr].
  \label{a-eu1}
\end{equation}
\item[(b)] For $n>n_c$, with $c^u_{n-n_c}$ computed from the forecast,
\begin{equation}
  \mkffnorm{E^u_n}\le e^{u,(2)}_n:=\Gamma_{n-1}\max\bigl\{x_{n_c},\;c^u_{n-n_c}\bigl(\chi_n+\delta\Sigma_{n_c+1,n}\bigr)\bigr\}.
  \label{a-eu2}
\end{equation}
Without reference to the forecast, with $\ell_n=\lfloor(n-1)/n_c\rfloor$,
\begin{equation}
  \max_{1\le k\le n}\mkffnorm{E^u_k}\le\max\bigl\{w_{n},\;B_n^{\,\ell_n}\,w_{n}+cB_n\,G_{\ell_n}(B_n)\bigr\},
  \label{a-eu2-gronwall}
\end{equation}
where
\begin{equation}
B_n=\Gamma_{n-1}(\chi_n+\delta\Sigma_{n_c+1,n}),\qquad w_n=\Gamma_{n-1}\,x_{n_c}.
  \label{a-Bn}
\end{equation}
In particular, if $B_n<1$,
\begin{equation}
  \max_{1\le k\le n}\mkffnorm{E^u_k}\le\max\left\{w_{n},\;\frac{cB_n}{1-B_n}\right\}.
  \label{a-eu2-prior}
\end{equation}
\end{enumerate}
Bound~(b) also holds in the Frobenius norm: Replacing $\chi_n$, $\delta\Sigma$ with $\chi^{\mathrm F}_n$, $\delta\Sigma^{\mathrm F}$ gives $B_n^\mathrm{F}$, and replacing $x_{n_c}$ with $x_{n_c}^\mathrm{F}$ gives $w^{\mathrm F}_n$, while keeping the spectral norms $c$,
$c^u$ and $\Gamma$.
\end{theorem}

\begin{proof}
(a) By \cref{a-Y-definition} and \cref{a-resolvent}, $X=Y+Y*Y+Y*Y*Y+\cdots$. Counting
ordered compositions as in the proof of \cref{a-reconstruction} gives
$\mkffnorm{X_n}\le y_n(1+y_n)^{n-1}$. By \cref{a-Z-representation}, $E^u=X+X*C$, so
\begin{equation}
  \mkffnorm{E^u_n}\le y_n(1+y_n)^{n-1}+c\sum_{m=1}^{n-1}y_m(1+y_m)^{m-1}
  \le y_n(1+y_n)^{n-1}+c\bigl[(1+y_n)^{n-1}-1\bigr].
\end{equation}

(b) By \cref{a-Z-representation} and \cref{a-restricted-product}, since $\bar X$ is trace
annihilating,
\begin{equation}
  \mkffnorm{E^u_n}\le\mkffnorm{\bar X_n}+\sum_{m=1}^{n-1}\mkffrnorm{C_{n-m}}\mkffnorm{\bar X_m}
  \le\Gamma_{n-1}\max_{m\le n}\mkffnorm{\bar X_m}.
  \label{a-eu-Xbar}
\end{equation}
For $m\le n_c$, \cref{a-X-window} gives $\mkffnorm{\bar X_m}\le x_{n_c}$. For $m>n_c$,
\cref{lem:ZA} with $A=C^u$, for which $a_{m-n_c}=c^u_{m-n_c}$ and $D[C^u]=0$ by
\cref{a-unprojected}, gives
\begin{equation}
  \mkffnorm{\bar X_m}\le\mkffnorm{\delta T_m}+c^u_{m-n_c}\bigl(\chi_m+\delta\Sigma_{n_c+1,m-1}\bigr)
  \le c^u_{m-n_c}\bigl(\chi_m+\delta\Sigma_{n_c+1,m}\bigr),
  \label{a-Xbar-beyond}
\end{equation}
using $c^u_{m-n_c}\ge1$. Since $\Gamma_{m-1}$, $c^u_{m-n_c}$, $\chi_m$ and
$\delta\Sigma_{n_c+1,m}$ are nondecreasing in $m$, this gives \cref{a-eu2}.

Let $e_m=\max_{k\le m}\mkffnorm{E^u_k}$. Since $C^u=C+E^u$, $c^u_{m-n_c}\le c+e_{m-n_c}$, and
\cref{a-eu-Xbar,a-Xbar-beyond} give, for every $m>n_c$,
\begin{equation}
  \mkffnorm{E^u_m}\le\Gamma_{m-1}\max\bigl\{x_{n_c},\,c^u_{m-n_c}(\chi_m+\delta\Sigma_{n_c+1,m})\bigr\}
  \le\max\bigl\{w_m,\,(c+e_{m-n_c})B_m\bigr\}.
  \label{a-block-recursion}
\end{equation}
The error at step $m$ is thus fed back only from steps $k\le m-n_c$. Fix $n>n_c$, and for
$n_c\le m\le n$ let $e'_m=\max\{e_m,w_n\}$, which is nondecreasing in $m$. On the window
$e_{n_c}=\varepsilon_{\le n_c}\le x_{n_c}\le w_n$, so $e'_{n_c}=w_n$. 

Let $m_k=\min\{(k+1)n_c,n\}$, and a block $b_k=\{m:kn_c<m\leq m_k\}$ and $W_k=e'_{m_k}$ for $0\le k\le\ell_n$. Then
$W_0=e'_{n_c}=w_n$, $W_{\ell_n}=e'_n$, and $W_{k-1}=e'_{kn_c}$ for $1\le k\le\ell_n$. For $m\in b_k$, $m-n_c\le kn_c$, so $e_{m-n_c}\le W_{k-1}=\max\{e_{kn_c},w_n\}$, and since $w_m\le w_n$ and $B_m\le B_n$,
\cref{a-block-recursion} gives
\begin{equation}
  e'_m=\max\{e_m,w_n\}\leq\max\{e_{m-1},w_n,cB_m+e_{m-n_c}B_m\}\le\max\bigl\{e'_{m-1},\,cB_n+B_nW_{k-1}\bigr\}.
\end{equation}
Within $b_k$, $cB_n+B_nW_{k-1}$ is constant, hence $e'_m\leq\max\{W_{k-1},cB_n+B_nW_{k-1}\}$ for all $m\in b_k$. Therefore
$W_k=e'_{m_k}\le\max\{W_{k-1},\,cB_n+B_nW_{k-1}\}$. \Cref{lem:gronwall} applied to $W_0,W_1,\dots$ with
$a=cB_n$, $b=B_n$ and $n_0=0$ gives \cref{a-eu2-gronwall,a-eu2-prior}, since $e_n\le e'_n=W_{\ell_n}$.

The Frobenius versions follow from the same steps, using the second inequality in
\cref{a-restricted-product}, the Frobenius form of \cref{a-X-window},
\cref{rem:frobenius-residual} with $A=C^u$, and
$c^u_{m-n_c}\le c+\max_{k\le m-n_c}\mkfffnorm{E^u_k}$.
\end{proof}

\begin{remark}[Comparison of the bounds]\label{a-compare}
Neither bound dominates the other. Bound~(a) has no factor $\Gamma_{n-1}$, so it can be much
smaller than \cref{a-eu2-gronwall} when relaxation is slow, where $B_n$ grows with $n$.
Bound~(a) still grows with $n$, through $(1+y_n)^{n-1}$: for $(n-1)y_n\le1$ it gives
$e^{u,(1)}_n\le[e+(e-1)c(n-1)]\,y_n$, and beyond that it grows like $e^{(n-1)y_n}$.

Bound~(b) is uniform in $n$ when $B_\infty=\lim_{n\to\infty}B_n<1$. This requires
the exact dynamics to relax, $\Gamma_\infty<\infty$, the extension error to be
summable, $\delta\Sigma_{n_c+1,\infty}<\infty$, the extended memory $\widetilde T$ to be summable, $M_\infty^{(1)}\leq n_c\widetilde\Sigma_\infty<\infty$ [so that $\chi_\infty<\infty$]; then \cref{a-eu2-prior} gives
$\mkffnorm{E^u_n}\le\max\{w_\infty,\,cB_\infty/(1-B_\infty)\}$ for all $n$. For exact
relaxation $\mkffrnorm{C(t)}\le ae^{-t/\tau_{\rm rel}}$ ($t\ge\Delta t$),
$\Gamma_\infty\le 1+a\tau_{\rm rel}/\Delta t$. If $B_n=1$, \cref{a-eu2-gronwall} still holds with $\max_{1\leq k\leq n}\mkffnorm{E^u_k}\leq w_n+c\,\ell_n$ with
$\ell_n=\lfloor(n-1)/n_c\rfloor=\lceil(n-n_c)/n_c\rceil$. If $B_n>1$, \cref{a-eu2-gronwall} holds but grows like $B_n^{\,\ell_n}$. 
For $n_c<n\le2n_c$ there is no feedback at all, since $c^u_{n-n_c}$ involves only the CPTP data channels.

\end{remark}

\subsection{Sample complexity}\label{sec:forecast-main-a}

Let $t_c=n_c\Delta t$ be the cutoff time and $t_f=n_f\Delta t$ the time at which we
evaluate a prediction. We assume access to the global dynamics
$\mathcal U(t):\rho\mapsto\mathcal U(t)[\rho]$ for controllable times $t\ge0$, a fixed
initial bath state independent of the subsystem, and arbitrary $\mathrm{U}(d)$ operations on
the subsystem before and after the dynamics. Let
$M^{(1)}_{\rm ex}=\sum_{m=2}^{n_c}(m-1)\mkffnorm{T_m}$ be the first moment of the exact memory
on the learning window, and $c$ defined in \cref{a-exact-sums}.

\begin{theorem}[End-to-end sample complexity]\label{thm:shot-forecast-final}
Fix $\epsilon,\delta\in(0,1)$, write $\Gamma=\Gamma_{n_f-1}$ and $\Sigma=\Sigma_{n_c}$,
and suppose we can choose a cutoff $1\le n_c< n_f$ such that
\begin{equation}
  3cd\Gamma\tau^\mathrm{F}\le\epsilon,\qquad
  \tau^{\mathrm F}=\sum_{m=n_c+1}^{n_f}\mkfffnorm{T_m}
  \label{a-cutoff}
\end{equation}
holds. There exists a quantum algorithm that queries $\mathcal U(t)$ only for $t\in[0,t_c]$,
makes a total of at most
\begin{equation}
  N=O\!\left(\left[\frac{c^2d^8\Gamma^2(1+\Sigma)^2(1+M^{(1)}_{\rm ex})^2\,n_c}{\epsilon^2}
  +\frac{c\,d^7\Gamma(1+\Sigma)^3\,n_c^3}{\epsilon}\right]\log\frac{d^2n_c}{\delta}\right)
  \label{a-sample-N}
\end{equation}
measurements, and outputs a classical description of the forecast $C^u_n$ of \cref{a-unprojected} and of its Frobenius projections $\check C_{n}=\mathrm{Proj}_{\mathcal{CPTP}_d}(C^u_n)$, $1\leq n\leq n_f$, on
$\mathbb C^d$ such that with
probability at least $1-\delta$,
\begin{equation*}
  \max_{1\le n\le n_f}\bigl\|\Phi_{C^u_n}-\Phi_{C_n}\bigr\|_\diamond\le\epsilon
  \qquad\text{and}\qquad
  \max_{1\le n\le n_f}\bigl\|\Phi_{\check C_n}-\Phi_{C_n}\bigr\|_\diamond\le\epsilon .
\end{equation*}
For a subsystem of $s=\log_2d$ qubits, only $s$-qubit stabilizer initial states and $s$-qubit Clifford measurements are required.
\end{theorem}

Since $M^{(1)}_{\rm ex}\le(n_c-1)\Sigma$ and $c\le\sqrt d$, \cref{a-sample-N} is never
larger than $O(d^{9}n_c^3(1+\Sigma)^4\Gamma^2\epsilon^{-2}\log(d^2n_c/\delta))$, and
for memory that has decayed well before $t_c$ the $\epsilon^{-2}$ term is linear in
$n_c$. The bound $\Gamma=\Gamma_{n_f-1}\le1+(n_f-1)\sqrt{d/2}$ always holds, although for
genuinely dissipative dynamics we expect $\Gamma_{n_f-1}$ to be bounded by some $n_f$-independent constant. All
classical postprocessing acts on the subsystem only and costs $\mathrm{poly}(d,N,n_f)$.

\begin{proof}
For each $1\le n\le n_c$ we perform standard single-copy channel tomography on the
subsystem and replace the estimate by its Frobenius projection onto $\mathcal{CPTP}_d$,
\cref{eq:proj-fro}. By \cref{b-variational} this does not increase the distance
to $C_n$, so it suffices that the raw estimate satisfies $\mkfffnorm{\widetilde C^{\mathrm{raw}}_n-C_n}\le\eta$
for all $1\le n\le n_c$, with $\eta>0$ to be determined. To guarantee success probability
at least $1-\delta$, we let each tomography fail with probability at most $\delta/n_c$ and
take a union bound. Summing over all time steps gives the sample
complexity~\cite{SurawyStepney2022,oufkir2023sample}
\begin{equation}\label{eq:forecast-single-copy-tomography}
  N=n_c\times O\!\left(\frac{d^6}{\eta^2}\log\frac{d^2n_c}{\delta}\right).
\end{equation}
If
$d=2^s$, a two-design for the initial states and measurements suffice to perform channel tomography, such as that generated by the $s$-qubit Clifford group.
The data are now CPTP, and beyond $n_c$ we truncate, $\widetilde T_n=0$, so the standing
assumption holds.

Condition on the successful event. Then $x^{\mathrm F}_{n_c}\le x^{\mathrm F}:=\eta(1+\Sigma)$.
Beyond the window $\widetilde T_m=0$ and $\delta T_m=-T_m$, so $M^{(1)}_n=\widetilde M^{(1)}$ and
$\chi^{\mathrm F}_n+\delta\Sigma^{\mathrm F}_{n_c+1,n}\le S$ for $n\le n_f$, where
\begin{equation}
  S=x^{\mathrm F}(1+\widetilde M^{(1)})+\tau^{\mathrm F},\qquad
  \widetilde M^{(1)}=\sum_{m=2}^{n_c}(m-1)\mkffnorm{\widetilde T_m}.
\end{equation}
Hence $B^{\mathrm F}_n\le\Gamma S$ and, since $S\ge x^{\mathrm F}$, $w^{\mathrm F}_n\le\Gamma S$
for $n_c<n\le n_f$. Since $c\ge1$, the Frobenius form of \cref{a-eu2-prior} gives, whenever
$\Gamma S<1$,
\begin{equation}
  \max_{n\le n_f}\mkfffnorm{E^u_n}\le\frac{c\,\Gamma S}{1-\Gamma S}.
  \label{a-EuF}
\end{equation}
For every $1\le n\le n_f$, \cref{b-variational} gives
$\mkfffnorm{\check C_n-C_n}\le\mkfffnorm{E^u_n}$, so by \cref{a-diamond} both
$\|\Phi_{C^u_n}-\Phi_{C_n}\|_\diamond$ and $\|\Phi_{\check C_n}-\Phi_{C_n}\|_\diamond$
are at most $d$ times the right-hand side of \cref{a-EuF}, uniformly in $n\le n_f$,
hence at most $\epsilon$ if $\Gamma S\le\epsilon/(cd+\epsilon)$. Since $2(cd+\epsilon)\le3cd$, it
suffices that $ \Gamma\tau^{\mathrm F}\le\epsilon/(3cd)$ and
$\Gamma x^{\mathrm F}(1+\widetilde M^{(1)})\le\epsilon/(3cd)$.

The first is the cutoff condition~\eqref{a-cutoff}. For the second,
$\widetilde M^{(1)}\le M^{(1)}_{\rm ex}+\sum_{m=2}^{n_c}(m-1)\mkffnorm{\delta T_m}$, and
\cref{a-tensor-ceiling} gives $\mkffnorm{\delta T_m}\le e(1+\Sigma)^2\eta$ whenever
$n_c(1+\Sigma)\eta\le1$ [then $(m-1)x_m\le1$]. Hence
$\widetilde M^{(1)}\le M^{(1)}_{\rm ex}+\tfrac e2n_c^2(1+\Sigma)^2\eta$, and the second
condition holds if
\begin{equation}
  \Gamma(1+\Sigma)(1+M^{(1)}_{\rm ex})\,\eta\le\frac{\epsilon}{6cd}
  \qquad\text{and}\qquad
  \frac e2\Gamma(1+\Sigma)^3n_c^2\,\eta^2\le\frac{\epsilon}{6cd}.
\end{equation}
We take
\begin{equation}
  \eta=\min\left\{\frac{\epsilon}{6cd\Gamma(1+\Sigma)(1+M^{(1)}_{\rm ex})},\;
  \frac1{n_c}\sqrt{\frac{\epsilon}{3e\,cd\Gamma(1+\Sigma)^3}}\right\},
\end{equation}
which also satisfies $n_c(1+\Sigma)\eta\le1$. Inserting $\eta^{-2}$ into
\cref{eq:forecast-single-copy-tomography} gives \cref{a-sample-N}.
\end{proof}

\section{Complete positivity of the forecast}\label{app:residual}\label{app:proof-forecast-projected}

Let $\mathcal{CPTP}_d\subset\mathcal{T}_d$ denote the closed convex set of matrix
representations of CPTP superoperators. By \cref{a-setting}, the unprojected forecast $C^u_n$
is trace-preserving and Hermitian-preserving for every $n$. 
Physicality can therefore fail only through complete positivity. \Cref{b-cp-defect-section} gives a procedure that restores complete positivity, and \cref{b-active} bounds the forecast error.

\subsection{CP defect and CP-corrected forecast}\label{b-cp-defect-section}

For $Z\in\mathcal{CPTP}_d$, define the CP margin $\mu(Z)=\lambda_{\min}(J(Z))\ge0$, where $\lambda_{\min}(\cdots)$ denotes the minimum eigenvalue. Write
$\mu_n=\mu(C_n)$. For Hermitian preserving $A$ define the CP defect
$a(A)=\max\{0,-\lambda_{\min}(J(A))\}$.

\begin{lemma}[CP margin]\label{a-cp-margin}
Let $A\in\mathcal{T}_d$ have Hermitian Choi matrix and let $Z\in\mathcal{CPTP}_d$. Then
\begin{equation}
  \lambda_{\min}\bigl(J(A)\bigr)\ge\mu(Z)-\mkffnorm{J(A)-J(Z)}\ge\mu(Z)-\mkfffnorm{A-Z},
\end{equation}
so $a(A)\le\max\{\mkffnorm{J(A)-J(Z)}-\mu(Z),0\}\le\max\{\mkfffnorm{A-Z}-\mu(Z),0\}$.
In particular, a trace-preserving $A$ is CPTP whenever $\mkffnorm{J(A)-J(Z)}\le\mu(Z)$.
\end{lemma}

\begin{proof}
Weyl's inequality gives $\lambda_{\min}(J(A))\ge\lambda_{\min}(J(Z))-\mkffnorm{J(A)-J(Z)}$, and
$\mkffnorm{J(A)-J(Z)}\le\mkfffnorm{J(A-Z)}=\mkfffnorm{A-Z}$.
\end{proof}

\begin{remark}[A posteriori lower bound on unprojected error]\label{b-margin-size}
Applying \cref{a-cp-margin} with $A=C^u_n$, $Z=C_n$ gives $a(C^u_n)\leq\max\{\mkffnorm{J(E^u_n)}-\mu_n,0\}\leq\mkffnorm{J(E^u_n)}\leq\mkfffnorm{E^u_n}$. Hence the Frobenius norm of the unprojected forecast error is at least as large as its CP defect, which can be computed. 
\end{remark}

Let a correction map $P:\mathcal{T}_d\to\mathcal{CPTP}_d$ satisfy
\begin{equation}
  \mkfffnorm{P(A)-Z}\le f_d\mkfffnorm{A-Z}\qquad\text{for all }Z\in\mathcal{CPTP}_d
  \text{ and all }A\in\mathcal{T}_d
  \label{a-projection-definition}
\end{equation}
for a constant $f_d$ independent of $A$, $Z$. Taking $A=Z$ gives $P(Z)=Z$, i.e. the correction map leaves CPTP inputs unchanged. Two examples of such maps are given in \cref{app:projection_maps}. For other examples, see Refs.\inlinecite{PhysRevX.14.031010,SurawyStepney2022} and references therein. 

Let $\widehat C_0=I$. For $n\ge1$, with $D[\cdot]$ defined in \cref{eqn:a-defn-DA}, the CP-corrected forecast is given by 
\begin{align}
  C'_n&=\widetilde T_n+\sum_{m=1}^{n-1}\widetilde T_m\widehat C_{n-m},\label{a-raw-forecast}\\
  \widehat C_n&=P(C'_n),\qquad\Delta_n=C'_n-\widehat C_n=D[\widehat C]_n .\label{a-projected}
\end{align}
On the window $1\leq n\leq n_c$, $C'_n=\widehat C_n=\widetilde C_n$ and $\Delta_n=0$. For every $n\ge1$, $C_n'$ is trace preserving and Hermitian preserving, and $\Delta_n$, $E'=C'-C$ and $E^p=\widehat C-C$ are trace annihilating. Write $\widehat c_n=\max_{0\le k\le n}\mkffnorm{\widehat C_k}$; since
every $\widehat C_k$ is CPTP, $1\le\widehat c_n\le\sqrt d$.

\begin{remark}[When the CP-correction is inactive]\label{b-inactive}
Whenever $\mkffnorm{J(E'_n)}\le\mu_n$, \cref{a-cp-margin} with $A=C'_n$ and $Z=C_n$ implies that
$C'_n$ is CPTP, and hence $\Delta_n=0$. In particular, suppose the unprojected forecast stays
within the CP margin of the exact channels, $\mkffnorm{J(E^u_n)}\le\mu_n$ for all $n_c<n\le n_f$
[which holds if $\mkfffnorm{E^u_n}\le\mu_n$]. Then the correction is never active: if
$\widehat C_m=C^u_m$ for all $m<n$ (true for $m\le n_c$), then $C'_n=C^u_n$ and $\Delta_n=0$, so by
induction $\widehat C_n=C^u_n$ for all $n\le n_f$. The two forecasts coincide, $E^p=E^u$, and
\cref{a-unprojected-coarse} applies to $\widehat C$.

\end{remark}

\subsection{Error bounds with an active correction}\label{b-active}

\begin{theorem}[Corrected prediction error with explicit displacement]\label{a-displacement-coarse}
Let $h=\bar z[\widehat C]-\Delta=\delta T+\delta T*\widehat C-\Delta$, which is trace annihilating by construction. Then $E^p=h+C*h$, and
\begin{equation}
  \mkffnorm{E^p_n}\le\min\{e^{p,(1)}_n,e^{p,(2)}_n\},\qquad
  e^{p,(1)}_n=\mkffnorm{h_n}+\gamma\sum_{m=1}^{n-1}\mkffnorm{h_m},\qquad
  e^{p,(2)}_n=\Gamma_{n-1}\max_{1\le m\le n}\mkffnorm{h_m} .
\end{equation}
On the window $1\le n\le n_c$,  $h_n=\bar X_n$, hence $\mkffnorm{h_n}\le x_n$. For $n>n_c$
\begin{equation}
  \mkffnorm{h_n}\le\mkffnorm{\delta T_n-\Delta_n}
  +\min\Bigl\{\widehat c_{n-1}\delta\Sigma_{1,n-1},\;\widehat c_{n-n_c}(\chi_n+\delta\Sigma_{n_c+1,n-1})+\sum_{m=1}^{n_c-1}\mkffrnorm{\bar X_m}\mkffnorm{\Delta_{n-m}}\Bigr\}.
  \label{b-h-bound}
\end{equation}
With $\Delta=0$ and $\widehat C=C^u$, $h=\bar X$ and \cref{b-h-bound} reduces to \cref{a-eu2} 
with $\widehat c$ in place of $c^u$ where
$\widehat c_n\le\sqrt d$ holds a priori.
\end{theorem}

\begin{proof}
Subtracting $C=T+T*C$ from $C'=\widetilde T+\widetilde T*\widehat C$ gives
$E'=\delta T+\delta T*\widehat C+T*(\widehat C-C)=\bar z[\widehat C]+T*E^p$. Since $E^p=E'-\Delta$,
this reads $E^p=h+T*E^p$, and applying $I+C*$ on the left
[\cref{a-left-resolvent}] gives $E^p=h+C*h$. The bounds on $E^p$ then follow from \cref{a-restricted-product} and \cref{a-exact-sums}. On the
window $\widehat C=\widetilde C=C^u$ and $\Delta=0$, so $h=\bar z[C^u]=\bar X$ by
\cref{a-X-definition}. For $n>n_c$, the direct estimate
$\mkffnorm{\sum_{m<n}\delta T_m\widehat C_{n-m}}\le\widehat c_{n-1}\delta\Sigma_{1,n-1}$ gives the first bound \cref{b-h-bound}. Writing $\mkffnorm{h_n}\le\mkffnorm{\bar z[\widehat C]_n-\delta T_n}+\mkffnorm{\delta T_n-\Delta_n}$, 
\cref{lem:ZA} with $A=\widehat C$ (trace preserving) and $D[\widehat C]=\Delta$ gives the second bound in \cref{b-h-bound}.  
\end{proof}

Recall the residual of the learned memory on the exact history
is $\bar Y=\bar z[C]=D[C]=\widetilde T+\widetilde T*C-C$ [\cref{a-Y-z}]. It is trace annihilating
because $C$ is trace preserving. Let
\begin{equation}
  \bar y_n=\max_{1\le m\le n}\mkffnorm{\bar Y_m},\qquad
  \vartheta=\sum_{m=1}^{n_c-1}\mkffrnorm{\bar X_m}.
\end{equation}
Then it follows directly that $\bar y_n\leq c\delta\Sigma_{1,n}$. The following provides an alternative bound for $\bar y_n$ when $\vartheta$ is small: 

\begin{proposition}[Residual on the exact history]\label{prop:res_beyond_data_window}
On the window $1\le n\le n_c$, $\bar y_n\le\varepsilon_{\le n}(1+\widetilde\Sigma_{n-1})$. 
For $n>n_c$, let $s_n=c\,(\chi_n+\delta\Sigma_{n_c+1,n})$. Then 
\begin{equation}
  \bar y_n\le\max\bigl\{\bar y_{n_c},\;\vartheta^{n-n_c}\bar y_{n_c}+s_nG_{n-n_c}(\vartheta)\bigr\},\qquad\text{and}\qquad \bar y_n\leq\max\{\bar y_{n_c},s_n/(1-\vartheta)\}\text{ if }\vartheta<1.
  \label{eqn:Rbound}
\end{equation}
\end{proposition}

\begin{proof}
On the window, $\bar Y=\varepsilon-\widetilde T*\varepsilon$ by \cref{a-Y-data}. For $n>n_c$,
\cref{lem:ZA} with $A=C$ [hence $a_{n-n_c}\le c$] and $D[C]=\bar Y$ gives
$\mkffnorm{\bar Y_n}\le\mkffnorm{\delta T_n}+c(\chi_n+\delta\Sigma_{n_c+1,n-1})+\sum_{m=1}^{n_c-1}\mkffrnorm{\bar X_m}\mkffnorm{\bar Y_{n-m}}\le s_n+\vartheta\,\bar y_{n-1}$,
so $\bar y_n\le\max\{\bar y_{n-1},s_n+\vartheta\,\bar y_{n-1}\}$. Since $s_m\le s_n$ for
$n_c<m\le n$, \cref{lem:gronwall} with $a=s_n$, $b=\vartheta$, $n_0=n_c$ gives \cref{eqn:Rbound}.
\end{proof}

Let $\widehat T$
be the transfer tensors of $\widehat C$ and $\widehat Y$ the corresponding residual on the exact
history,
\begin{equation}
  \widehat C=\widehat T+\widehat T*\widehat C,\qquad\widehat Y=\widehat T+\widehat T*C-C .
  \label{b-effective-definitions}
\end{equation}
Since every $\widehat C_n$ is CPTP,  $\widehat T_1=\widehat C_1$ is trace preserving and $\widehat T_n$, $n\ge2$, is
trace annihilating, so $\widehat Y$ is trace annihilating. On the window $1\le n\le n_c$, $\widehat C_n=\widetilde C_n$,
so $\widehat T_n=\widetilde T_n$ and $\widehat Y_n=\bar Y_n$.

\begin{lemma}[Effective memory of the corrected forecast]\label{b-effective-memory}
The following identities hold: 
\begin{equation}
  \widehat T=\widetilde T-\Delta+\Delta*\widehat T,\qquad\widehat Y=\bar Y-\Delta+\Delta*\widehat Y,\qquad  E^p=\widehat Y+\widehat C*\widehat Y. 
  \label{eqn:hat_TR}
\end{equation}
\end{lemma}

\begin{proof}
Let $F=\widetilde T-\widehat T$. By \cref{a-raw-forecast,a-projected},
$\widetilde T=C'-\widetilde T*\widehat C$, and by \cref{b-effective-definitions},
$\widehat T=\widehat C-\widehat T*\widehat C$. Subtracting gives $F=\Delta-F*\widehat C$, that is,
$F(I+*\widehat C)=\Delta$. Applying $I-*\widehat T$ on the right [\cref{a-right-resolvent}] gives
$F=\Delta-\Delta*\widehat T$, which is the first identity. Then
$\bar Y-\widehat Y=F+F*C=\Delta-\Delta*\widehat T+\Delta*C-\Delta*\widehat T*C=\Delta-\Delta*\widehat Y$, which is the second identity.

Subtracting $C=T+T*C$ from
$\widehat C=\widehat T+\widehat T*\widehat C$ and using
$\widehat T*\widehat C-T*C=(\widehat T-T)*C+\widehat T*E^p$ gives $E^p=\widehat Y+\widehat T*E^p$. Applying
$I+\widehat C*$ on the left [\cref{a-left-resolvent}] gives the third identity.
\end{proof}

\begin{theorem}[Corrected prediction error from the effective memory]\label{b-renewal}
Define the scalar renewal sequence
\begin{equation}
\sigma_0=1,\qquad\sigma_j=\sum_{m=n_c+1}^{j}\mkffrnorm{\Delta_m}\,\sigma_{j-m},\quad j\ge1,
  \label{b-sigma}
\end{equation}
so that $\sigma_j=0$ for $1\le j\le n_c$, and let $q_n=\mkffnorm{\bar Y_n-\Delta_n}$. Then for every $n\ge1$
\begin{equation}
  \mkffnorm{\widehat Y_n}\le\varrho_n:=\sum_{j=0}^{n-1}\sigma_j\,q_{n-j},\qquad
  \mkffnorm{E^p_n}\le\sum_{m=0}^{n-1}\mkffrnorm{\widehat C_m}\,\varrho_{n-m},
  \label{eqn:Rhatbound_tmp}
\end{equation}
with $\mkffrnorm{\widehat C_0}=1$. Furthermore, with $S_n=\sum_{j=0}^{n-1}\sigma_j$,
\begin{equation}
  \max_{1\le k\le n}\mkffnorm{\widehat Y_k}\le q_{\le n}\,S_n,\qquad
  \mkffnorm{E^p_n}\le\widehat\Gamma_{n-1}\,q_{\le n}\,S_n,
  \label{eqn:hatR_bound}
\end{equation}
where $q_{\le n}=\max_{1\le k\le n}q_k$ and $\widehat\Gamma_n=\sum_{m=0}^n\mkffrnorm{\widehat C_m}$, and
\begin{equation}
  S_n\le G_{\kappa_n+1}(\zeta_n),\qquad
  S_n\le1+\sum_{j=n_c+1}^{n-1}\lambda^j\quad\text{for every }\lambda>0\text{ with }
  \sum_{m=n_c+1}^{n-1}\mkffrnorm{\Delta_m}\,\lambda^{-m}\le1,
  \label{b-Sn-bound}
\end{equation}
where $\kappa_n=\lfloor(n-1)/(n_c+1)\rfloor$ and $\zeta_n=\sum_{m=n_c+1}^{n-1}\mkffrnorm{\Delta_m}$.
\end{theorem}

\begin{proof}
By \cref{b-effective-memory}, componentwise,
$\widehat Y_n=(\bar Y_n-\Delta_n)+\sum_{m=n_c+1}^{n-1}\Delta_m\widehat Y_{n-m}$, where the sum starts at
$m=n_c+1$ because $\Delta_m=0$ for $m\le n_c$. Since $\widehat Y_{n-m}$ is trace annihilating,
\cref{a-restricted-product} gives
$\mkffnorm{\widehat Y_n}\le q_n+\sum_{m=n_c+1}^{n-1}\mkffrnorm{\Delta_m}\mkffnorm{\widehat Y_{n-m}}$. We show
$\mkffnorm{\widehat Y_n}\le\varrho_n$ by strong induction. For $n=1$,
$\mkffnorm{\widehat Y_1}=q_1=\varrho_1$. If $\mkffnorm{\widehat Y_k}\le\varrho_k$ for all $k<n$, then,
with $l=m+j$,
\begin{equation}
  \mkffnorm{\widehat Y_n}\le q_n+\sum_{m=n_c+1}^{n-1}\mkffrnorm{\Delta_m}\sum_{j=0}^{n-m-1}\sigma_jq_{n-m-j}
  =q_n+\sum_{l=1}^{n-1}q_{n-l}\sum_{m=n_c+1}^{l}\mkffrnorm{\Delta_m}\sigma_{l-m}
  =\sum_{l=0}^{n-1}\sigma_lq_{n-l}
\end{equation}
by \cref{b-sigma}. The bound on $E^p$ follows from \cref{eqn:hat_TR},
$E^p_n=\widehat Y_n+\sum_{m=1}^{n-1}\widehat C_m\widehat Y_{n-m}$, and \cref{a-restricted-product}.

Since $\sigma_j\ge0$, $S_n$ is nondecreasing in $n$, so $\varrho_k\le q_{\le k}S_k\le q_{\le n}S_n$
for $k\le n$. Together with \cref{eqn:Rhatbound_tmp} and
$\widehat\Gamma_{n-1}=\sum_{m=0}^{n-1}\mkffrnorm{\widehat C_m}$, this gives \cref{eqn:hatR_bound}.

For the first bound in \cref{b-Sn-bound}, the sequence $(\sigma_j)_{j\ge1}$ satisfies
$\sigma=\mkffrnorm{\Delta}+\mkffrnorm{\Delta}*\sigma$, so by \cref{a-resolvent}
$\sigma_j=\sum_{k\ge1}\sum_{m_1+\cdots+m_k=j}\mkffrnorm{\Delta_{m_1}}\cdots\mkffrnorm{\Delta_{m_k}}$.
Since $\Delta_m=0$ for $m\le n_c$, only compositions with all $m_i\ge n_c+1$ contribute, and such
a composition of $j\le n-1$ has at most $\kappa_n$ parts. Hence
\begin{equation}
  S_n\le\sum_{k=0}^{\kappa_n}\Bigl(\sum_{m=n_c+1}^{n-1}\mkffrnorm{\Delta_m}\Bigr)^k=G_{\kappa_n+1}(\zeta_n).
\end{equation}
For the second bound, $\sigma_j\le\lambda^j$ for $0\le j\le n-1$ by strong induction: it holds for
$j=0$, and if it holds for all smaller indices, then
$\sigma_j\le\sum_{m=n_c+1}^{j}\mkffrnorm{\Delta_m}\lambda^{j-m}\le\lambda^j\sum_{m=n_c+1}^{n-1}\mkffrnorm{\Delta_m}\lambda^{-m}\le\lambda^j$.
Since $\sigma_j=0$ for $1\le j\le n_c$,
$S_n=1+\sum_{j=n_c+1}^{n-1}\sigma_j\le1+\sum_{j=n_c+1}^{n-1}\lambda^j$.
\end{proof}

\begin{remark}[Growth rate]\label{b-growth}
$S_n$ is computed from $\mkffrnorm{\Delta_m}$ during the forecast, so
\cref{eqn:Rhatbound_tmp,eqn:hatR_bound} can be evaluated directly; the two bounds in
\cref{b-Sn-bound} describe how they grow. 
The first bound is the useful one while
$\zeta_n<1$, where it gives $S_n\le1/(1-\zeta_n)$ for all such $n$. 
When $\mkffrnorm{\Delta_m}$ does not decay, $\kappa_n$ and $\zeta_n$ both grow linearly in
$n$ and the first bound grows faster than exponentially, whereas the second grows only
geometrically.
\end{remark}

\subsection{Correction maps}\label{app:projection_maps}

\emph{Frobenius projection.} Define the Frobenius projection onto a set $S$,
\begin{equation}
  \operatorname{Proj}_S(A)=\operatorname*{argmin}_{Z\in S}\mkfffnorm{A-Z} ,
  \label{eq:proj-fro}
\end{equation}
and let $P=\operatorname{Proj}_{\mathcal{CPTP}_d}$. Since $\mathcal{CPTP}_d$ is closed and
convex, the projection variational inequality [see, e.g., Ref.\inlinecite{PhysRevX.14.031010},
proof of Theorem~2] gives, for every $A\in\mathcal{T}_d$ and $Z\in\mathcal{CPTP}_d$,
\begin{equation}
  \mkfffnorm{P(A)-Z}^2+\mkfffnorm{A-P(A)}^2\le\mkfffnorm{A-Z}^2,
  \label{b-variational}
\end{equation}
so $f_d=1$, and in addition $\mkfffnorm{A-P(A)}\le\mkfffnorm{A-Z}$.

\emph{Alternating CPTP projection.} For a Hermitian $J$ with eigendecomposition
$J=V\operatorname{diag}[\lambda_0,\dots,\lambda_{d^2-1}]V^\dagger$ define
\begin{equation}
  \Pi_{\rm CP}(J)=V\operatorname{diag}[\max(\lambda_\alpha,0)]V^\dagger,\qquad
  \Pi_{\rm TP}(J)=J+\frac{I_d}{d}\otimes(I_d-\mkfftr_{\mathrm{out}} J),
\end{equation}
the Frobenius projections onto the closed convex sets $\{J\succeq0\}$ and
$\{J:\mkfftr_{\mathrm{out}} J=I_d\}$. Given $A\in\mathcal{T}_d$, define the sequence
\begin{equation}
  J_0=\frac{J(A)+J(A)^\dagger}{2},\qquad J_{k+1}=\Pi_{\rm TP}\circ\Pi_{\rm CP}(J_k).
  \label{eq:ap_iteration}
\end{equation}
For $k\ge1$, $J_k$ is Hermitian with $\mkfftr_{\mathrm{out}} J_k=I_d$. Let
$a_k=\max\{0,-\lambda_{\min}(J_k)\}$ be its CP defect and
\begin{equation}
  J^{\rm corr}_k=(1-p_k)J_k+p_k\frac{I_{d^2}}{d}=\frac{J_k+a_kI_{d^2}}{1+da_k},\qquad
  p_k=\frac{da_k}{1+da_k},
  \label{eq:C_depolarizing_fallback}
\end{equation}
and define $P_k(A)\in\mathcal{T}_d$ by $J(P_k(A))=J^{\rm corr}_k$.

\begin{lemma}\label{eq:CPTP_of_AP_proj}
$P_k(A)\in\mathcal{CPTP}_d$ for all $k\ge1$.
\end{lemma}

\begin{proof}
$\lambda_{\min}(J^{\rm corr}_k)=(\lambda_{\min}(J_k)+a_k)/(1+da_k)\ge0$. For any $J$,
$\mkfftr_{\mathrm{out}}\Pi_{\rm TP}(J)=\mkfftr_{\mathrm{out}} J+\mkfftr[I_d/d](I_d-\mkfftr_{\mathrm{out}} J)=I_d$, so
$\mkfftr_{\mathrm{out}} J^{\rm corr}_k=(I_d+da_kI_d)/(1+da_k)=I_d$.
\end{proof}

\begin{lemma}\label{lem:lemm6}
Let $Z\in\mathcal{CPTP}_d$. The sequence~\eqref{eq:ap_iteration} satisfies
$\mkfffnorm{J_k-J(Z)}\le\mkfffnorm{A-Z}$ for all $k\ge0$.
\end{lemma}

\begin{proof}
$J(Z)$ lies in both sets onto which $\Pi_{\rm CP}$ and $\Pi_{\rm TP}$ project, and a Frobenius
projection onto a closed convex set does not increase the distance to any point of that set
[cf.\ the alternating-projection argument of Lemma~3 in Ref.\inlinecite{SurawyStepney2022}].
Hence $\mkfffnorm{J_k-J(Z)}\le\mkfffnorm{J_0-J(Z)}\le\mkfffnorm{J(A)-J(Z)}=\mkfffnorm{A-Z}$,
where the second inequality uses $\mkfffnorm{s+a}^2=\mkfffnorm{s}^2+\mkfffnorm{a}^2$ for
Hermitian $s$ and anti-Hermitian $a$, with $s=J_0-J(Z)$, $a=J(A)-J_0$.
\end{proof}

\begin{lemma}\label{lem:a_bound}
Let $Z\in\mathcal{CPTP}_d$, and define $\beta_d=\sqrt{d^2-1}/d$. Then $a_k\le\beta_d^{2k-1}\mkfffnorm{A-Z}$ for all $k\ge1$.
\end{lemma}

\begin{proof}
For $k=1$, if $a_1>0$ let $v$ be a unit eigenvector of $J_1$ with eigenvalue $-a_1$. Since
$J(Z)\succeq0$, $v^\dagger(J_1-J(Z))v\le-a_1$. Since $J_1-J(Z)$ is traceless,
\begin{equation}
  a_1\le\bigl|\mkfftr\bigl[(vv^\dagger-I_{d^2}/d^2)(J_1-J(Z))\bigr]\bigr|
  \le\mkfffnorm{vv^\dagger-I_{d^2}/d^2}\,\mkfffnorm{J_1-J(Z)}\le\beta_d\mkfffnorm{A-Z},
  \label{b-a1}
\end{equation}
because $\mkfffnorm{vv^\dagger-I_{d^2}/d^2}^2=1-1/d^2=\beta_d^2$, and by \cref{lem:lemm6}.
For the induction step, suppose $a_k>0$ and split $J_k=p_+-p_-$ into positive and negative
parts. Then $\mkffnorm{p_-}=a_k$ and $\operatorname{rank}(p_-)\le d^2-1$ since
$\mkfftr J_k=d$, so $\mkffnorm{p_+}\le\mkfftr J_k+\mkfftr p_-\le d+(d^2-1)a_k=:\Lambda$. Since
$I_{d^2}-p_+/\Lambda\succeq0$, $a_kI_{d^2}-p_-\succeq0$ and $p_+p_-=0$, we have
$a_kI_{d^2}-(a_kp_+/\Lambda+p_-)\succeq0$. Using $\mkfftr_{\mathrm{out}} p_+=I_d+\mkfftr_{\mathrm{out}} p_-$ and
taking $\mkfftr_{\mathrm{out}}$,
\begin{equation}
  0\preceq a_k\left(d-\frac{1}{\Lambda}\right)I_d-\left(1+\frac{a_k}{\Lambda}\right)\mkfftr_{\mathrm{out}} p_-,
  \quad\text{hence}\quad
  \mkfftr_{\mathrm{out}} p_-\preceq a_k\frac{d^2-1}{d}I_d=a_kd\beta_d^2I_d .
\end{equation}
Then $J_{k+1}=\Pi_{\rm TP}(p_+)=p_+-(I_d/d)\otimes\mkfftr_{\mathrm{out}} p_-\succeq-a_k\beta_d^2I_{d^2}$,
so $a_{k+1}\le\beta_d^2a_k$. If $a_k=0$, then $J_{k+1}=J_k$ and $a_{k+1}=0$.
\end{proof}

\begin{proposition}[Alternating CPTP correction]\label{prop:alternating_cptp_bounds}
Let $d\ge2$, $A\in\mathcal{T}_d$, $Z\in\mathcal{CPTP}_d$ and $N\ge1$, and define the
alternating CPTP projection $P(A)=P_N(A)$. Then $P(A)\in\mathcal{CPTP}_d$ and
\begin{equation}
  \mkfffnorm{P(A)-Z}\le\mkfffnorm{A-Z}+d\sqrt{d^2-1}\,a_N,\qquad
  \mkfffnorm{P(A)-Z}\le\bigl(1+d^2\beta_d^{2N}\bigr)\mkfffnorm{A-Z} .
  \label{eq:ap_repair_spectral_bound}
\end{equation}
In particular \cref{a-projection-definition} holds on $\mathcal{T}_d$ with
$f_d=1+d^2\beta_d^{2N}$.
\end{proposition}

\begin{proof}
$P(A)\in\mathcal{CPTP}_d$ by \cref{eq:CPTP_of_AP_proj}. Since $\mkfftr J^{\rm corr}_N=d$ and
$J^{\rm corr}_N\succeq0$,
$\mkfffnorm{J^{\rm corr}_N-I_{d^2}/d}^2=\mkfftr[(J^{\rm corr}_N)^2]-1\le d^2-1$.
\Cref{eq:C_depolarizing_fallback} gives $J_N-J^{\rm corr}_N=da_N(J^{\rm corr}_N-I_{d^2}/d)$,
hence
$\mkfffnorm{P_N(A)-Z}\le\mkfffnorm{J_N-J(Z)}+da_N\sqrt{d^2-1}\le\mkfffnorm{A-Z}+d\sqrt{d^2-1}\,a_N$
by \cref{lem:lemm6}. \Cref{lem:a_bound} and $d\sqrt{d^2-1}\,\beta_d^{2N-1}=d^2\beta_d^{2N}$
give the second bound.
\end{proof}

\section{Computational details}\label{app:comp}

\subsection{Quantum process reconstruction}\label{sec:quantum_process_reconstruction}

For a subsystem of Hilbert-space dimension \(d\), we use row vectorization,
\begin{equation}\label{eq:vecorize}
 \operatorname{vec}_{r}(\rho)
 =(\rho_{00},\rho_{01},\ldots,\rho_{d-1,d-1})^{\mathsf T},
\end{equation}
and represent each dynamical channel by a \(d^2\times d^2\) matrix. Let $\{\rho^{(0)}(t),\ldots,\rho^{(d^2-1)}(t)\}$ be
\(d^2\) subsystem trajectories, such that each corresponds to the full system+bath initial state $\rho_{SB}^{(\mu)}=\rho^{(\mu)}(0)\otimes\rho_B$ with the same $\rho_B$, and $\{\rho^{(\mu)}(0)\}$ linearly independent. The trajectories
define
\begin{equation}
 P_n=\left[
  \operatorname{vec}_{r}\rho_n^{(0)}
  \ldots
  \operatorname{vec}_{r}\rho_n^{(d^2-1)}
 \right],\qquad
 C^\mathrm{raw}_n=P_nP_0^{-1},\qquad C_0=I_{d^2}.
 \label{eq:C_process_inversion}
\end{equation}
The initial states, and therefore \(P_0\), are treated as exact. 

Given a sequence of raw channels on the learning window, we correct for physicality by computing $\widetilde C_n=P(C^\mathrm{raw}_n)$ where $P:\mathcal{T}_d\to\mathcal{CPTP}_d$ satisfies \cref{a-projection-definition}, and use $\widetilde C_n$ to construct transfer tensors. For spin--boson and Anderson impurity models,  we use alternating CPTP projection defined in \cref{prop:alternating_cptp_bounds} (with a maximum of 100 iterations, or an early stop when $\lambda_{\min}>-1\times10^{-10}$, after which the depolarizing shift \cref{eq:C_depolarizing_fallback} is applied). For either stopping criterion, the map satisfies \cref{a-projection-definition}
with $f_d=d^2$, since $1+d^2\beta_d^{2k}\leq d^2$ for every $k\geq 1$. For the central spin model, $C_n^\mathrm{raw}$ on the learning window are CPTP by construction. For the 2D XY experiment, the raw channels are replaced by a constrained fit to the measured expectation values, followed by the same projection
(\cref{app:xy_calculations}).

\subsection{Memory extrapolation}\label{sec:memory_extrapolation}

For direct truncation, we set transfer tensors beyond the prescribed retained index $n_c$ to zero. 
For the extrapolated transfer tensors, we proceed in the following steps: 
\begin{enumerate}
\item Convert $\widetilde T$ on the learning window $1\leq n\leq n_c$ to discrete-time memory kernels $\widetilde K$ as follows. Let
\(L_S=[H_S,\cdot]\). The discrete-time kernel is defined by
\begin{align}
 \widetilde K_0
  &=\frac{2}{\Delta t^2}
      \left(\widetilde T_1-I_{d^2}+i\Delta t L_S\right)+L_S^2,
      \label{eq:C_K0}\\
 \widetilde K_n
  &=\frac{\widetilde T_{n+1}}{\Delta t^2},\qquad n\ge1.
      \label{eq:C_Kpositive}
\end{align}
$K$ constructed from exact $T$ is related to the continuous-time memory kernel $\mathcal{K}(t)$, as $K_n=\mathcal{K}(n\Delta t)+O(\Delta t)$, for all $n\geq0$\cite{10.1063/5.0293127}. 
\item The entries of $\widetilde K_n$ are related by symmetry. In particular, Hermitian symmetry $[J(\widetilde K)]_{(i,j),(k,l)}=[J(\widetilde K)]_{(k,l),(i,j)}^*$ is enforced explicitly, where $[J(\widetilde K_n)]_{(i,j),(k,l)}=\widetilde K_{(i,k),(j,l)}$ is the Choi matrix representation defined in \cref{eq:C_choi_convention}. For each unique symmetry group $g$, we average the $\{[J(\widetilde K_n)]_{(i,j),(k,l)}:(i,j,k,l)\in g\}$ entries to obtain a sequence of data $\{y_g(n\Delta t):n\in w_g\}$ for some fitting window $w_g$, which we fit to some scalar ansatz $f_g(t)$. The index grouping, averaging procedure, fitting window $w_g$ and functional form $f_g(t)$ are given below for each example.  
\item $\widetilde K_n$ for $n\geq n_c$ are constructed from the symmetry-related groups $g$ with the fitted ansatz $f_g(t)$. For $0\leq n\leq n_c-1$, $\widetilde K_n$ from step 1 are retained, which satisfy trace annihilation $\mkfftr_\mathrm{out}J(\widetilde K)=0$ by construction, since $\widetilde C_n$ are CPTP. For $n\geq n_c$, each $\widetilde K_n$ is projected back to the trace annihilation subspace with \cref{a-Q}. $\widetilde T$ for all $n\geq 1$ are obtained by inverting step 1
\begin{equation}
 \widetilde T_1=I_{d^2}-i\Delta t L_S+
       \frac{\Delta t^2}{2}
       \left(\widetilde K_0-L_S^2\right),\qquad
 \widetilde T_{n+1}=\Delta t^2 \widetilde K_n\quad(n\ge1).
\end{equation}
\end{enumerate}
For all examples below, the predicted channels are computed using \cref{a-raw-forecast,a-projected}, where $P(\cdot)$ is again the alternating CPTP projection defined in \cref{prop:alternating_cptp_bounds} (with the same stopping criteria as in \cref{sec:quantum_process_reconstruction}). 

\subsection{Spin--boson calculations}\label{sec:sbm-setup}
\paragraph{Reference dynamics.}
The unbiased spin--boson model is 
\begin{equation}
H_{\mathrm{SB}} =\Omega\sigma_x+\sum_j\left(\frac{p_j^2}{2m_j}+\frac{1}{2}m_j\omega_j^2q_j^2-c_jq_j\sigma_z\right), 
\end{equation}
with a spectral density (which defines the system--bath coupling) $J(\omega)=\frac{\pi}{2}\sum_j\delta(\omega-\omega_j)\,c_j^2/(m_j\omega_j)$. We use
$J(\omega)=\frac{\pi}{2}\xi
(\omega^s/\omega_c^{s-1})
e^{-\omega/\omega_c}$, where 
$\xi$ is the dimensionless system–bath coupling strength and \(\omega_c\) is the bath cutoff frequency. Ohmic and sub-Ohmic baths correspond to $s=1$ and $s<1$. 

We take \(\Omega=1\), \(\omega_c=10\), at zero
temperature. The Ohmic example uses \(s=1\), \(\xi=0.1\), and the
sub-Ohmic example uses \(s=0.8\), \(\xi=0.5\).
Reference trajectories were
computed using the hierarchical equations of motion (HEOM)~\cite{tanimura1989time,10.1063/5.0011599,PhysRevLett.129.230601,10.1063/1.5026753,Mangaud2023} with a tensor-network representation of the auxiliary density operators
(ADOs)\cite{10.1063/5.0050720,Mangaud2023,lindoy2025pyttnopensourcetoolbox}, and the bath correlation function was decomposed as
\begin{equation}
 C_B(t)=\sum_{k=1}^{K_B}\alpha_k e^{-\nu_k t}
\end{equation}
using the Adaptive Antoulas--Anderson algorithm~\cite{doi:10.1137/16M1106122}. We use \(C_B\) and
\(K_B\) here to distinguish the bath correlation and its mode count
from the dynamical channel and the memory kernel.
The mode-dependent hierarchy cutoff is
\begin{equation}
 L_k=\min\!\left[
  L_{\max},\,
  \max\!\left(L_{\min},
    \frac{L_{\max}\nu_{\min}}{\operatorname{Re}\nu_k}\right)
 \right],\qquad L_{\max}=15,\quad L_{\min}=5,
 \label{eq:C_HEOM_depth}
\end{equation}
where \(\nu_{\min}=\min_k\mathrm{Re}\,\nu_k\) denotes the smallest decay rate.

\paragraph{Noisy learning channels.}
Noise is added to the reference density-matrix trajectories before
channel inversion. For each input state \(i\) and \(n>0\), the raw
perturbation is
\begin{equation}
 E_n^{(i)}=\frac{X_n^{(i)}+iY_n^{(i)}}{\sqrt2},
 \qquad
 \widetilde\rho_n^{(i)}
 =\frac{\rho_n^{(i)}+\epsilon E_n^{(i)}
       +\big(\rho_n^{(i)}+\epsilon E_n^{(i)}\big)^\dagger}{2},
 \label{eq:C_sbm_noise}
\end{equation}
where the entries of \(X\) and \(Y\) are independent standard normal
variables. Thus each complex perturbation entry has mean squared
magnitude \(\epsilon^2\) before Hermitization, with real and imaginary
standard deviations \(\epsilon/\sqrt2\). The initial states are
unperturbed. 

\paragraph{Ohmic truncation.}
For \(\Delta t=0.1\), the prescribed transfer-tensor cutoffs are
\(t_c=(0.2,0.8,2,4)\) for trajectory noise levels
\(\epsilon=(10^{-2},10^{-3},10^{-4},10^{-5})\), respectively, and we set $\widetilde T_n=0$ for $n> n_c$.

\paragraph{Sub-Ohmic algebraic tails.}
\cref{tab:C_sbm_groups} provides the index grouping for fitting the $\widetilde K$ tail, where the indices correspond to the Choi matrix $[J(\widetilde K)]_{(i,j),(k,l)}=\widetilde K_{(i,k),(j,l)}$. Note that the signed indices automatically satisfy $\mkfftr_{\mathrm{out}}J(\widetilde K)=0$. 
For a group $g$, the fitted signed average is
\begin{equation}
 y_g(n\Delta t)=
 \frac1{|g|}\sum_{(i,j,k,l)\in g}
  s_{i,j,k,l}\mathrm{Comp}_g\left(\,[J(\widetilde K_n)]_{(i,j),(k,l)}\right)
 ,\qquad
 f_g(t)=a_g t^{p_g},
 \label{eq:C_power_tail}
\end{equation}
where $\mathrm{Comp}_g(\cdot)=\mathrm{Re}(\cdot)$ or $\mathrm{Im}(\cdot)$ is the real or imaginary component given in \cref{tab:C_sbm_groups}.
Fitted group values are assigned to the specified
components with their prescribed signs, and the remaining conjugate
entries are completed by Hermiticity $[J(\widetilde K)]_{(i,j),(k,l)}=[J(\widetilde K)]_{(k,l),(i,j)}^*$. 

\begin{table}[htbp]
\centering
\small
\begin{tabular}{cll}
\toprule
Group & Component & Signed entries of \(J(\widetilde K)\)\\
\midrule
0 & imaginary & \(-0010,\ +0111\)\\
1 & imaginary & \(+0001,\ -1011\)\\
2 & real      & \(+0010,\ +0111\)\\
3 & real      & \(+0011\)\\
4 & real      & \(+0110\)\\
5 & real      & \(+0000,\ -0101,\ -1010,\ +1111\)\\
\bottomrule
\end{tabular}
\caption{Spin--boson kernel groups. A four-digit entry denotes
\((i,j,k,l)\) for $[J(\widetilde K)]_{(i,j),(k,l)}=\widetilde K_{(i,k),(j,l)}$. The prefixed sign specifies the sign used in grouping
and reconstruction. Real and imaginary entries listed in different
groups are fitted separately.}
\label{tab:C_sbm_groups}
\end{table}

\begin{figure}[htbp]
    \centering
    \includegraphics[width=0.6\textwidth]{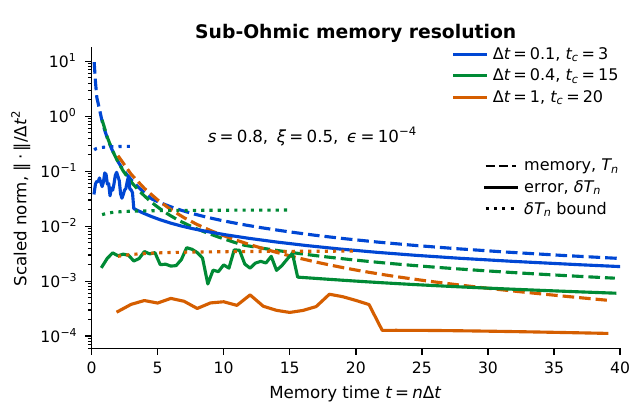}
    \caption{\textbf{Sub-Ohmic memory resolution.} Scaled norms of the exact transfer tensors (dashed) and errors of the reconstructed and extrapolated tensors (solid) for the sub-Ohmic bath ($s=0.8$, $\xi=0.5$, $\epsilon=10^{-4}$) at three time steps $\Delta t$. Dotted curves are bounds on $\mkffnorm{\delta T_n}/\Delta t^2$ for $t\leq t_c$ [see \cref{a-tensor-posterior}]. Companion to \cref{fig:memory-regimes}c.}
    \label{fig:sbm_subohmic_memory}
\end{figure}

For a given noise level $\epsilon$ of the trajectories ($\epsilon=1\times10^{-4}$ for the sub-Ohmic results in \cref{fig:memory-regimes,fig:sbm_subohmic_memory}), $\mkffnorm{\delta T_n}\sim O(\epsilon)$ hence $\mkffnorm{\delta K_n}\sim O(\epsilon/\Delta t^2)$ on the learning window. Hence for small $\Delta t$ ($\Delta t=0.1$ and $\Delta t=0.4$), $\{y_g(n\Delta t)\}$ for certain groups are too noisy for fitting. For these unretained groups, we simply set $f_g(t)=0$. Furthermore, since the transient and tail of $K$ can have different behavior, we take only a portion of the learning window $0\leq n\leq n_c-1$ for each group that both captures the tail behavior and has sufficient signal to noise ratio. For each $\Delta t$, the retained groups and fitting window are provided in \cref{tab:C_sbm_fit}.

\begin{table}[htbp]
\centering
\small
\begin{tabular}{ccll}
\toprule
\(\Delta t\)&Nominal $t_c$&Fitting window&Retained groups\\
\midrule
0.1 & 3 & \(5\le n<30\) & \(0,3\) \\
0.4 & 15 & \(7\le n<37\) & \(0,1,2,3,5\) \\ 
1 & 20 & \(3\le n<20\) & all \\
\bottomrule
\end{tabular}
\caption{Sub-Ohmic fitting settings for \cref{fig:memory-regimes}c and \cref{fig:sbm_subohmic_memory}. Group 4 at \(\Delta t=1\)
uses fitting window \(3\le n<12\). 
}
\label{tab:C_sbm_fit}
\end{table}

\paragraph{Quantities shown in \cref{fig:memory-regimes,fig:sbm_subohmic_memory}.}
Transfer tensors and their reconstruction errors \(\delta T_n=\widetilde T_n-T_n\) are plotted for $n\geq 2$ as scaled spectral norms \(\mkffnorm{T_n}/\Delta t^2\) and \(\mkffnorm{\delta T_n}/\Delta t^2\), that is, in units of \(\Delta t^{-2}\), so that they estimate the continuous-time memory kernel through \cref{eq:C_Kpositive}. The dotted bounds in \cref{fig:memory-regimes}a, \cref{fig:sbm_subohmic_memory} and \cref{fig:siam_2dqd_memory}a are \cref{a-tensor-posterior} evaluated with the realized channel
errors $\varepsilon_{\le n}=\max_{1\le m\le n}\|\widetilde C_m-C_m\|$ of the CPTP-corrected
learning channels, not with the noise level $\epsilon$. Here $\epsilon$ only sets the size of
the added noise: on the trajectories in this section, and on the channels in \cref{aim-setup}. All polarization panels show \(\langle\sigma_z(t)\rangle\) for the initial state \(\rho(0)=|{\uparrow}\rangle\langle{\uparrow}|\). The Ohmic panels (a,b) use \(\Delta t=0.1\) and the noise-dependent cutoffs \(t_c\) given above. The sub-Ohmic results (\cref{fig:memory-regimes}c and \cref{fig:sbm_subohmic_memory}) use \(\epsilon=10^{-4}\) with \(\Delta t=0.1\), \(0.4\) and \(1\) and cutoffs \(t_c=3\), \(15\) and \(20\), respectively (\cref{tab:C_sbm_fit}; for $\Delta t=0.4$, $n_c=37$, so
$t_c=14.8$, rounded to $15$ in the figures). In \cref{fig:sbm_subohmic_memory}, the errors beyond \(t_c\) are those of the extrapolated tensors. In \cref{fig:memory-regimes}c, the dotted curves are predictions with the memory truncated at the same \(t_c\).

\subsection{Anderson impurity calculations}\label{aim-setup}
\paragraph{Model.}
The Anderson impurity model, the model of a magnetic impurity in a metal and of the Kondo effect,\cite{Hewson_1993} is described by the following Hamiltonian,
\begin{align}
H_{\mathrm{AIM}}
&=
\epsilon_d\sum_{\sigma} d^\dagger_{\sigma}d_{\sigma}
+U \hat n_{\uparrow}\hat n_{\downarrow}\\
&\phantom{=} +\sum_{k\sigma}\epsilon_k a^\dagger_{k\sigma}a_{k\sigma}
+\sum_{k\sigma}
\left(
V_k a^\dagger_{k\sigma}d_{\sigma}
+V_k^*d^\dagger_{\sigma}a_{k\sigma}
\right), \notag
\end{align}
where $\epsilon_d$ is the impurity level, $U$ the on-site interaction, $V_k$ the hybridization between the impurity and bath modes, and $\epsilon_k$ the bath energies. The impurity spin is defined as $\hat{m}_z=\hat{n}_\uparrow-\hat{n}_\downarrow$, where $\hat{n}_\sigma=d^\dagger_\sigma d_\sigma$. 
\paragraph{Reference channel and noisy input.}
We follow the exact same setting as in Ref.\inlinecite{PhysRevLett.115.266802}, where the bath hybridization has a flatband spectral density
\begin{align}
2\pi\sum_{k}V_k^*V_k\delta(\omega-\epsilon_k)=\frac{\Gamma_\mathrm{hyb}}{(1+e^{\nu(\omega-\Omega_c)})(1+e^{-\nu(\omega+\Omega_c)})}
\end{align}
with $\Gamma_\mathrm{hyb}=1$, $\nu=10/\Gamma_\mathrm{hyb}$,  $\Omega_c=10\Gamma_\mathrm{hyb}$. The bath initial state is the equilibrium thermal density matrix at inverse temperature $\beta=50$ of the bath Hamiltonian $H_B=\sum_{k\sigma}\epsilon_ka_{k\sigma}^\dagger a_{k\sigma}$. 
The full system plus bath dynamics is computed using the thermofield double formalism~\cite{10.1063/5.0228428} and simulated with the pyTTN package~\cite{lindoy2025pyttnopensourcetoolbox}, where the impurity basis is ordered as $\{|0\rangle,|{\downarrow}\rangle,|{\uparrow}\rangle,|{\downarrow\uparrow}\rangle\}$ and the spin-$\uparrow$ and spin-$\downarrow$ modes are represented with separate Jordan–Wigner strings so that their operators commute. We extract the system channels on the learning window directly using the Choi--Jamiolkowski isomorphism~\cite{10.1063/5.0228428}. Perturbation is
introduced at the channel level. The raw Gaussian error is
reshuffled into the Choi representation and Hermitian-symmetrized,
then added to the reference channel with scale \(\epsilon\).
The initial channel is fixed to the identity. 

\paragraph{Exponential memory fits.}
Symmetry-related Choi-kernel entries are grouped as in \cref{tab:C_aim_groups}. Each
retained group has average data
\begin{equation}
 y_g(n\Delta t)=
 \frac{1}{|g|}\sum_{(i,j,k,l)\in g}
  s^{\mathrm{Re}}_{i,j,k,l}\,\mathrm{Re}\left([J(\widetilde K_n)]_{(i,j),(k,l)}\right)+ \frac{i}{|g|}\sum_{(i,j,k,l)\in g}
  s^{\mathrm{Im}}_{i,j,k,l}\,\mathrm{Im}\left([J(\widetilde K_n)]_{(i,j),(k,l)}\right)
 \label{eq:esprit_average}
\end{equation}
and is represented by
\begin{equation}
 f_g(t)=\sum_{r=1}^{R_g}c_{gr}\exp(\alpha_{gr}t),
 \label{eq:C_esprit_ansatz}
\end{equation}
with fitting performed by the ESPRIT algorithm~\cite{32276,POTTS20131024,10.1063/5.0209348,tokieda2025testingbathcorrelationfunctions}. For the Anderson-impurity results (\cref{fig:siam-central-spin}a and \cref{fig:siam_2dqd_memory}a), with channel noise level $\epsilon=1\times10^{-5}$, the fitting windows and retained groups for each $\Delta t$ are given in \cref{tab:C_aim_fit}.

\begin{table}[htbp]
\centering
\small
\begin{tabular}{cll}
\toprule
Group & Entries & Signs on real/imaginary components\\
\midrule
0 & \(0011,0022;\ 1133,2233\)&
 \((+,+);\ (+,-)\)\\
1 & \(0123,0213;\ 1032,2031\)&
 \((+,+);\ (+,-)\)\\
2 & \(0000,3333\)& real, \(+\)\\
3 & \(0033\)& real, \(+\)\\
4 & \(0101,0202,3131,3232\)& real, \(+\)\\
5 & \(0303,3030\)& real, \(+\)\\
6 & \(1010,1313,2020,2323\)& real, \(+\)\\
7 & \(1111,2222\)& real, \(+\)\\
8 & \(1122\)& real, \(+\)\\
9 & \(1212,2121\)& real, \(+\)\\
\bottomrule
\end{tabular}
\caption{Anderson kernel groups. A four-digit entry denotes
\((i,j,k,l)\) for $[J(\widetilde K)]_{(i,j),(k,l)}=\widetilde K_{(i,k),(j,l)}$.
In groups 0 and 1, the two sets separated by a semicolon
use the corresponding listed sign pair. The fit reconstructs
unlisted conjugate entries by Hermiticity $[J(\widetilde K)]_{(i,j),(k,l)}=[J(\widetilde K)]_{(k,l),(i,j)}^*$.}
\label{tab:C_aim_groups}
\end{table}

\begin{table}[htbp]
\centering
\small
\begin{tabular}{cccl}
\toprule
\(\Delta t\)&Nominal \(t_c\)&Fitting window&Retained groups\\
\midrule
0.025 & 3  & \(40\le n<120\)& $0,1,3,8,9$\\
0.05  & 6  & \(20\le n<120\)& $0,1,2,3,8,9$\\
0.1   & 10 & \(10\le n<100\)& all\\
\bottomrule
\end{tabular}
\caption{Anderson fitting settings for \cref{fig:siam-central-spin}a and \cref{fig:siam_2dqd_memory}a.}
\label{tab:C_aim_fit}
\end{table}

\paragraph{Anderson-impurity quantities shown in \cref{fig:siam-central-spin}a and \cref{fig:siam_2dqd_memory}a.}
\Cref{fig:siam_2dqd_memory}a plots \(\mkffnorm{T_n}/\Delta t^2\) and \(\mkffnorm{\delta T_n}/\Delta t^2\) as in \cref{fig:memory-regimes}a. The scaled memory \(T_n/\Delta t^2\) is nearly independent of the time step, whereas its reconstruction error grows as \(\Delta t\) is reduced, consistent with the \(\epsilon/\Delta t^2\) noise amplification in the scaled tensors found for the spin--boson model. Because the memory remains oscillatory over the accessible interval, direct truncation is insufficient, and each tensor group is instead extrapolated with the exponential fits described above. \Cref{fig:siam-central-spin}a starts from the singly occupied spin-up state, \(\rho(0)=|{\uparrow}\rangle\langle{\uparrow}|\), and shows the polarization \(\langle m_z(t)\rangle=\langle\hat n_\uparrow(t)-\hat n_\downarrow(t)\rangle\). The numerically exact reference is available up to \(t=20\). Predictions use the extrapolated memory (\cref{fig:siam-central-spin}a) or, for comparison, the memory truncated at the cutoffs \(t_c=3\), \(6\) and \(10\) for \(\Delta t=0.025\), \(0.05\) and \(0.1\), respectively (\cref{tab:C_aim_fit}). In both cases each predicted channel is corrected for physicality with the alternating CPTP projection of \cref{prop:alternating_cptp_bounds}. \Cref{fig:siam_truncation} compares the two predictions and shows the full-channel error over the reference interval for \(\Delta t=0.1\) and \(\epsilon=10^{-5}\), where predictions from truncated and extrapolated memory are shown in dotted and solid curves respectively.

\paragraph{Long-time relaxation.}
Beyond \(t=20\), the predictions in \cref{fig:siam-central-spin}a have no independent reference. They exhibit an approximately exponential intermediate-time relaxation \(\langle m_z(t)\rangle\approx A\exp(-\gamma t)+m_\infty\), where the stationary polarization \(m_\infty\) is discretization-dependent. For \(\Delta t=0.025\), \(0.05\) and \(0.1\), numerical fitting gives \((A,\gamma,m_\infty)=(0.53,0.081,-0.0093)\), \((0.56,0.093,0.0026)\) and \((0.48,0.080,-0.0012)\), respectively. The decay rates nearly coincide, whereas \(m_\infty\) varies by about \(10^{-2}\). We therefore interpret the spread among these trajectories as uncertainty in the predicted asymptote rather than as evidence for different physical decay laws.

\subsection{Central-spin calculations}\label{sec:2dqd-setup}
\paragraph{Model.}
The isotropic central-spin model at zero field is
\begin{equation}
H_{\mathrm{CS}}=\sum_{j=1}^{N}a_j \,\mathbf{S}\cdot\mathbf{I}_j,
\end{equation}
where $\mathbf{S}$ is the central spin and $\mathbf{I}_j$ are the bath spins, with normalized, exponentially decaying couplings $a_j$,~\cite{PhysRevLett.120.220604}
\begin{align}
a_j=\sqrt{\frac{1-e^{-2/(N_0-1)}}{1-e^{-2N/(N_0-1)}}}e^{-(j-1)/(N_0-1)},\qquad\sum_ja_j^2=1,\quad N_0=36.
\end{align}

\paragraph{Finite-bath dynamics and transfer tensors.}
Let the normalized autocorrelation be
\begin{align}
R_{zz}(t) =\frac{\expval{\hat{S}_z(t) \hat{S}_z}}{\expval{\hat{S}_z^2}},\qquad\rho_{SB}(0)=\rho(0)\otimes\frac{I_B}{2^N}.
\end{align}
For each bath size $N\in
 \{19,29,39,49,59,69,79,99,119,149,199\}$, let \(r_n=R_{zz}^{(N)}(n\Delta t)\) denote the supplied normalized
longitudinal autocorrelation. The dynamical channels $C^P$ in the Pauli operator basis $\{I,\sigma_x,\sigma_y,\sigma_z\}$, and $C$ in the qubit basis are 
\begin{align}
C^P_n=\operatorname{diag}\big[1,r_n,r_n,r_n\big],\qquad C_n=M^{-1}C_n^PM,\qquad M=\left[\begin{array}{cccc}
    1 & 0 & 0 & 1 \\
    0 & 1 & 1 & 0 \\
    0 & i & -i & 0 \\
    1 & 0 & 0 & -1
\end{array}\right].
 \label{eq:C_isotropic_channel}
\end{align}
We use $C$ in the qubit basis to compute transfer tensors, with \(\Delta t=0.1\). Note that for any $\rho$ with $\mkfftr\rho=1$, $C_n(\rho)=r_n\rho+(1-r_n)I/2$ preserves trace. The eigenvalues for $J(C_n)$ are $[(1+3r_n)/2,(1-r_n)/2,(1-r_n)/2,(1-r_n)/2]$. For all $N$, the simulated data satisfies $-1/3\leq r_n\leq 1$, hence $J(C_n)\succeq0$. The predicted channels are computed with truncated transfer tensors with $\widetilde T_n=0$ for $n>n_c$, where $t_c\in\{100,110,120,130,140,150\}$. 

\paragraph{Pointwise finite-size extrapolation.}
For each truncation time $t_c\in\{100,110,120,130,140,150\}$, and each time point $t=n\Delta t$ independently (with $\Delta t=0.1$), we considered the candidate forms
\begin{equation}
 R^{(N)}_{zz}(t;t_c)=R^{(\infty)}_{zz}(t;t_c)
       +A(t;t_c)w_N^{(p)}
       +B(t;t_c)\big[w_N^{(p)}\big]^2,\qquad
 w_N^{(p)}=\exp\!\left[-\frac{pN}{N_0-1}\right],
 \label{eq:C_size_candidates}
\end{equation}
with \(p\in\{1,2\}\), minimum
included bath size \(N_{\min}\in\{49,59\}\), and linear [$B(t;t_c)=0$] or quadratic fit.
To select the $(p,N_\mathrm{min},\mathrm{Lin}/\mathrm{Quad})$ choice, we assessed size-extrapolation consistency by holding out each
\(N_h\in\{99,119,149,199\}\) and fitting the remaining eligible
bath sizes. For a fixed cutoff, both the fit input and the
held-out targets are the finite-bath \emph{predicted} trajectories.
The error is
\begin{align}
&\overline{\mathrm{RMSE}}=\frac{1}{4}\sum_{N_h\in\{99,119,149,199\}}\mathrm{RMSE}_{N_h}\\
&\mathrm{RMSE}_{N_h}
 =\left[
  \frac1{N_t}\sum_{i=1}^{N_t}
  \big(\widehat R^{(N_h)}_{zz}(t_i;t_c)-R^{(N_h)}_{zz}(t_i;t_c)\big)^2
 \right]^{1/2},
 \label{eq:C_size_CV}
\end{align}
evaluated on the common prediction grid $t\in[0,400]$ with $\Delta t=0.1$,
where $\widehat R^{(N_h)}_{zz}(t_i;t_c)$ is the fitted result, and $R^{(N_h)}_{zz}(t_i;t_c)$ the predicted dynamics. 
The selected form, with minimum $\overline{\mathrm{RMSE}}$, corresponds to $(p,N_\mathrm{min})=(2,59)$ with quadratic fit and $t_c=110$. 
Therefore, for each $t_c$, we fit the predicted $R^{(N)}_{zz}(t)$ to 
\begin{equation} R^{(N)}_{zz}(t;t_c)=R^{(\infty)}_{zz}(t;t_c)+A(t;t_c)w_N+B(t;t_c)w_N^2,\quad w_N=\exp\left[-\frac{2N}{N_0-1}\right]
 \label{eq:C_selected_size_fit}
\end{equation}
using $N\geq 59$.
In particular, the black reference curve in \cref{fig:siam-central-spin}b is also a finite-size extrapolation, and on the displayed interval $0\leq t\leq150$ is equivalent to the $t_c=150$ fitted prediction.

\begin{figure}[htbp]
    \centering
    \includegraphics[width=\textwidth]{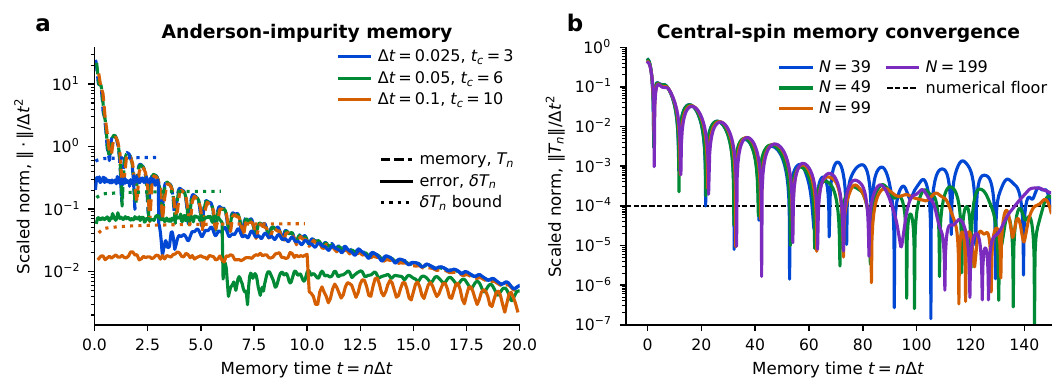}
    \caption{\textbf{Transfer tensors for the Anderson-impurity and central-spin models.}
    \textbf{a}, Anderson impurity model with channel error $\epsilon=10^{-5}$: scaled spectral norms of the transfer tensors $T_n$ (dashed) and of their reconstruction and extrapolation errors $\delta T_n$ (solid) for three time steps $\Delta t$ (colors). Dotted curves, bounds on $\mkffnorm{\delta T_n}/\Delta t^2$ for $t\leq t_c$ [see \cref{a-tensor-posterior}]. 
    \textbf{b}, Central-spin model: scaled transfer-tensor norms for several bath sizes $N$ (colors) and the numerical floor (grey dashed line).
    Companion to \cref{fig:siam-central-spin}.}
    \label{fig:siam_2dqd_memory}
\end{figure}

\begin{figure}[htbp]
    \centering
    \includegraphics[width=\textwidth]{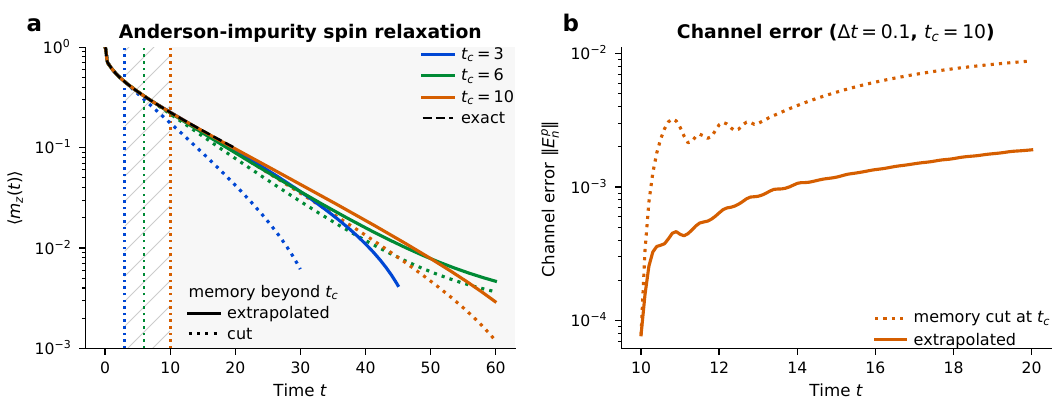}
    \caption{\textbf{Extrapolated versus truncated memory for the Anderson impurity model.}
    \textbf{a}, Impurity-spin polarization for $\epsilon=10^{-5}$ and $\Delta t=0.025,0.05,0.1$ (colors, with cutoffs $t_c=3,6,10$): numerically exact reference (black dashed) and predictions with the memory beyond $t_c$ extrapolated (solid, as in \cref{fig:siam-central-spin}a) or cut (dotted).
    \textbf{b}, Full-channel error $E^p=\widehat C-C$ over the reference interval for $\Delta t=0.1$: physicality-corrected predictions with the memory cut at $t_c$ (dotted) or extrapolated (solid).
    }
    \label{fig:siam_truncation}
\end{figure}

\paragraph{Central-spin quantities shown in \cref{fig:siam-central-spin}b and \cref{fig:siam_2dqd_memory}b.}
\Cref{fig:siam_2dqd_memory}b plots \(\mkffnorm{T_n}/\Delta t^2\) for bath sizes \(N=39\), \(49\), \(99\) and \(199\), with \(\Delta t=0.1\) and \(N_0=36\). The grey dashed line marks the approximate numerical-error floor at \(10^{-4}\). \Cref{fig:siam-central-spin}b shows the intercepts \(R^{(\infty)}_{zz}(t;t_c)\) of \cref{eq:C_selected_size_fit}, obtained with \(N\geq59\), for \(t_c\in\{100,130,150\}\), with vertical dotted lines marking each \(t_c\). The black dashed curve is the same bath-size extrapolation applied to the simulated finite-bath data, as described above.

\subsection{Quantum experiments on a two-dimensional XY model}\label{app:xy_calculations}

\paragraph{Experimental setup.}
We ran hybrid analog--digital circuits on a 105-qubit Google Willow superconducting processor.
This functionality was previously demonstrated to emulate thermalization in a two-dimensional XY quantum magnet, and we refer the reader to that work for the details of the physical hardware.\cite{Andersen2025}
Here, we also target a two-dimensional XY model.
The geometry is a centered-square $C_{7,7}$ geometry (see Fig.~2a of the main text), which naturally embeds into the Willow topology, for a total of 85 active superconducting qubits.
The physical Hamiltonian implemented by the device is dominated by two-body XY couplers and onsite Z fields, with spurious higher-order terms.
An effective approximation is given by~\cite{Andersen2025}
\begin{equation}
\begin{split}
H
&=h\sum_i(-1)^{i_x+i_y}n_i+
\sum_{\langle i,j\rangle}g_{ij}
\frac{X_iX_j+Y_iY_j}{2}\\
&\phantom{=} +\sum_{\langle i,j\rangle}g^{nn}_{ij}n_in_j
+\sum_{\langle i,j,k\rangle}
\left(g^{XnX}_{ijk}n_j+g^{XIX}_{ijk}\right)
\frac{X_iX_k+Y_iY_k}{2}
+\sum_{\langle i,j,k\rangle}
g^{nXX}_{ijk}n_i\frac{X_jX_k+Y_jY_k}{2},
\label{eq:C_effective_XY_H}
\end{split}
\end{equation}
where $n_i=(1-Z_i)/2$ and $i=(x,y)$ is a site index in the grid. 
We tune the frequencies of the transmons and couplers such that $h\simeq1\,\mathrm{MHz}$ and $g_{ij}\simeq-5\,\mathrm{MHz}$, and the higher-order couplings $g^{nn}_{ij}, g^{XnX}_{ijk}, g^{XIX}_{ijk}, g^{nXX}_{ijk}$ are 5--10 times smaller in magnitude than $g_{ij}$. These are cyclic frequencies, i.e., $H$ in
\cref{eq:C_effective_XY_H} denotes $H/(2\pi\hbar)$, so the evolution operator is
$U(t)=e^{-2\pi i Ht}$.
In reduced units, the corresponding XY-dominated Hamiltonian and dimensionless time are 
\begin{align}
&H_\mathrm{red}=-\sum_{\langle ij\rangle}(X_iX_j+Y_iY_j)-\frac{1}{5}\sum_i(-1)^{i_x+i_y}Z_i\\
&t_{\mathrm{red}}=\frac{5\pi}{1000}\,t_{\mathrm{ns}},
 \qquad
 \Delta t_{\mathrm{red}}=\frac{\pi}{100}\simeq0.0314159,
 \label{eq:C_XY_time_units}
\end{align}
ignoring constant shifts of the identity.

For the one-site experiments we designate the central spin of $C_{7,7}$ as the system;\ for two sites, they are positioned on opposite sides of the central qubit.
The hybrid digital--analog modality means that we can consistently prepare discrete initial states and measure in fixed Pauli bases with digital microwave-pulsed gates, while the analog XY Hamiltonian evolution is mediated by tuning transmon and coupler frequencies via magnetic flux pulses.

Switching between digital and analog gates causes a mismatch from the local rotating frame that the digital control tracks.
For example, analog evolution after a time $t$, followed by a Hadamard gate on some qubit to measure in the $X$ basis, actually results in changing to the local basis of
\begin{equation}
    \cos(\theta(t)) X + \sin(\theta(t)) Y
\end{equation}
for some affine function $\theta(t) = \omega t + \phi$. We correct for this by first running calibration experiments to estimate $\omega$ and $\phi$ via fitting to an exponentially decaying sinusoid.
For the one-site experiments, we fit within a window of $2,4,\ldots,30$~ns taking $10^6$ shots per $X$ and $Y$ observable; for two sites, the window is $2,4,\ldots,50$~ns with $5\times10^5$ shots per observable.
Note that due to gradual day-to-day device drift, this fitting is repeated upon recalibration of the quantum hardware.

Then in our subsequent experiments, we counterrotate the accumulated dynamical phase by applying a physical $Z$ rotation gate, $R_z(\theta(t))$, to the measured qubit before the Pauli basis change.
Because the rotating frame precesses in the $XY$ plane of the Bloch sphere, we can apply the physical $R_z$ digitally without any issue.

\paragraph{Channel tomography.}
Reconstructing the channel of a $d$-dimensional system requires preparing $d^2$ linearly independent initial states and measuring a tomographically complete set of at least $d^2-1$ observables. For the one-site channel ($d=2$), we prepare the states
\begin{equation}
    \calS = \{\ket{0},\ket{1},\ket{{-}},\ket{{-i}}\}, \qquad \ket{{-}} = \frac{\ket{0}-\ket{1}}{\sqrt{2}}, \quad \ket{{-i}} = \frac{\ket{0}-i\ket{1}}{\sqrt{2}},
\end{equation}
and the observables
\begin{equation}
    \calP = \{I, X,Y,Z\}.
\end{equation}
For the two-site channel ($d=4$), we take $\calS'^{\otimes 2}$ where $\calS'=\{\ket{0},\ket{1},\ket{{+}},\ket{{+i}}\}$ and $\calP^{\otimes 2}$.
The bath initial state is fixed to be the ground state of the one-body part of the XY Hamiltonian,
\begin{align}
H_\mathrm{loc}=-\sum_{i}(-1)^{i_x+i_y}Z_{i}.
\end{align}

We sample time points up to $160$~ns in steps of $\Delta t=2$~ns. For each time point $t>0$, we collect $10^6$ and $5 \times 10^5$ shots for the one- and two-site cases, respectively, per state and per observable (after calibrating the rotating frame as described above).
We employ error mitigation by estimating and inverting local confusion matrices~\cite{shen2012correcting,bravyi2021mitigating} from $10^4$ shots over $30$ random initial bit strings. 
The resulting mitigated standard deviations of the measured expectation values are approximately $0.001$ (see the above references for how the standard deviations of the mitigated values are evaluated).
Note that for $t=0$, we pin the expectation values to their exact values without collecting any data.

\paragraph{Physicality of short time and predicted channels.}
Following the index convention $[J(C)]_{(i,j),(k,l)}=C_{(i,k),(j,l)}$ of \cref{eq:C_choi_convention}, we 
define for each system initial state $\rho_\mu^0\equiv\rho_\mu(t=0)$, observable $O_\alpha$, and time index $k$,
\begin{align}
\widehat y_{\mu\alpha k}
&=
\operatorname{Tr}\!\left[
\left(O_\alpha\otimes(\rho^0_\mu)^T\right)J_k
\right]
=
\operatorname{Tr}\!\left[
O_\alpha\,\mathcal C_k(\rho_\mu^0)
\right].
\end{align}
For the time points within the learning cutoff, $0\leq k\leq n_c$, we define a loss function
\begin{equation}
\mathcal L(J)
=
\frac{1}{Mn_c}
\sum_{k=1}^{n_c}
\sum_{\mu,\alpha}
w_{\mu\alpha k}
\left(\widehat y_{\mu\alpha k}-y_{\mu\alpha k}\right)^2
\end{equation}
subject to the physicality conditions
\begin{equation}\label{eqn:2dxy_short_channel_condition}
J_k\succeq0,
\qquad
\mkfftr_{\mathrm{out}}J_k=I_d,
\qquad
[J_0]_{(i,j),(k,l)}=\delta_{ij}\delta_{kl},
\end{equation}
where $M$ is the number of state--observable pairs. For our experiments, $M=12$ and $d=2$ for one site, while $M=240$ and $d=4$ for two sites. The weights $w_{\mu\alpha k}\propto\sigma_{\mu\alpha k}^{-2}$, where $\sigma$ is the standard deviation of the error-mitigated expectation values, normalized to mean $1$ over the measured training samples. The loss $\mathcal{L}(J)$ is minimized by the CVXPY package~\cite{diamond2016cvxpy,agrawal2018rewriting} with splitting conic solver (SCS)~\cite{ocpb:16}. Since SCS satisfies \cref{eqn:2dxy_short_channel_condition} only to its convergence tolerance, we then correct the fitted channels with the alternating CPTP projection of \cref{prop:alternating_cptp_bounds} (with same stopping criteria as in \cref{sec:quantum_process_reconstruction}). We then construct the transfer tensors from these channels, using the truncation approach beyond the learning window (all $\widetilde T_m = 0$ for $m > n_c$). Subsequent channel propagation is computed as in \cref{sec:memory_extrapolation}. 

At each experimental time $t_k$, we report the validation error as
\begin{equation}
 \epsilon_{\mathrm{obs}}(t_k)
 =\left[
   \frac1M\sum_{\mu,\alpha}
    \left(
      \langle O_\alpha\rangle_{\mu,k}^{\mathrm{prediction}}
       -\langle O_\alpha\rangle_{\mu,k}^{\mathrm{experiment}}
    \right)^2
 \right]^{1/2}.
 \label{eq:C_XY_RMSE}
\end{equation}
In \cref{fig:xy_validation}, we plot this error corresponding to the two cutoffs of \cref{fig:xy_dynamics}c,d, each from channels fitted independently by the above procedure.

\begin{figure}[htbp]
    \centering
    \includegraphics[width=\textwidth]{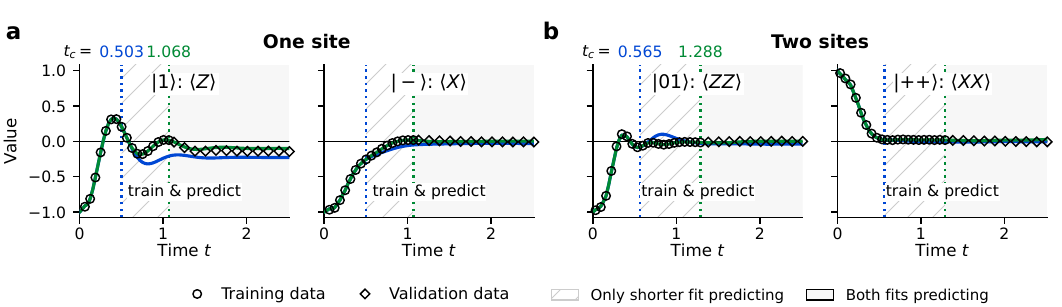}
    \caption{
\textbf{Further measured one- and two-site pairs on the 85-qubit quantum simulator.}
\textbf{a}, One-site pairs \((|1\rangle,Z)\) and \((|-\rangle,X)\). \textbf{b}, Two-site pairs \((|01\rangle,ZZ)\) and \((|{+}{+}\rangle,XX)\). Circles and diamonds, experimental measurements before and after the later cutoff. Lines, trajectories of the learned channels for the two training cutoffs \(t_c\) of \cref{fig:xy_dynamics}c,d (colors, with values above the cutoff lines), which are predictions for \(t>t_c\). Shading as in \cref{fig:xy_dynamics}.
    }
    \label{fig:xy_dynamics_appendix}
\end{figure}

\begin{figure}[htbp]
    \centering
    \includegraphics[width=\textwidth]{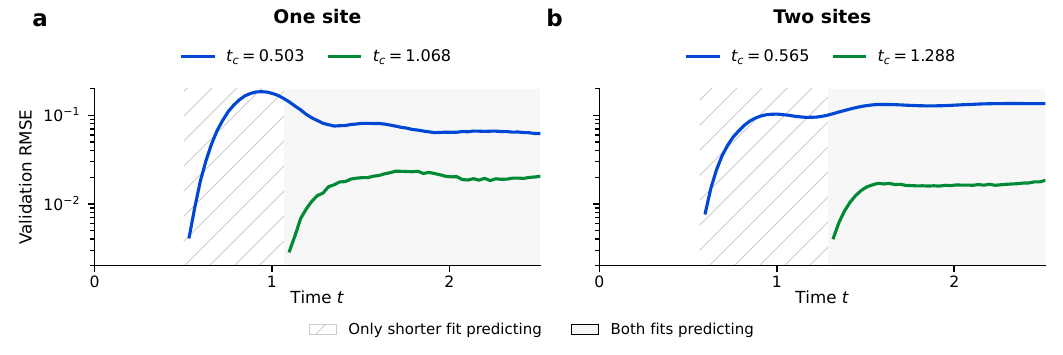}
    \caption{\textbf{Validation error of the one- and two-site predictions on the 85-qubit quantum simulator.} Root-mean-square error between predicted and measured expectation values, \cref{eq:C_XY_RMSE}, over all measured initial-state--observable pairs: \textbf{a}, 12 one-site pairs and \textbf{b}, 240 two-site pairs. Colors denote the two training cutoffs \(t_c\) of \cref{fig:xy_dynamics}c,d, and each curve starts after its own cutoff. Shading as in \cref{fig:xy_dynamics}.}
    \label{fig:xy_validation}
\end{figure}

\paragraph{Example trajectories.}
The left subpanels of \cref{fig:xy_dynamics}c,d show illustrative examples: the measured one-site pair \((|0\rangle,Z)\) and two-site pair \((|00\rangle,IZ)\).  \cref{fig:xy_dynamics_appendix} shows some additional measured pairs, \((|1\rangle,Z)\) and \((|-\rangle,X)\) for one site, and \((|01\rangle,ZZ)\) and \((|{+}{+}\rangle,XX)\) for two sites. 
We observe the same general phenomenon: a short cutoff time leads to poor prediction accuracy, while a later (but still pre-equilibration) cutoff enables accurate forecasting at time scales about twice as long.

\FloatBarrier

\section{Classical hardness under bounded kernels}\label{app:hard}

Here we show that $\BQP$-hardness of simulating quantum dynamics persists even under the promise that the memory kernel has a sufficiently small tail after a cutoff time $t_c \ll t_f \equiv T$. Then we show that our hybrid quantum--classical algorithm, querying the quantum dynamics only up to time $t_c$ and forecasting the remaining dynamics at time $T$, can efficiently solve this problem. Assuming the widely believed conjecture $\BPP \neq \BQP$, this implies that there exist regimes to which our algorithm applies, yet cannot be efficiently simulated by classical computers alone.

\subsection{Overview of the construction}

At a high level, the hardness proof involves a Feynman--Kitaev clock construction~\cite{kitaev2002classical} to encode any polynomial-size quantum circuit $U$ into the time evolution of a local Hamiltonian $H = \sum_k J_k h_k$. We use railroad-switch gadgets~\cite{nagaj2010fast,nagaj2012universal} to ensure that each local term $h_k$ acts on at most three qubits at a time, and $\|h_k\| = O(1)$.
However, in order to engineer the memory kernel to satisfy $\int_{t_c}^T \|\calK(t)\|_\rmF \, dt = O(T^{-2})$ with $t_c=O(T^{2/3}\log T)$, we need to modify this construction to accommodate nonuniform (but bounded) weights, $|J_k| \leq 1$.
This use of nonuniformity resembles ideas from prior works~\cite{bausch2018analysis,chen2024local}, although those generally consider encoding the computational history of $U$ into the ground state of $H$, rather than its dynamics.

By choosing the weights appropriately, namely, according to the perfect state transfer mechanism~\cite{christandl2004perfect}, we can ensure that $H$ evolves a certain initial product state $\ket{\psi_0}$ into $U\ket{0 \ldots 0}$ under this encoding, after a certain time $T = \Theta(q)$. The physical intuition is that our engineered Hamiltonian weights $J_k$ produce an evolving state $\ket{\psi(t)}$ with a binomial profile:~if we decompose $U = G_L \cdots G_1$ into elementary gates, the probability that $\ket{\psi(t)}$ is in the history state $G_\ell \cdots G_1 \ket{0 \ldots 0}$ follows a binomial distribution over $\ell$. The parameter defining this distribution only depends on the current and final times, $t$ and $T$. Hence by placing the output gate early along a longer clock padded with identity gates, the probability that the entire circuit has been applied approaches $1$ at a time $t_c = o(T)$.

Let $p$ be the probability that the first qubit in $U\ket{0 \ldots 0}$ is $\ket{1}$. The canonical $\BQP$-complete problem is to decide whether $p \geq b$ or $\leq a$, where $b - a \geq \Omega(1)$~\cite{kitaev2002classical}.
Our circuit-to-Hamiltonian encoding only changes $p \to p/4$, which remains sufficient to maintain completeness. Estimating the $Z$ observable is at least as hard as deciding $p$, so a constant gap $b - a$ implies $\BQP$-hardness for estimating $\langle Z \rangle$ to constant precision, say $1/12$ by choosing $a=1/3$, $b=2/3$.
Finally, these reductions can all be performed efficiently, i.e., with only polynomial overhead.

To prove that our forecasting algorithm can solve this task at this shorter time $t_c$, we merely need to show that the small tail suffices for the prerequisite of \cref{thm:shot-forecast-final} to hold, say, for $\epsilon = 1/24$ error. The formal argument is given in \cref{app:forecasting-hard-instances}.

\subsection{Formal definitions and theorem statements}

We begin by formally defining the memory kernel as a composition of superoperators~\cite{breuer2002theory}.

\begin{definition}
    Let $\sfS$, $\sfB$ be a system and bath of qubits, respectively. Let $H$ be a Hamiltonian on the composite space $\sfS\sfB$. Fix an initial bath state $\sigma_\sfB$ and define
    \begin{equation}\label{eq:kernel_aux_superoperators}
        \calE(A) = A \otimes \sigma_\sfB, \quad \calQ(X) = X - \calE(\Tr_\sfB(X)),  \quad \calL(X) = -i[H, X].
    \end{equation}
    The memory kernel of this system with respect to the bath $\sfB$ is defined as the following time-dependent superoperator on $\sfS$:
    \begin{equation}\label{eq:hardness_mem_kernel_def}
        \calK(t) = \Tr_\sfB \circ \, \calL \calQ \, e^{t\calQ \calL \calQ} \, \calQ \calL \calE.
    \end{equation}
\end{definition}

This satisfies the Nakajima--Zwanzig equation, which for an initial product state $\rho_\sfS \otimes \sigma_\sfB$ takes the form
\[
\calC'(t) = (\Tr_\sfB\circ\,\calL\circ\calE)\circ \calC(t) + \int_0^t\calK(t-t')\calC(t')\,dt'
\]
where $\calC(t)$ is the reduced time-evolution channel on $\sfS$:
\[
    \calC(t)(\rho) = \Tr_\sfB[e^{-iHt} (\rho \otimes \sigma_\sfB) e^{iHt}].
\]

The problem we consider is defined as follows.

\begin{problem}\label{prob:hardness_formal_problem}
    We are given as inputs an integer $q \geq 3$, a local Hamiltonian $H$ on $q$ qubits with interaction strengths at most $1$ in absolute value, a partitioning into a one-qubit system $\sfS$ and a $(q-1)$-qubit bath $\sfB$, a product state $\ket{\psi_0} = \bigotimes_{j=1}^q \ket{\phi_j}$, and a time $T > 1$.
    Define
    \[
    \ket{\psi(T)} = e^{-iHT} \ket{\psi_0}
    \]
    and suppose the following promise holds for sufficiently large fixed universal constants $C_0, c_0 > 0$ independent of the input:
    \begin{equation}\label{eq:hardness_tail_promise}
        \int_{t_c}^T\|\calK(t)\|_\rmF\,dt\leq\frac{C_0}{T^2} \qquad \text{for some } 0 \leq t_c \leq \min\mathopen{}\left\{ T, c_0 \, T^{2/3}\log T \right\}\mathclose{}.
    \end{equation}
    The goal is to decide between the two cases, with success probability at least $2/3$:
    \begin{itemize}
        \item $\Pr[\sfS = 1 \text{ in } \ket{\psi(T)}] \geq 1/6$,
        \item $\Pr[\sfS = 1 \text{ in } \ket{\psi(T)}] \leq 1/12$,
    \end{itemize}
    promised that one is the case.
\end{problem}

The main goal of this section is to prove the following theorem, with the culminating proof given in \cref{app:completeness-proof}.

\begin{theorem}\label{thm:hardness_formal_theorem}
    \cref{prob:hardness_formal_problem} is $\BQP$-complete for $T=O(q)$. In particular, hardness persists even when $\ket{\psi_0}=\ket{0}_\sfS\ket{1,0^{q-2}}_\sfB$ and $H$ is time-independent and three-local with interaction strengths at most $1$.
\end{theorem}

By standard arguments, the observable estimation version of this problem is $\BQP$-hard.

\begin{corollary}\label{corollary_d4}
    Under the premise of \cref{prob:hardness_formal_problem} with $T = O(q)$, estimating $\braket{\psi(T) | Z_\sfS | \psi(T)}$ to error strictly less than $1/12$ is $\BQP$-hard.
\end{corollary}

\begin{proof}
    The acceptance probability is the expectation of $(\bbI - Z_\sfS)/2$, which translates to a decision gap for $\langle Z_\sfS \rangle$ of $1/6$. Estimating to within this error requires a two-sided error of $< 1/12$, and is at least as hard as deciding between the two promised cases.
\end{proof}

Finally, we show in \cref{app:forecasting-hard-instances} that the hard instance above can be solved by our hybrid prediction algorithm using queries of the quantum dynamics only up to time $t_c$.

\begin{theorem}\label{thm:forecasting-hard-instances}
    The hard family of problems from \cref{thm:hardness_formal_theorem} can be solved with the algorithm of \cref{thm:shot-forecast-final} with $O(T^3 \log^4 T)$ queries to $e^{-iHt}$, where we are restricted to $t \leq O(T^{2/3} \log T)$, and only polynomial-time classical postprocessing.
\end{theorem}

\subsection{Encoding \texorpdfstring{$\BQP$}{BQP}-hard signals}

The encoding works as follows. Throughout, we fix the universal gate set $\calG = \{\Had, \Tgate, \CNOT\}$. Let $U$ be any $n$-qubit quantum circuit of $L$ one- and two-qubit gates from $\calG$. Designate an output qubit $\sfO$ with acceptance probability
\begin{equation}
    p = \Tr\mathopen{}\left( \ketbra{1}{1}_\sfO \otimes \bbI_{\sfO'} \cdot U \ketbra{0^n}{0^n} U^\dagger \right),
\end{equation}
where $\sfO'$ is the register of the remaining $n - 1$ qubits. Introduce three extra qubits:~a flag $\sfF$, scratch space $\sfR$, and the physically measured qubit $\sfS$. Let $\Toffoli(\sfF, \sfO; \sfR)$ be a Toffoli gate controlled on $\sfF$ and $\sfO$, targeting $\sfR$, and similarly for $\CNOT(\sfR; \sfS)$. For $0 \leq a \leq 1$, define the single-qubit gate on $\sfF$:
\[
R_y(a) = \begin{pmatrix}
    \sqrt{1 - a} & -\sqrt{a}\\
    \sqrt{a} & \sqrt{1 - a}
\end{pmatrix}.
\]
The encoded circuit is defined as
\begin{equation}\label{eq:Va_circuit}
    V(a) = \CNOT(\sfR; \sfS) \cdot \Toffoli(\sfF, \sfO; \sfR) \cdot U \cdot R_y(a).
\end{equation}

\begin{proposition}
    The acceptance probability of $V(a)$ on $\sfS$ is $ap$.
\end{proposition}

\begin{proof}
    Consider the output state:
    \[
    \begin{split}
        V(a) \ket{0}_\sfF \ket{0^n}_{\sfO\sfO'} \ket{0}_\sfR \ket{0}_\sfS &= \CNOT(\sfR; \sfS) \, \Toffoli(\sfF, \sfO; \sfR) \left( \sqrt{1-a} \ket{0} + \sqrt{a} \ket{1} \right)_\sfF (U \ket{0^n})_{\sfO\sfO'} \ket{0}_\sfR \ket{0}_\sfS \notag\\
        &= \CNOT(\sfR; \sfS) \mathopen{}\left[ \sqrt{a} \ket{1}_\sfF (\ketbra{1}{1}_\sfO \otimes \bbI_{\sfO'}) (U \ket{0^n})_{\sfO\sfO'} (\ket{1} - \ket{0})_\sfR \ket{0}_\sfS \right. \notag\\
        &\phantom{=~} + \left. \left(\sqrt{1-a} \ket{0} + \sqrt{a} \ket{1}\right)_\sfF (U \ket{0^n})_{\sfO\sfO'} \ket{0}_\sfR \ket{0}_\sfS \right]\\
        &= \sqrt{a} \ket{1}_\sfF (\ketbra{1}{1}_\sfO \otimes \bbI_{\sfO'}) (U \ket{0^n})_{\sfO\sfO'} (\ket{1}_\sfR \ket{1}_\sfS - \ket{0}_\sfR \ket{0}_\sfS) \notag\\
        &\phantom{=~} + \left(\sqrt{1-a} \ket{0} + \sqrt{a} \ket{1}\right)_\sfF (U \ket{0^n})_{\sfO\sfO'} \ket{0}_\sfR \ket{0}_\sfS. \notag
    \end{split}
    \]
    Denote this state by $\ket{\eta}$. The acceptance probability is therefore
    \begin{equation}
    \begin{split}
        \Pr(\sfS = 1) &= \Tr\mathopen{}\left( \bbI_{\sfF\sfO\sfO'\sfR} \otimes \ketbra{1}{1}_\sfS \cdot \ketbra{\eta}{\eta} \right)\\
        &= a \Tr\mathopen{}\left( \ketbra{1}{1}_\sfO \otimes \bbI_{\sfO'} \cdot U \ketbra{0^n}{0^n} U^\dagger \right)\\
        &= ap. \qedhere
    \end{split}
    \end{equation}
\end{proof}

\subsection{Three-local clock construction}

Now we show how to encode this quantum circuit into the time evolution of a three-local, time-independent Hamiltonian with $O(1)$ interaction strengths. We will make certain choices in the construction to guarantee the memory kernel properties, which will become clear later.

\paragraph*{Feynman-circuit Hamiltonian.}
Decompose the circuit $V(a)$ into the gate set $\calG \cup \{R_y(a)\}$,
\[
V(a) = G_N \cdots G_2 G_1,
\]
where we demand the final gate to be the $\CNOT(\sfR; \sfS)$ gate and no earlier gate acts on $\sfS$. It is crucial that the only two-qubit gates present are $\CNOT$, as we will use Nagaj's pulse-clock encoding and railroad-switch gadgets~\cite{nagaj2012universal}. This constructs a version of the Feynman-circuit Hamiltonian which is three-local. However, we modify this construction to allow for nonuniform coupling strengths, which will allow us to tune the kernel properties later.

Let $\sfW = \sfF\sfO\sfO'\sfR\sfS$ be the work register. Introduce a clock register $\sfC$ and define the operators
\begin{equation}
    E_{k\ell} = \sigma_k^+ \sigma_\ell^-, \qquad \text{where } \sigma^+ = \ketbra{1}{0}, \quad \sigma^- = \ketbra{0}{1},
\end{equation}
on clock qubits $k, \ell$. These are one-hot encoded versions of the standard Feynman-clock operators $\ketbra{k}{\ell}$. Define the ``switch'' Hamiltonian on $\sfC\sfW$,
\begin{equation}\label{eq:Hsw_def}
    H_\sw = \sum_{k=1}^N h_k,
\end{equation}
where the form of each $h_k$ depends on the locality of the gate $G_k$:
\begin{equation}\label{eq:h_k}
    h_k = \begin{cases}
        J_k (E_{k,k-1} \otimes G_k + E_{k-1,k} \otimes G_k^\dagger), & G_k \text{ is a one-qubit gate},\\
        J_{1,k} B_{1,k} + J_{2,k} B_{2,k} + J_{3,k} B_{3,k}, & G_k \text{ is a $\CNOT$ gate}.
    \end{cases}
\end{equation}
Here, $J_k, J_{1,k}, J_{2,k}, J_{3,k} \in \bbR$ are arbitrary (nonzero) coupling strengths. The operators $B_{1,k}, B_{2,k}, B_{3,k}$ are the railroad-switch gadgets~\cite{nagaj2012universal}, defined as follows.

The standard Feynman construction introduces one clock state per gate, as in the one-qubit case of \cref{eq:h_k}. However, if the gate is $\CNOT(q_1; q_2)$, with entrance and exit clock qubits $c$ and $d$ respectively, then we introduce four extra clock qubits $\ell_1, \ell_2, u_1, u_2$. The switch gadgets for this gate are defined as
\begin{equation}
\begin{split}
    B_1 &= (E_{c \ell_1} \otimes \ketbra{0}{0}_{q_1} + E_{c u_1} \otimes \ketbra{1}{1}_{q_1}) + \hc\\
    B_2 &= (E_{\ell_1 \ell_2} \otimes \bbI_\sfW + E_{u_1 u_2} \otimes X_{q_2}) + \hc\\
    B_3 &= (E_{\ell_2 d} \otimes \ketbra{0}{0}_{q_1} + E_{u_2 d} \otimes \ketbra{1}{1}_{q_1}) + \hc
\end{split}
\end{equation}
Hence $h_k$ is three-local in both cases of \cref{eq:h_k}. Nagaj showed that $H_\sw$ with uniform couplings (all $J_k, J_{1,k}, J_{2,k}, J_{3,k} = 1$) encodes the computational history of the quantum circuit~\cite{nagaj2012universal} (see also that work for a nice visual depiction of the switch gadget). We show below that this is also true for arbitrary nonzero couplings.

\begin{lemma}\label{lem:clock_isometry}
    Let $N'$ be the effective number of terms in $H_\sw$ in the sense of \cref{eq:h_k} (one term for one-qubit gates, three terms for a $\CNOT$). Let $J_1, \ldots, J_{N'}$ be the coupling strengths of each such term. There exist isometries $Q_0, Q_1, \ldots, Q_{N'} : \sfW \to \sfC\sfW$ such that
    \begin{equation}\label{eq:weighted_hops}
        Q_j^\dagger Q_k = \delta_{jk} \bbI_\sfW \qquad \text{and} \qquad H_\sw Q_k = J_k Q_{k-1} + J_{k+1} Q_{k+1},
    \end{equation}
    omitting endpoints for the latter relation. At the endpoints, we have for any input state $\ket{\phi}$ on $\sfW$:
    \begin{equation}\label{eq:history_endpoints}
        Q_0 \ket{\phi} = \ket{10 \cdots 0}_\sfC \otimes \ket{\phi}_\sfW \qquad \text{and} \qquad Q_{N'} \ket{\phi} = \ket{0 \cdots 01}_\sfC \otimes V(a) \ket{\phi}_\sfW.
    \end{equation}
\end{lemma}

\begin{proof}
    Consider one $\CNOT(q_1; q_2)$ gadget. The intermediate history states are given by the mappings~\cite{nagaj2012universal}
    \begin{equation}\label{eq:W_isometry}
    \begin{split}
    W_0 \ket{\phi}_\sfW &= \ket{c}_\sfC \otimes \ket{\phi}_\sfW,\\
    W_1 \ket{\phi}_\sfW &= \ket{\ell_1}_\sfC \otimes \ketbra{0}{0}_{q_1} \ket{\phi}_\sfW + \ket{u_1}_\sfC \otimes \ketbra{1}{1}_{q_1} \ket{\phi}_\sfW,\\
    W_2 \ket{\phi}_\sfW &= \ket{\ell_2}_\sfC \otimes \ketbra{0}{0}_{q_1} \ket{\phi}_\sfW + \ket{u_2}_\sfC \otimes \ketbra{1}{1}_{q_1} X_{q_2} \ket{\phi}_\sfW,\\
    W_3 \ket{\phi}_\sfW &= \ket{d}_\sfC \otimes \CNOT(q_1; q_2) \ket{\phi}_\sfW.
\end{split}
\end{equation}
Note that the final equation follows from $\CNOT(q_1; q_2) = \ketbra{0}{0}_{q_1} + \ketbra{1}{1}_{q_1} X_{q_2}$. Using the fact that all clock states are orthogonal and $\ketbra{0}{0}_{q_1} + \ketbra{1}{1}_{q_1} = \bbI_\sfW$, one readily checks that
\[
W_j^\dagger W_k = \delta_{jk} \bbI_\sfW.
\]
The switch operators $B_1, B_2, B_3$ consequently propagate the $\sfC\sfW$ system through these intermediate states:
\[
B_i W_j = \begin{cases}
    W_i, & j = i-1,\\
    W_{i-1}, & j = i,\\
    0, & \text{else}.
\end{cases}
\]
Now we introduce the nonuniform couplings. These are encoded in the Hamiltonian term $h = J_1 B_1 + J_2 B_2 + J_3 B_3$ via
\[
\begin{split}
    h W_0 &= J_{1} B_1 W_0 = J_{1} W_1,\\
    h W_1 &= J_{1} B_1 W_1 + J_{2} B_2 W_1 = J_{1} W_0 + J_{2} W_2,\\
    h W_2 &= J_{2} B_2 W_2 + J_{3} B_3 W_2 = J_{2} W_1 + J_{3} W_3,\\
    h W_3 &= J_{3} B_3 W_3 = J_{3} W_2.
\end{split}
\]
Thus the $W_i$ maps locally obey \cref{eq:weighted_hops} and the sequence encodes $\CNOT(q_1; q_2)$ at the exit clock qubit $d$.

The gadget for a one-qubit gate $G$ is the standard Feynman clock construction, with the isometries
\[
    V_0 \ket{\phi} = \ket{c} \otimes \ket{\phi}, \qquad V_1 \ket{\phi} = \ket{d} \otimes G \ket{\phi}
\]
satisfying $V_0^\dagger V_1 = 0$. In this case the Hamiltonian term is $h = J(E_{dc} \otimes G + E_{cd} \otimes G^\dagger)$ in $H_\sw$, obeying
\[
h V_0 = JV_1, \qquad h V_1 = JV_0.
\]
The desired isometries $Q_j$ are then formed by concatenating, for a given gate $G_k$, an appropriate local isometry gadget $L \in \{W_0, W_1, W_2, W_3, V_0, V_1\}$ with the circuit prefix $G_{k-1} \cdots G_1$. This satisfies the global condition \cref{eq:weighted_hops} because the exit of each local gadget implements the desired gate $G_k$, while the overlapping entrance of the next gadget does nothing (so the two endpoints agree). At the final clock state (we order the clock to progress from left to right) this implements the circuit $V(a) = G_N \cdots G_2 G_1$, by construction.
\end{proof}

We remark that the new number of effective terms in $H_\sw$ is $N' = (N - r) + 3r = N + 2r$, where $r$ is the number of $\CNOT$ gates. Hence the number of physical clock qubits is $N+1 + 4r = N' + 1 + 2r$, where $N+1$ is the original number of qubits (before the railroad switches) and $4r$ is the number of extra clock qubits introduced by the railroad switches. The Hamiltonian $H_\sw$ therefore acts on a total number of physical qubits
\begin{equation}\label{eq:hardness_encoded_num_qubits}
q = N + 1 + 4r + n + 3 = O(N + n)
\end{equation}
where the extra three qubits are the ancillas $\sfF, \sfR, \sfS$, and we use the fact that $r \leq N$.

\paragraph*{Padding the circuit.}
Now we construct a new circuit, essentially by padding with identity gates, such that the long-time decay of the memory kernel is guaranteed while still implementing $V(a)$ (hence preserving $\BQP$-hardness). Let us relabel the number of gates and effective clock transitions as $N_0$ and $N_0'$, respectively, from the construction of $V(a)$ above. Observe that if $r$ is the number of $\CNOT$ gates, then $N_0' = N_0 + 2r$. We append
\[
P = (N_0' + n + 2)^3 - N_0'
\]
identity gates after the final $\CNOT(\sfR; \sfS)$ gate, each to be implemented by the first case of \cref{eq:h_k}. This new circuit clearly still implements $V(a)$, with $N = N_0 + P$ gates and $N' = N_0' + P = (N_0' + n + 2)^3$ effective clock transitions. We shall denote
\begin{equation}\label{eq:hardness_output_position}
    k_{\mathrm{out}} = N_0' - 1
\end{equation}
as the first clock state at which $\sfS$ is acted nontrivially on. It is straightforward to see that \cref{lem:clock_isometry} continues to apply to this padded construction, and the resulting Hamiltonian remains three-local on $q = N+1+4r+n+3 = \Theta(N')$ qubits.

Henceforth, we use $H_\sw$, $N$, $N'$, $q$, and $Q_k$ in reference to this padded construction. It remains to formalize how time evolution under $H_\sw$ behaves, which is a short corollary of \cref{lem:clock_isometry}.

\begin{corollary}\label{cor:clock_hamiltonian}
    Introduce a logical clock register $\overline{\sfC}$ of dimension $N'+1$ (in contrast to the physical clock register $\sfC$ of dimension $2^{N' + 1 + 2r}$). Define the clock Hamiltonian on $\overline{\sfC}$,
    \begin{equation}\label{eq:logical_clock_hamiltonian}
        H_\clock = \sum_{k=1}^{N'} J_k (\ketbra{k}{k-1} + \ketbra{k-1}{k}),
    \end{equation}
    and an isometry
    \begin{equation}
        Q : \overline{\sfC}\sfW \to \sfC\sfW, \qquad Q (\ket{k} \otimes \ket{\phi}) = Q_k \ket{\phi}
    \end{equation}
    where the $J_k$ and $Q_k$ are from \cref{lem:clock_isometry}. Then we have
    \begin{equation}
        H_\sw Q = Q(H_\clock \otimes \bbI_\sfW)
    \end{equation}
    and hence
    \begin{equation}
        e^{-itH_\sw} Q_0 \ket{\phi} = \sum_{k=0}^{N'} c_k(t) Q_k \ket{\phi}, \quad c_k(t) = \braket{k | e^{-itH_\clock} | 0}
    \end{equation}
    for any $\ket{\phi}$ on $\sfW$.
\end{corollary}

\begin{proof}
By \cref{lem:clock_isometry},
\[
Q^\dagger Q
=
\sum_{j,k=0}^{N'} \ketbra{j}{k}\otimes Q_j^\dagger Q_k
=
\bbI_{\overline{\sfC}}\otimes\bbI_\sfW,
\]
so $Q$ is an isometry. For every $0\le k\le N'$ and every
$\ket{\phi}$ on $\sfW$, the same lemma gives
\[
\begin{aligned}
H_\sw Q(\ket{k}\otimes\ket{\phi})
&=H_\sw Q_k\ket{\phi}\\
&=J_kQ_{k-1}\ket{\phi}+J_{k+1}Q_{k+1}\ket{\phi}\\
&=Q(H_\clock\otimes\bbI_\sfW)
  (\ket{k}\otimes\ket{\phi}),
\end{aligned}
\]
where absent endpoint terms are omitted. These input vectors span
$\overline{\sfC}\sfW$, hence
\[
H_\sw Q=Q(H_\clock\otimes\bbI_\sfW).
\]
By induction on powers, the following also holds:
\[
H_\sw^m Q=Q(H_\clock\otimes\bbI_\sfW)^m,
\qquad m\geq 0.
\]
Now apply this to the Taylor series of the exponential function:
\[
e^{-itH_\sw}Q
=
Q(e^{-itH_\clock}\otimes\bbI_\sfW).
\]
Since $Q_0\ket{\phi}=Q(\ket{0}\otimes\ket{\phi})$, it follows that
\[
\begin{aligned}
e^{-itH_\sw}Q_0\ket{\phi}
&=Q\bigl(e^{-itH_\clock}\ket{0}\otimes\ket{\phi}\bigr)\\
&=\sum_{k=0}^{N'}
  \langle k|e^{-itH_\clock}|0\rangle\,Q_k\ket{\phi},
\end{aligned}
\]
as claimed.
\end{proof}

\subsection{Reduced dynamics of the system}

Now we express the reduced dynamics of the three-local Hamiltonian $H_\sw$ within the one-qubit system $\sfS$. This is described by the channel
\begin{equation}
    \calC(t)(\rho) = \Tr_\sfB[e^{-itH_\sw} (\rho \otimes \sigma_\sfB) e^{itH_\sw}], \qquad \sigma_\sfB = \ketbra{1 0 \cdots 0}{1 0 \cdots 0}_\sfC \otimes \ketbra{0^{n+2}}{0^{n+2}}_\sfD.
\end{equation}
The registers involved here are the bath $\sfB = \sfC\sfF\sfO\sfO'\sfR$, the work register $\sfW = \sfF\sfO\sfO'\sfR\sfS$, and their intersection $\sfD = \sfF\sfO\sfO'\sfR$. Recall that our decomposition of $V(a)$ acts strictly on $\sfD$ until its final gate, $\CNOT(\sfR; \sfS)$. The following theorem gives the form of this channel. Recall the definition of $k_{\mathrm{out}}$ from \cref{eq:hardness_output_position}.

\begin{theorem}\label{thm:channel_f(t)}
    For an arbitrary one-qubit state $\rho$ on $\sfS$,
    \begin{equation}
        \calC(t)(\rho) = (1 - ap \, f(t)) \rho + ap \, f(t) X \rho X
    \end{equation}
    where
    \begin{equation}
        f(t) = \sum_{k=k_{\mathrm{out}}}^{N'} |c_k(t)|^2
    \end{equation}
    with $c_k(t) = \braket{k | e^{-itH_\clock} | 0}$ as in \cref{cor:clock_hamiltonian}.
\end{theorem}

\begin{proof}
    First consider a pure state $\ket{\psi}$ on $\sfS$. Let $\sigma_\sfB = \ketbra{\omega}{\omega}_\sfB$. \cref{cor:clock_hamiltonian} gives
    \[
    \ket{\Psi(t)}_{\sfC\sfW} = e^{-itH_\sw} (\ket{\omega}_{\sfB} \otimes \ket{\psi}_\sfS) = \sum_{k=0}^{N'} c_k(t) Q_k (\ket{0^{n+2}}_\sfD \otimes \ket{\psi}_\sfS).
    \]
    Next, trace out the bath $\sfB = \sfC\sfD$. Since the clock is constructed such that each distinct gadget has disjoint support in the clock from all other gadgets, no cross terms survive when taking the partial trace. Thus, defining
    \[
    \calC_k(\rho) = \Tr_{\sfC\sfD}\mathopen{}\left[ Q_k (\ketbra{0^{n+2}}{0^{n+2}}_\sfD \otimes \rho) Q_k^\dagger \right]\mathclose{},
    \]
    we can write
    \[
    \calC(t)(\ketbra{\psi}{\psi}) = \Tr_\sfB \ketbra{\Psi(t)}{\Psi(t)} = \sum_{k=0}^{N'} |c_k(t)|^2 \calC_k(\ketbra{\psi}{\psi}).
    \]
    By linearity, we can replace $\ketbra{\psi}{\psi}$ with any mixed density operator $\rho$.

    Now let us inspect the microscopic behavior of the clock construction on $\sfS$. The system is only acted on by the output $\CNOT(\sfR; \sfS)$ gate. Moreover, if we look at the railroad switch for that gate, it has four stages:~the entrance at $k = N'_0-3$, two intermediate stages at $k = N'_0-2$ and $N'_0-1$, and the exit at $k = N'_0$. By \cref{eq:W_isometry}, only the last two stages involve the target qubit $q_2 = \sfS$. All prior gadgets act trivially on $\sfS$. Obviously, all padded identity gates afterwards also leave $\sfS$ unchanged. This gives us a massive simplification:
    \[
    \calC_k(\rho) = \rho \qquad \text{for all } 0 \leq k < k_{\mathrm{out}}.
    \]
    It remains to analyze the stages during which the output $\CNOT(\sfR; \sfS)$ acts.

    Let $\ket{\beta}$ be the state on $\sfD$ immediately before the $\CNOT$:
    \[
    \ket{\beta} = \Toffoli(\sfF, \sfO; \sfR) \cdot U \cdot R_y(a) \ket{0^{n+2}}_\sfD.
    \]
    Write $\ket{\beta_b} = (\bbI_{\sfF\sfO\sfO'} \otimes \ketbra{b}{b}_\sfR) \ket{\beta}$ for $b \in \{0,1\}$, so that $\ket{\beta} = \ket{\beta_0} + \ket{\beta_1}$ is an orthogonal decomposition. We can compute the norms by observing that $\sfF$ and $\sfO\sfO'$ are independent before the Toffoli, and $\sfR$ is initially $\ket{0}$. Thus the mass on $\ket{\beta_1}$ factorizes, $\|\ket{\beta_1}\|^2 = ap$, and hence $\|\ket{\beta_0}\|^2 = 1 - ap$. The second intermediate stage of the $\CNOT(\sfR; \sfS)$ switch gadget has the history state
    \[
    Q_{k_{\mathrm{out}}} (\ket{0^{n+2}}_\sfD \ket{\psi}_\sfS) = \ket{\ell_2}_\sfC\ket{\beta_0}_\sfD\ket{\psi}_\sfS + \ket{u_2}_\sfC\ket{\beta_1}_\sfD X_\sfS\ket{\psi}_\sfS.
    \]
    By orthogonality of the states on $\sfC$ and $\sfD$, cross terms vanish when tracing out those registers and so
    \[
    \calC_{k_{\mathrm{out}}}(\rho) = (1 - ap)\rho + ap X \rho X.
    \]
    Meanwhile, the exit stage has history state
    \[
    Q_{N'_0}(\ket{0^{n+2}}_\sfD \ket{\psi}_\sfS) = \ket{d}_\sfC (\ket{\beta_0}_\sfD \ket{\psi}_\sfS + \ket{\beta_1}_\sfD X_\sfS \ket{\psi}_\sfS).
    \]
    The register $\sfD$ still has orthogonality so cross terms vanish again when tracing out $\sfC\sfD = \sfB$, yielding
    \[
    \calC_{N'_0}(\rho) = (1 - ap) \rho + ap X \rho X
    \]
    as well. Since all later clock transitions are identity gates, $\calC_k(\rho)=(1-ap)\rho+apX\rho X$ for every $k\geq k_{\mathrm{out}}$.

    Finally we combine these results for all $\calC_k(\rho)$. Recall $f(t)=\sum_{k=k_{\mathrm{out}}}^{N'}|c_k(t)|^2$ and use the fact that, by unitarity, $\sum_{k=0}^{N'} |c_k(t)|^2 = 1$, to get
    \[
    \begin{split}
    \calC(t)(\rho) &= (1 - f(t)) \rho + f(t) [(1 - ap) \rho + ap X \rho X]\\
    &= (1 - f(t) \, ap) \rho + f(t) \, ap X \rho X,
    \end{split}
    \]
    as claimed.
\end{proof}

An immediate consequence is that this function $f(t)$ directly modifies the acceptance probability.

\begin{corollary}
    For $\sfS$ initialized in $\ket{0}$ and evolved for time $t$, $\Pr(\sfS = 1) = ap \, f(t)$.
\end{corollary}

\begin{proof}
    Take $\rho = \ketbra{0}{0}$ and evaluate $\braket{1 | \calC(t)(\rho) | 1}$.
\end{proof}

Thus we will seek instances wherein at the final evolution time $T$, $f(T) = 1$. At the same time, our goal is to find hard instances where the memory kernel $\calK(t)$ has a small integrated norm after a cutoff time $t_c \ll T$. We analyze this aspect next.

\subsection{Bounding the integrated memory kernel}

First we relate $\calK(t)$ to $f(t)$ in terms of its first and second derivatives. Recall the Nakajima--Zwanzig equation,
\begin{equation}
\calC'(t)
=
(\Tr_\sfB\circ\,\calL\circ\calE)\circ \calC(t)
+
\int_0^t\calK(t-t')\calC(t')\,dt'
\label{eq:kernel_NZ_general}
\end{equation}
where the superoperators $\calE, \calQ, \calL$ from \cref{eq:kernel_aux_superoperators} are defined with respect to the Hamiltonian $H = H_\sw$. Accordingly, we begin by analyzing the integral over the full interval $[0, T]$; later, we analyze the cutoff interval.

\begin{lemma}\label{lem:intermediate_memory_kernel_bound}
    Let $\calK(t)$ be defined as in \cref{eq:hardness_mem_kernel_def} with respect to the Hamiltonian $H_\sw$ and the initial bath state $\sigma_\sfB$. Define
    \[
    v_T = \int_0^T |f'(t)| \, dt.
    \]
    If $2apv_T < 1$, then
    \begin{equation}\label{eq:int_kernel_norm_bound}
    \int_0^T \|\calK(t)\|_\rmF \, dt \leq \frac{2\sqrt{2}\,ap}{1-2apv_T} \int_0^T |f''(t)|\,dt.
    \end{equation}
\end{lemma}

\begin{proof}
We begin by showing that the first term in \cref{eq:kernel_NZ_general} vanishes for $H_\sw$.
Starting from the definition of $\calC(t)$ and applying the product rule, we obtain
\[
\calC'(t)(\rho)
=
\Tr_\sfB\mathopen{}\left[
(-iH_\sw)e^{-itH_\sw}
(\rho\otimes\sigma_\sfB)e^{itH_\sw}
\right] +
\Tr_\sfB\mathopen{}\left[
e^{-itH_\sw}(\rho\otimes\sigma_\sfB)
e^{itH_\sw}(iH_\sw)
\right].
\]
Evaluating at $t=0$ gives
\[
\calC'(0)(\rho)
=-i\Tr_\sfB\mathopen{}\left[
H_\sw(\rho\otimes\sigma_\sfB)
-(\rho\otimes\sigma_\sfB)H_\sw
\right] =\Tr_\sfB[\calL(\rho\otimes\sigma_\sfB)].
\]
This implies that the first term is the derivative at $t=0$, $\calC'(0) = \Tr_\sfB \circ \, \calL \circ \calE$.

Recall that every term of $H_\sw$, after expanding Hermitian conjugates, is of the form $J E_{uv}\otimes M$, where $J$ is a scalar, $u\neq v$, $E_{uv}=\sigma_u^+\sigma_v^-$ acts on the clock register $\sfC$, and $M$ acts on $\sfD\sfS$. 
Write
\[
\ket{c}=\ket{10\cdots0}_\sfC,
\qquad
\ket{d}=\ket{0^{n+2}}_\sfD,
\]
so that $\sigma_\sfB = \ketbra{c}{c}_\sfC \otimes \ketbra{d}{d}_\sfD$. For $u\ne v$, we have
\[
\braket{c | E_{uv} | c}=0.
\]
Indeed, if clock qubit $v$ is $\ket{0}$, then $\sigma_v^-\ket{c}=0$. Otherwise, $E_{uv}$ transfers the excitation from $v$ to $u$, producing a state orthogonal to $\ket{c}$.

Let us order the tensor factors according to $\sfC\sfD\sfS$. The contribution of the term $J E_{uv} \otimes M$ to $\Tr_\sfB\mathopen{}\left[H_\sw(\rho \otimes \sigma_\sfB)\right]$ is
\[
\Tr_{\sfB}\mathopen{}\left[
(J E_{uv}\otimes M)
(\ketbra{c}{c}\otimes\ketbra{d}{d}\otimes\rho)
\right] =
J\braket{c | E_{uv} | c}
\Tr_\sfD\mathopen{}\left[
M(\ketbra{d}{d}\otimes\rho)
\right]
=0.
\]
The reverse-order term also vanishes:
\[
\Tr_{\sfB}\mathopen{}\left[
(\ketbra{c}{c}\otimes\ketbra{d}{d}\otimes\rho)
(J E_{uv}\otimes M)
\right] =
J\braket{c | E_{uv} | c}\,
\Tr_\sfD\mathopen{}\left[
(\ketbra{d}{d}\otimes\rho)M
\right]
=0.
\]
Thus $\Tr_\sfB[\calL(\rho\otimes\sigma_\sfB)]=0$ for all $\rho$, or equivalently $\Tr_\sfB \circ \, \calL \circ \calE = 0$, and so the Nakajima--Zwanzig equation reduces to
\begin{equation}\label{eq:kernel_NZ_convolution}
\calC'(t)=\int_0^t\calK(t-t')\calC(t')\,dt'
\end{equation}
here.

Let us change the integration variables for convenience, $s = t-t'$:
\[
\calC'(t)=\int_0^t\calK(s)\calC(t-s)\,ds.
\]
To get the second derivative, apply the Leibniz integral rule:
\[
\calC''(t)
=\calK(t)\calC(0)
+\int_0^t\calK(s)\calC'(t-s)\,ds =\calK(t)
+\int_0^t\calK(s)\calC'(t-s)\,ds,
\]
where the second equality follows because $\calC(0)=\calI$ is the identity channel at $t = 0$. Rearranging this gives
\begin{equation}\label{eq:kernel_volterra_identity}
\calK(t)
=
\calC''(t)-\int_0^t\calK(s)\calC'(t-s)\,ds.
\end{equation}

Now let us compute the relevant norms of these derivatives. By \cref{thm:channel_f(t)},
we can write
\[
\calC(t)=\calI+ap\,f(t)\calB,
\qquad \text{where }
\calB(A)=XAX-A.
\]
Since the only time-dependent component of this expression is $f(t)$, we have
\[
\calC'(t)=ap\,f'(t)\calB,
\qquad
\calC''(t)=ap\,f''(t)\calB.
\]
Using the orthonormal
operator basis $\{\bbI, X, Y, Z\} / \sqrt{2}$, the matrix representation of $\calB$ is $\calB = \diag(0, 0, -2, -2)$, which has spectral and Frobenius norms $\|\calB\|=2, \|\calB\|_\rmF=2\sqrt{2}$, respectively.
Since $a,p\geq0$, this implies
\[
\|\calC'(t)\|=2ap|f'(t)|,
\qquad
\|\calC''(t)\|_\rmF
=2\sqrt{2}\,ap|f''(t)|.
\]

Integrating these, we find
\begin{equation}
\int_0^T\|\calC'(t)\|\,dt
=2apv_T
\label{eq:kernel_Cprime_norm}
\end{equation}
and
\begin{equation}
\int_0^T\|\calC''(t)\|_\rmF\,dt
=
2\sqrt{2}\,ap\int_0^T|f''(t)|\,dt.
\label{eq:kernel_Cdoubleprime_norm}
\end{equation}
Now use the Frobenius norm inequality $\|\calA\calB\|_\rmF\leq\|\calA\|_\rmF\|\calB\|$ for $\calA, \calB$ of compatible dimensions. Applying this and the triangle inequality to \cref{eq:kernel_volterra_identity}, we obtain
\begin{equation}
\|\calK(t)\|_\rmF
\leq
\|\calC''(t)\|_\rmF
+
\int_0^t
\|\calK(s)\|_\rmF
\|\calC'(t-s)\|\,ds.
\end{equation}
Integrating from $0$ to $T$ gives
\begin{equation}\label{eq:int_K_intermediate}
\int_0^T\|\calK(t)\|_\rmF\,dt
\leq
\int_0^T\|\calC''(t)\|_\rmF\,dt
+
\int_0^Tdt\int_0^t ds\,
\|\calK(s)\|_\rmF
\|\calC'(t-s)\|
\end{equation}
First, consider the double integral. We can interchange the integration order:~for fixed $s$, substituting $u=t-s$ yields
\[
\begin{aligned}
\int_0^Tdt\int_0^t ds\,
\|\calK(s)\|_\rmF\|\calC'(t-s)\|
&=
\int_0^Tds\,\|\calK(s)\|_\rmF
\int_s^Tdt\,\|\calC'(t-s)\|\\
&=
\int_0^Tds\,\|\calK(s)\|_\rmF
\int_0^{T-s}du\,\|\calC'(u)\|.
\end{aligned}
\]
Since $0\leq T-s\leq T$, the inner
integral satisfies
\[
\int_0^{T-s}\|\calC'(u)\|_{2\to2}\,du
\leq\int_0^T\|\calC'(u)\|\,du=2apv_T
\]
by \cref{eq:kernel_Cprime_norm}.
Combining this with
\cref{eq:kernel_Cdoubleprime_norm,eq:int_K_intermediate},
we conclude that
\[
\int_0^T\|\calK(t)\|_\rmF\,dt
\leq
2\sqrt{2}\,ap\int_0^T|f''(t)|\,dt +
2apv_T\int_0^T\|\calK(s)\|_\rmF\,ds.
\]
Rearranging gets
\begin{equation}
(1-2apv_T)
\int_0^T\|\calK(t)\|_\rmF\,dt
\leq
2\sqrt{2}\,ap\int_0^T|f''(t)|\,dt,
\end{equation}
which proves the lemma under the assumption $1-2apv_T>0$.
\end{proof}

Next, we give a bound on the tail of the integral after the cutoff $t_c$.

\begin{lemma}\label{lem:hardness_weighted_kernel_bound}
Let $s\geq0$ and define
\[
w_s=\int_0^T e^{st}|f'(t)|\,dt.
\]
If $2apw_s<1$, then for any $0\leq t_c\leq T$,
\begin{equation}\label{eq:hardness_weighted_kernel_tail}
\int_{t_c}^T\|\calK(t)\|_\rmF\,dt
\leq
\frac{2\sqrt{2}\,ap\,e^{-st_c}}{1-2apw_s}
\int_0^T e^{st}|f''(t)|\,dt.
\end{equation}
\end{lemma}

\begin{proof}
Multiplying \cref{eq:kernel_volterra_identity} by $e^{st}$, taking Frobenius norms, and integrating as in the proof of \cref{lem:intermediate_memory_kernel_bound}, we obtain
\[
\int_0^T e^{st} \|\calK(t)\|_\rmF \, dt \leq 2\sqrt{2} \, ap \int_0^T e^{st} |f''(t)| \, dt + 2apw_s \int_0^T e^{st} \|\calK(t)\|_\rmF \, dt,
\]
where we used $e^{st}=e^{su}e^{s(t-u)}$ for the convolution term. Rearranging using $2apw_s<1$ gives the weighted integrated bound. Finally, since $e^{st}\geq e^{st_c}$ for $t\geq t_c$, we obtain \cref{eq:hardness_weighted_kernel_tail}.
\end{proof}

\subsection{Choice of clock Hamiltonian weights}

We now choose the weights $J_k$ in $H_\clock$ (hence in $H_\sw$) so that the clock reaches the final computational history state at a time $T=\Theta(N')$, while the probability $f(t)$ of having passed the output gate has sufficiently small weighted derivatives to control the memory tail. The weights must also remain bounded independent of circuit size.

\paragraph*{Motivation for the weights.}
Before proving the formal construction, we provide the technical insight into how to choose the weights. We can construct them by restricting a simple auxiliary Hamiltonian to a permutation-symmetric subspace. Our approach follows the mechanism underlying the perfect state transfer of Christandl \textit{et al}.~\cite{christandl2004perfect}

Consider a simple auxiliary Hamiltonian on $N'$ qubits:
\[
H_{\aux}=\frac{1}{N'}\sum_{j=1}^{N'}X_j.
\]
This is merely a mathematical device for understanding the construction. We show later how to encode this into our physical Hamiltonian. Since all $X_j$ commute, the evolution applied to $\ket{0^{N'}}$ factorizes:
\[
\begin{aligned}
e^{-itH_{\aux}}\ket{0^{N'}}
=\bigotimes_{j=1}^{N'}e^{-itX_j/N'}\ket{0} 
=\bigotimes_{j=1}^{N'}\left(\cos(t/N')\ket{0}-i\sin(t/N')\ket{1}\right).
\end{aligned}
\]
In particular, at $T=\pi N'/2$, $e^{-iTH_{\aux}}\ket{0^{N'}}
=(-i)^{N'}\ket{1^{N'}}$.
Thus the auxiliary system exhibits perfect transfer from $\ket{0^{N'}}$ to $\ket{1^{N'}}$, which is the trajectory endpoint of the clock in unary.

The relevant observation is that this evolution remains entirely within the $(N'+1)$-dimensional symmetric subspace. For $0\leq k\leq N'$, define the Dicke states
\[
\ket{D_k}
=
\frac{1}{\sqrt{\binom{N'}{k}}}
\sum_{\substack{x\in\{0,1\}^{N'}\\ |x|=k}}\ket{x},
\]
where $|x|$ is the Hamming weight of $x$. These states form an orthonormal basis for the symmetric subspace. We can compute the matrix elements of $\sum_jX_j$ in this basis by counting bit flips. For each bit string $y$ of weight $k+1$, there are exactly $k+1$ strings of weight $k$ that can be transformed into $y$ by flipping a $0$ to $1$. Comparing the normalization factors of $\ket{D_k}$ and $\ket{D_{k+1}}$, the mass of $\ket{D_{k+1}}$ in $\sum_jX_j\ket{D_k}$ is given by
\[
\begin{aligned}
\braket{D_{k+1} | \sum_{j=1}^{N'} X_j | D_k} &= \sum_{j=1}^{N'} \frac{1}{\sqrt{\binom{N'}{k+1}\binom{N'}{k}}} \sum_{\substack{y\in\{0,1\}^{N'}\\ |y|=k+1}} \sum_{\substack{x\in\{0,1\}^{N'}\\ |x|=k}} \braket{y | X_j | x}\\
&= \frac{1}{\sqrt{\binom{N'}{k+1}\binom{N'}{k}}} (k+1) \binom{N'}{k+1} \\
&= \sqrt{(k+1)(N'-k)}.
\end{aligned}
\]
By an analogous argument, $\braket{D_{k-1} | \sum_{j} X_j | D_k} = \sqrt{k(N'+1-k)}$. Consequently,
\begin{equation}\label{eq:Haux_path}
H_{\aux}\ket{D_k}
= \frac{\sqrt{k(N'+1-k)}}{N'}\ket{D_{k-1}} +\frac{\sqrt{(k+1)(N'-k)}}{N'}\ket{D_{k+1}},
\end{equation}
omitting endpoints. Recalling \cref{eq:logical_clock_hamiltonian}, we see that this is precisely the clock Hamiltonian $H_\clock$ under the identification $\ket{k}\leftrightarrow\ket{D_k}$. Thus we will choose the physical Hamiltonian $H_\sw$ such that its encoded clock path has weights
\begin{equation}\label{eq:hardness_clock_weights}
J_k=\frac{\sqrt{k(N'+1-k)}}{N'},
\qquad 1\leq k\leq N'.
\end{equation}
Note that all $J_k \leq \frac{N'+1}{2N'} \leq 1$ for every $N' \geq 1$, thereby satisfying our requirement of bounded interaction strengths.

\paragraph*{The physical construction.} Now we show what this choice looks like in our physical Hamiltonian.

\begin{lemma}\label{lem:hardness_exact_clock}
Choose the couplings in $H_\sw$ according to \cref{eq:hardness_clock_weights}, with the weights assigned in the order of the effective clock transitions in \cref{lem:clock_isometry}. Then, the evolved state amplitudes $c_k(t)$ as in \cref{cor:clock_hamiltonian} are
\begin{equation}\label{eq:hardness_clock_amplitudes}
c_k(t)
=
\sqrt{\binom{N'}{k}}
\left(-i\sin\frac{t}{N'}\right)^k
\left(\cos\frac{t}{N'}\right)^{N'-k},
\qquad 0\leq k\leq N'.
\end{equation}
In particular, for $T=\pi N'/2$, we have
\[
c_{N'}(T)=(-i)^{N'} \qquad \text{and}
\qquad c_k(T)=0 \text{ for all } k<N'.
\]
\end{lemma}

\begin{proof}
Recall from \cref{cor:clock_hamiltonian} that
\[
H_\clock
=
\sum_{k=1}^{N'}
J_k(\ketbra{k}{k-1}+\ketbra{k-1}{k}).
\]
Let $D$ be the isometry from the logical clock space to the symmetric subspace of the auxiliary qubits, i.e., $D\ket{k}=\ket{D_k}$. By \cref{eq:Haux_path}, with the choice of weights
\[
J_k=\frac{\sqrt{k(N'+1-k)}}{N'},
\]
we have $H_{\aux}D=DH_\clock$. Hence $e^{-itH_{\aux}}D=De^{-itH_\clock}$.

Since $D\ket{0}=\ket{0^{N'}}$, we have
\[
De^{-itH_\clock}\ket{0} = e^{-itH_{\aux}}\ket{0^{N'}} =\bigotimes_{j=1}^{N'}
\left(\cos(t/N')\ket{0}-i\sin(t/N')\ket{1}\right).
\]
Expanding the tensor product and grouping strings by their Hamming weights, every string of weight $k$ has amplitude
\[
\left(-i\sin\frac{t}{N'}\right)^k
\left(\cos\frac{t}{N'}\right)^{N'-k}.
\]
There are $\binom{N'}{k}$ such strings, and their normalized uniform superposition is $\ket{D_k}$. Thus
\[
\braket{D_k | e^{-itH_{\aux}} | 0^{N'}} = \sqrt{\binom{N'}{k}}
\left(-i\sin\frac{t}{N'}\right)^k
\left(\cos\frac{t}{N'}\right)^{N'-k},
\]
which via the isometry $D$ is equal to $\braket{k|e^{-itH_\clock}|0}=c_k(t)$, proving the claim.
\end{proof}

As an immediate consequence, since the clock is entirely in the last state at $T=\pi N'/2$ and $k_{\mathrm{out}}\leq N'$, we have $f(T) = 1$ for $T=\pi N'/2$, as desired for our construction.

Next we compute the exponentially weighted derivatives necessary to bound the memory tail via \cref{lem:hardness_weighted_kernel_bound}. The binomial profile reaches the earlier output position on a time scale $\sqrt{N'k_{\mathrm{out}}}$, which is much shorter than $T$ because of the padding.

\begin{lemma}\label{lem:hardness_clock_derivatives}
Let $N'\geq3$, $1\leq k_{\mathrm{out}}\leq N'$, and $T=\pi N'/2$. For the weights in \cref{eq:hardness_clock_weights}, the function $f(t)$ from \cref{thm:channel_f(t)} satisfies
\[
f(0)=0,\qquad f(T)=1,\qquad f'(t)\geq0\quad\text{for }0\leq t\leq T,
\]
and $v_T=\int_0^T|f'(t)|\,dt=1$. Furthermore, there exist universal constants $\theta,C>0$ such that, with $s=\theta/\sqrt{N'k_{\mathrm{out}}}$,
\begin{equation}\label{eq:hardness_f_weighted_prime}
\int_0^T e^{st}f'(t)\,dt\leq\frac32
\end{equation}
and
\begin{equation}\label{eq:hardness_f_second_bound}
\int_0^T e^{st}|f''(t)|\,dt\leq\frac{C}{\sqrt{N'}}.
\end{equation}
\end{lemma}

\begin{proof}
By \cref{eq:hardness_clock_amplitudes}, the probability of occupying logical clock state $\ket{k}$ is
\[
|c_k(t)|^2=\binom{N'}{k}\sin^{2k}(t/N')\cos^{2(N'-k)}(t/N').
\]
Define $u(t)=\sin^2(t/N')$. Then $1-u(t)=\cos^2(t/N')$, and the probability of having passed the output $\CNOT(\sfR; \sfS)$ gate is
\begin{equation}\label{eq:hardness_padded_binomial_tail}
f(t)=\sum_{k=k_{\mathrm{out}}}^{N'}\binom{N'}{k}u(t)^k(1-u(t))^{N'-k}.
\end{equation}
The endpoint values follow from $u(0)=0$ and $u(T)=1$.

To compute the derivative, we first differentiate with respect to $u$:
\[
\frac{df}{du}=N'\binom{N'-1}{k_{\mathrm{out}}-1}
 u^{k_{\mathrm{out}}-1}(1-u)^{N'-k_{\mathrm{out}}}.
\]
Since $u'(t)=2\sqrt{u(t)(1-u(t))}/N'$, we can apply the chain rule to get
\begin{equation}\label{eq:hardness_f_prime_explicit}
f'(t)=2\binom{N'-1}{k_{\mathrm{out}}-1}
 u(t)^{k_{\mathrm{out}}-1/2}
 (1-u(t))^{N'-k_{\mathrm{out}}+1/2}.
\end{equation}
For $0\leq t\leq T$, this is nonnegative, and a simple check reveals
\[
v_T=\int_0^T f'(t)\,dt=f(T)-f(0)=1.
\]

It remains to bound the two weighted derivatives. We first use the fact that $f'(t)$ has a single maximum. The exponents in \cref{eq:hardness_f_prime_explicit} show that this maximum occurs at $t_*$ where
\[
u(t_*)=\frac{k_{\mathrm{out}}-1/2}{N'}.
\]
Since $\arcsin(x)\leq\pi x/2$ for $0\leq x\leq1$, we have
\begin{equation}\label{eq:hardness_f_peak_time}
t_*\leq\frac\pi2\sqrt{N'k_{\mathrm{out}}}.
\end{equation}
We also need a bound on the height of the maximum. Let $X$ be a binomial random variable with parameters $N'$ and $u$, and set $A=\mathbf{1}_{\{X\geq k_{\mathrm{out}}\}}$. Differentiating the binomial distribution gives
\[
\frac{df}{du}=\frac{\operatorname{Cov}(A,X)}{u(1-u)}.
\]
Using Cauchy--Schwarz, with $\operatorname{Var}(A)\leq1/4$, and $\operatorname{Var}(X)=N'u(1-u)$, we obtain
\[
\left|\frac{df}{du}\right|\leq\frac{\sqrt{N'}}{2\sqrt{u(1-u)}}.
\]
Multiplying by $u'(t)$ yields
\begin{equation}\label{eq:hardness_f_peak_height}
\max_{0\leq t\leq T} f'(t)\leq\frac1{\sqrt{N'}}.
\end{equation}

To bound the first weighted derivative, let us view $f(t)$ as the cumulative distribution function of a random variable $S$ supported on $[0,T]$. By \cref{eq:hardness_padded_binomial_tail},
\[
\Pr(S>t)=1-f(t)
=\Pr\left[\operatorname{Bin}(N',u(t))<k_{\mathrm{out}}\right].
\]
For $t\geq\pi\sqrt{N'k_{\mathrm{out}}}$, the inequality $\sin(t/N')\geq2t/(\pi N')$ gives
\[
\nu(t) := N'u(t)\geq\frac{4t^2}{\pi^2N'}\geq4k_{\mathrm{out}}.
\]
We apply a multiplicative Chernoff bound to obtain
\begin{equation}\label{eq:hardness_f_chernoff_tail}
1-f(t)\leq\exp\mathopen{}\left(-\frac{9\nu(t)}{32}\right)
\leq\exp\mathopen{}\left(-\frac{t^2}{2\pi^2 N'k_{\mathrm{out}}}\right)\mathclose{}.
\end{equation}
Now set $s=\theta/\sqrt{N'k_{\mathrm{out}}}$ for some constant $\theta > 0$. Integrating by parts and splitting at $t=\pi\sqrt{N'k_{\mathrm{out}}}$, we find
\[
\begin{aligned}
\int_0^T e^{st}f'(t)\,dt
&=1+s\int_0^T e^{st}(1-f(t))\,dt\\
&\leq1+\theta\int_0^\pi e^{\theta y}\,dy
+\theta\int_\pi^\infty\exp\mathopen{}\left(\theta y-\frac{y^2}{2\pi^2}\right)dy.
\end{aligned}
\]
The final two terms approach zero as $\theta \to 0$. We may therefore fix a universal constant $\theta>0$ such that the right-hand side is at most $3/2$, proving \cref{eq:hardness_f_weighted_prime}.

Finally, $f'$ increases from zero to its maximum at $t_*$ and decreases back to zero, so $f'(0)=f'(T)=0$. Rather than estimating $f''$ pointwise, we can integrate by parts on the two intervals to obtain
\[
\int_0^T e^{st}|f''(t)|\,dt
\leq2e^{st_*}f'(t_*)+s\int_0^T e^{st}f'(t)\,dt
\leq\frac{2e^{\pi\theta/2}}{\sqrt{N'}}+\frac{3\theta}{2\sqrt{N'k_{\mathrm{out}}}}.
\]
Since $k_{\mathrm{out}} \geq 1$, this final expression is bounded by $C/\sqrt{N'}$ for a universal constant $C > 0$, proving \cref{eq:hardness_f_second_bound}.
\end{proof}

We can now combine the derivative estimates with the memory-kernel bounds proved earlier. The exponential weight gives a bound on the kernel after a cutoff $t_c=O(T^{2/3}\log T)$, with the remaining tail decaying as $O(T^{-2})$. Thus it suffices to fix the rotation parameter of $R_y(a)$ to be a constant $a=1/4$.

\begin{corollary}\label{cor:hardness_constant_signal_memory}
{Let $T=\pi N'/2$, fix $a=1/4$, and define
\begin{equation}\label{eq:hardness_cutoff_choice}
t_c = \min\mathopen{}\left\{ T, \frac{3\sqrt{N'k_{\mathrm{out}}}}{2\theta} \log N' \right\}
\end{equation}
where $\theta$ is the constant from \cref{lem:hardness_clock_derivatives}. The reduced dynamics under $H_\sw$ with initial bath state $\sigma_\sfB$ obey
\begin{equation}\label{eq:hardness_constant_kernel_bound}
t_c=O(T^{2/3}\log T),\qquad
\int_{t_c}^T\|\calK(t)\|_\rmF\,dt=O(T^{-2})
\end{equation}
uniformly over all quantum circuit acceptance probabilities $p\in[0,1]$.} Furthermore, at time $T$ the measured qubit $\sfS$ initialized in $\ket{0}$ satisfies
\begin{equation}\label{eq:hardness_constant_readout}
\Pr(\sfS=1)=\frac{p}{4},
\qquad
\langle Z_\sfS(T)\rangle=1-\frac{p}{2}.
\end{equation}
\end{corollary}

\begin{proof}
For $a=1/4$ and $0\leq p\leq1$, the hypothesis of \cref{lem:hardness_weighted_kernel_bound} holds uniformly by \cref{eq:hardness_f_weighted_prime}, since
\[
2apw_s\leq\frac p2\cdot\frac32\leq\frac34<1.
\]
Applying \cref{lem:hardness_weighted_kernel_bound,eq:hardness_f_second_bound} therefore gives
\[
\begin{aligned}
\int_{t_c}^T\|\calK(t)\|_\rmF\,dt
&\leq\frac{2\sqrt{2}\,ap}{1-2apw_s}
 e^{-st_c}\int_0^T e^{st}|f''(t)|\,dt\\
&\leq\frac{C'}{\sqrt{N'}}
 \exp\mathopen{}\left(-\frac{\theta t_c}{\sqrt{N'k_{\mathrm{out}}}}\right)
\end{aligned}
\]
for a universal constant $C'$. If the minimum in \cref{eq:hardness_cutoff_choice} is attained at $T$, the tail is zero. Otherwise taking $t_c = \frac{3}{2\theta} \sqrt{N'k_{\mathrm{out}}} \log N'$, we get a bound of $C'/(N')^2=O(T^{-2})$.

Recall from our padded construction (\cref{eq:hardness_output_position} and the surrounding discussion), we have $k_{\mathrm{out}}\leq(N')^{1/3}$, hence $\sqrt{N'k_{\mathrm{out}}}\leq(N')^{2/3}$. Therefore from $N' = \Theta(T)$ we have $t_c=O(T^{2/3}\log T)$.

Finally, by \cref{lem:hardness_exact_clock} we have $f(T)=1$. \cref{thm:channel_f(t)} then gives the expression
\[
\calC(T)(\ketbra{0}{0})
=
\left(1-\frac p4\right)\ketbra{0}{0}
+\frac p4\ketbra{1}{1},
\]
whence the probability of measuring $\sfS=1$ is $p/4$, and the expectation of $Z_\sfS$ is $1-p/2$.
\end{proof}

\subsection{Assembling the completeness proof}\label{app:completeness-proof}

We are now ready to prove \cref{thm:hardness_formal_theorem}. We reduce from the standard $\BQP$-complete problem~\cite{kitaev2002classical}. Given a quantum circuit of $\poly(n)$ gates from $\calG$ on $n$ qubits, with acceptance probability $p$, decide between the two cases with at least $2/3$ probability:
\begin{itemize}
    \item $\YES$ instance:~$p \geq 2/3$,
    \item $\NO$ instance:~$p \leq 1/3$,
\end{itemize}
promised that one of them is the case.

\begin{proof}[Proof of \cref{thm:hardness_formal_theorem}]
    Containment in $\BQP$ is standard, so we focus on hardness. Let $U$ be any quantum circuit of $L$ gates on $n$ qubits with acceptance probability $p$. We assume $L = \poly(n)$. We construct the circuit $V(1/4)$ of $N_0=L+\Theta(1)$ gates (\cref{eq:Va_circuit}), append the $P=(N_0' + n + 2)^3 - N_0'$ identity gates, and subsequently define the Hamiltonian $H_\sw$ (\cref{eq:Hsw_def}) with bounded coefficients $J_k \leq 1$ according to \cref{eq:hardness_clock_weights,lem:hardness_exact_clock}. This Hamiltonian is three-local, and by \cref{eq:hardness_encoded_num_qubits} it acts on $q = \Theta(N') = \poly(n)$ qubits. By \cref{cor:hardness_constant_signal_memory}, the memory kernel obeys
    \[
    t_c = O(T^{2/3}\log T), \qquad \int_{t_c}^T\|\calK(t)\|_\rmF \, dt = O(T^{-2})
    \]
    for $T = \Theta(q)$, with respect to an initial product state $\ket{1, 0^{q-2}}$ on the bath. Thus we have satisfied the physical setup of \cref{prob:hardness_formal_problem}. It remains to establish hardness of the acceptance probability.

    We assume the promise that either $p \geq 2/3$ or $p \leq 1/3$. By \cref{cor:hardness_constant_signal_memory}, the reduction to $H_\sw$ dynamics gives $\Pr(\sfS = 1) = p/4$ at time $T$, so equivalently we are promised either $\Pr(\sfS = 1) \geq 1/6$ or $\Pr(\sfS = 1) \leq 1/12$. It is $\BQP$-hard to decide the $\YES$ vs.\ $\NO$ instances for $p$, and so the claim holds.
\end{proof}

\subsection{Forecasting the hard instance solutions}\label{app:forecasting-hard-instances}

We now show that our hybrid quantum--classical forecasting algorithm can solve this hard instance using queries to the quantum dynamics only up to evolution time $t_c=O(T^{2/3}\log T)$. For the parameters of \cref{thm:shot-forecast-final}, choose $n_f=\lceil T\rceil$, $\Delta t=T/n_f$, and $n_c=\lceil t_c/\Delta t\rceil$. Thus the step size is constant, $\Delta t=\Theta(1)$, and $n_c=O(T^{2/3}\log T)$. Since $t_c=O(T^{2/3}\log T)=o(T)$ and $\Delta t>1/2$, we have
$n_c\le 2t_c+1<T\le n_f$ for sufficiently large $T$, as \cref{thm:shot-forecast-final}
requires.

\begin{proof}[Proof of \cref{thm:forecasting-hard-instances}]
By \cref{thm:channel_f(t)}, the channels in the Pauli basis are $C_n=\operatorname{diag}(1,1,1-bf_n,1-bf_n)$, where
\[
b=p/2\leq1/2
\]
and $f_n=f(n\Delta t)$. Hence $\Gamma_{n_f-1}=\sum_{m=0}^{n_f-1}\|C_m\|_0=n_f$. 
Writing the exact transfer tensors in the Pauli basis as
\[
T_1=\operatorname{diag}(1,1,\tau_1,\tau_1),
\qquad
T_m=\operatorname{diag}(0,0,\tau_m,\tau_m)
\quad \text{for } m\geq2,
\]
we have $\|T_m\|=|\tau_m|$ for $m\geq2$.
To bound their cumulative norms, let $g_m=f_m-f_{m-1}$ and define the polynomial $G(z)=\sum_{m=1}^{n_f}g_m z^m$. The corresponding generating function is, up to order $n_f$,
\[
\sum_{m\geq1}\tau_m z^m
=z-\frac{b(1-z)G(z)}{1-bG(z)}.
\]
We can expand the generating function as a geometric series and compare coefficients to obtain, for $m\geq2$,
\[
\tau_m=-b\sum_{j=0}^{m-1}b^j
\bigl[(\nabla g)*g^{*j}\bigr]_m,
\qquad
(\nabla g)_m=g_m-g_{m-1},\quad g_0=0,
\]
where $*$ denotes discrete convolution and $g^{*0}$ is the unit sequence. To bound these coefficients, set $s=\theta/\sqrt{N'k_{\mathrm{out}}}$ and define
\[
A_s=\sum_{m=1}^{n_f}e^{sm\Delta t}g_m,\qquad
D_s=\sum_{m=1}^{n_f}e^{sm\Delta t}|g_m-g_{m-1}|.
\]
Since
$g_m=\int_{(m-1)\Delta t}^{m\Delta t}f'(t)\,dt$,
the bound from
\cref{eq:hardness_f_weighted_prime}
give
\[
A_s\leq e^{s\Delta t}\int_0^T e^{st}f'(t)\,dt
\leq\frac32e^{s\Delta t}.
\]
Furthermore, using $f'(0)=0$, for every $m\geq1$,
\[
|g_m-g_{m-1}|
\leq\int_{(m-1)\Delta t}^{m\Delta t}
\int_{\max\{0,t-\Delta t\}}^t|f''(u)|\,du\,dt.
\]
Summing with the exponential weights, and observing that each $u$ contributes over an interval of length at most $\Delta t$, we get using \cref{,eq:hardness_f_second_bound}:
\[
D_s\leq\Delta t\,e^{2s\Delta t}
\int_0^T e^{st}|f''(t)|\,dt
=O(\Delta t/\sqrt{N'}).
\]
Since $b\leq1/2$ and $s\Delta t=o(1)$, we have $bA_s\leq7/8$ for sufficiently large $N'$. By the triangle inequality and multiplicativity of the exponential weights under discrete convolution, we get the bound
\[
\begin{aligned}
\sum_{m=2}^{n_f}e^{sm\Delta t}\|T_m\|
&=\sum_{m=2}^{n_f}e^{sm\Delta t}|\tau_m|\\
&\leq bD_s\sum_{j=0}^\infty(bA_s)^j\\
&=\frac{bD_s}{1-bA_s}
=O(\Delta t/\sqrt{N'}).
\end{aligned}
\]
Therefore, by \cref{eq:hardness_cutoff_choice},
\[
\Sigma_{n_f}-\Sigma_{n_c}
=O\left(\frac{\Delta t}{\sqrt{N'}}e^{-st_c}\right)
=O(\Delta t\,T^{-2}).
\]

The channels are unital, so $c=\sup_n\|C_n\|=1$. For $m\ge2$,
$T_m=\mathrm{diag}(0,0,\tau_m,\tau_m)$ gives $\|T_m\|_{\mathrm F}=\sqrt2\,|\tau_m|$, so
$\tau^{\mathrm F}=\sum_{m=n_c+1}^{n_f}\|T_m\|_{\mathrm F}=\sqrt2\,(\Sigma_{n_f}-\Sigma_{n_c})$.
Since $d=2$, $\Gamma_{n_f-1}=n_f$, and $n_f\Delta t=T$, we have 
\[
  3cd\,\Gamma_{n_f-1}\,\tau^{\mathrm F}
  =6\sqrt2\,n_f\,(\Sigma_{n_f}-\Sigma_{n_c})
  =O(T^{-1})\leq\frac1{24}
\]
for sufficiently large $T = \Theta(q)$. Thus 
the cutoff condition of \cref{thm:shot-forecast-final} is satisfied with the choice $\epsilon=1/24$. Moreover, $\Sigma_{n_c}=1+O(T^{-1/2})$, and the same exponential weights bound the
first moment of the exact memory on the learning window. Since
$(m-1)e^{-sm\Delta t}\leq 1/(es\Delta t)$ for all $m$,
\[
  M^{(1)}_{\mathrm{ex}}=\sum_{m=2}^{n_c}(m-1)\|T_m\|
  \leq\frac{1}{es\Delta t}\sum_{m=2}^{n_f}e^{sm\Delta t}\|T_m\|
  =O\!\left(\frac{1}{s\sqrt{N'}}\right)
  =O\!\left(\frac{\sqrt{k_{\mathrm{out}}}}{\theta}\right)
  =O(T^{1/6}),
\]
using $k_{\mathrm{out}}\leq(N')^{1/3}$ and $N'=\Theta(T)$. With $c=1$, $d=2$,
$\Gamma_{n_f-1}=O(T)$, $1+\Sigma_{n_c}=O(1)$ and $n_c=O(T^{2/3}\log T)$, the two
terms of \cref{a-sample-N} are $O(T^3\log T)$ and $O(T^3\log^3T)$. Hence \cref{thm:shot-forecast-final} guarantees that the estimated channel $\check C_{n_f}$ obeys
\[
\|\Phi_{\check C_{n_f}}-\Phi_{C_{n_f}}\|_\diamond\leq\frac1{24}
\]
with probability at least $1-\delta$, using
$O(T^3\log^3(T)\log(T/\delta))$ queries to $e^{-iHt}$, all at evolution times $0 \leq t \leq n_c\Delta t=O(T^{2/3}\log T)$. The subsequent prediction of the $\BQP$-hard expectation value at time $T$ is performed classically in polynomial time. For every input state $\rho$,
$\bigl|\mathrm{Tr}\bigl[Z_{\mathsf S}\bigl(\Phi_{\check C_{n_f}}-\Phi_{C_{n_f}}\bigr)(\rho)\bigr]\bigr|
\le\bigl\|\Phi_{\check C_{n_f}}-\Phi_{C_{n_f}}\bigr\|_\diamond\le1/24<1/12$, so with
$\delta=1/3$ the computed $\langle Z_{\mathsf S}(T)\rangle$ decides \cref{prob:hardness_formal_problem}
(\cref{corollary_d4}).
\end{proof}

\end{document}